\PassOptionsToPackage{unicode}{hyperref}
\PassOptionsToPackage{hyphens}{url}
\PassOptionsToPackage{dvipsnames,svgnames,x11names}{xcolor}
\documentclass[
  12pt,
]{article}
\usepackage{xcolor}
\usepackage[a4paper,hmargin=1in,textheight=672pt,centering]{geometry}
\usepackage{amsmath,amssymb}
\usepackage{iftex}
\usepackage{fontspec}
\ifPDFTeX\else
\fi
\IfFileExists{upquote.sty}{\usepackage{upquote}}{}
\IfFileExists{microtype.sty}{%
  \usepackage[]{microtype}
  \UseMicrotypeSet[protrusion]{basicmath} %
}{}
\makeatletter
\@ifundefined{KOMAClassName}{%
  \IfFileExists{parskip.sty}{%
    \usepackage{parskip}
  }{%
    \setlength{\parindent}{0pt}
    \setlength{\parskip}{6pt plus 2pt minus 1pt}}
}{%
  \KOMAoptions{parskip=half}}
\makeatother
\makeatletter
\ifx\paragraph\undefined\else
  \let\oldparagraph\paragraph
  \renewcommand{\paragraph}{
    \@ifstar
      \xxxParagraphStar
      \xxxParagraphNoStar
  }
  \newcommand{\xxxParagraphStar}[1]{\oldparagraph*{#1}\mbox{}}
  \newcommand{\xxxParagraphNoStar}[1]{\oldparagraph{#1}\mbox{}}
\fi
\ifx\subparagraph\undefined\else
  \let\oldsubparagraph\subparagraph
  \renewcommand{\subparagraph}{
    \@ifstar
      \xxxSubParagraphStar
      \xxxSubParagraphNoStar
  }
  \newcommand{\xxxSubParagraphStar}[1]{\oldsubparagraph*{#1}\mbox{}}
  \newcommand{\xxxSubParagraphNoStar}[1]{\oldsubparagraph{#1}\mbox{}}
\fi
\makeatother

\usepackage{longtable,booktabs,array}
\usepackage{calc} %
\usepackage{etoolbox}
\makeatletter
\patchcmd\longtable{\par}{\if@noskipsec\mbox{}\fi\par}{}{}
\makeatother
\IfFileExists{footnotehyper.sty}{\usepackage{footnotehyper}}{\usepackage{footnote}}
\makesavenoteenv{longtable}
\usepackage{graphicx}
\makeatletter
\newsavebox\pandoc@box
\newcommand*\pandocbounded[1]{%
  \sbox\pandoc@box{#1}%
  \Gscale@div\@tempa{\textheight}{\dimexpr\ht\pandoc@box+\dp\pandoc@box\relax}%
  \Gscale@div\@tempb{\linewidth}{\wd\pandoc@box}%
  \ifdim\@tempb\p@<\@tempa\p@\let\@tempa\@tempb\fi%
  \ifdim\@tempa\p@<\p@\scalebox{\@tempa}{\usebox\pandoc@box}%
  \else\usebox{\pandoc@box}%
  \fi%
}
\def\fps@figure{htbp}
\makeatother

\NewDocumentCommand\citeproctext{}{}
\NewDocumentCommand\citeproc{mm}{%
  \begingroup\def\citeproctext{#2}\cite{#1}\endgroup}
\makeatletter
 \let\@cite@ofmt\@firstofone
 \def\@biblabel#1{}
 \def\@cite#1#2{{#1\if@tempswa , #2\fi}}
\makeatother
\newlength{\cslhangindent}
\newlength{\csllabelwidth}
\newenvironment{CSLReferences}[2] %
 {\begin{list}{}{%
  \setlength{\itemindent}{0pt}
  \setlength{\leftmargin}{0pt}
  \setlength{\parsep}{0pt}
  \ifodd #1
   \setlength{\leftmargin}{\cslhangindent}
   \setlength{\itemindent}{-1\cslhangindent}
  \fi
  \setlength{\itemsep}{#2\baselineskip}}}
 {\end{list}}
\usepackage{calc}

\providecommand{\tightlist}{%
  \setlength{\itemsep}{0pt}\setlength{\parskip}{0pt}}

\usepackage{amsmath,amssymb}
\newcommand{\indep}{\perp\!\!\!\perp}

\DeclareMathOperator{\E}{\mathbb{E}}
\usepackage[doublespacing]{setspace}
\usepackage{etoolbox}
\AtBeginEnvironment{CSLReferences}{\interlinepenalty=10000\relax}
\AtBeginDocument{%
  \ifcsname CSLReferences\endcsname
    \apptocmd{\CSLReferences}{\setlength{\itemsep}{0pt}}{}{%
      \PackageError{jrssb}{Could not set bibliography entry spacing}{}}
  \fi
}
\AtBeginDocument{%
  \ifcsname c@definition\endcsname\counterwithout{definition}{section}\fi
  \ifcsname c@theorem\endcsname\counterwithout{theorem}{section}\fi
  \ifcsname c@proposition\endcsname\counterwithout{proposition}{section}\fi
}
\makeatletter
\@ifpackageloaded{caption}{}{\usepackage{caption}}
\AtBeginDocument{%
\ifdefined\contentsname
  \renewcommand*\contentsname{Table of contents}
\else
  \newcommand\contentsname{Table of contents}
\fi
\ifdefined\listfigurename
  \renewcommand*\listfigurename{List of Figures}
\else
  \newcommand\listfigurename{List of Figures}
\fi
\ifdefined\listtablename
  \renewcommand*\listtablename{List of Tables}
\else
  \newcommand\listtablename{List of Tables}
\fi
\ifdefined\figurename
  \renewcommand*\figurename{Figure}
\else
  \newcommand\figurename{Figure}
\fi
\ifdefined\tablename
  \renewcommand*\tablename{Table}
\else
  \newcommand\tablename{Table}
\fi
}
\@ifpackageloaded{float}{}{\usepackage{float}}
\floatstyle{ruled}
\@ifundefined{c@chapter}{\newfloat{codelisting}{h}{lop}}{\newfloat{codelisting}{h}{lop}[chapter]}
\floatname{codelisting}{Listing}

\usepackage{amsthm}
\theoremstyle{plain}
\newtheorem{proposition}{Proposition}[section]
\theoremstyle{plain}
\newtheorem{theorem}{Theorem}[section]
\theoremstyle{definition}
\newtheorem{definition}{Definition}[section]
\theoremstyle{remark}
\AtBeginDocument{}

\makeatother
\makeatletter
\@ifpackageloaded{caption}{}{\usepackage{caption}}
\@ifpackageloaded{subcaption}{}{\usepackage{subcaption}}
\makeatother
\usepackage{bookmark}
\IfFileExists{xurl.sty}{\usepackage{xurl}}{} %
\makeatletter
\@ifundefined{xmpquote}{\newcommand{\xmpquote}[1]{#1}}{}
\makeatother
\hypersetup{
  pdftitle={The Probability of Mediated Shift: Identification{,} Sharp Bounds{,} and Their Classification for a Tie-Adjusted Mediation Estimand},
  pdfauthor={Davood Tofighi},
  pdfkeywords={\xmpquote{Causal mediation}, \xmpquote{Cross-world
dependence}, \xmpquote{Optimal transport}, \xmpquote{Partial
identification}, \xmpquote{Probability of
superiority}, \xmpquote{Sensitivity analysis}},
  colorlinks=true,
  linkcolor={blue},
  filecolor={Maroon},
  citecolor={Blue},
  urlcolor={Blue},
  pdfcreator={LaTeX via pandoc}}

\title{The Probability of Mediated Shift: Identification, Sharp Bounds,
and Their Classification for a Tie-Adjusted Mediation Estimand}
\author{Davood Tofighi}
\date{12 December 2026}
\begin{document}\setstretch{1.6}
\setdisplayskipstretch{1.1}
\begin{center}\setstretch{1.2}
{\Large The Probability of Mediated Shift: Identification, Sharp Bounds,
and Their Classification for a Tie-Adjusted Mediation Estimand\par}
\smallskip
Davood Tofighi\par
Department of Mathematics and Statistics, University of New Mexico,
Albuquerque, New Mexico 87106, U.S.A. Email: dtofighi@unm.edu.\par
12 December 2026\par
\end{center}
{\centering\textbf{Abstract}\par}
{\setstretch{1.56}Holding treatment at 1, we compare each individual's
potential outcomes at the mediator values under treatment and under
control. The probability of mediated shift, \(P_{\mathrm{med}}\), equals
the probability of a favourable shift plus half the tie probability.
Strictly increasing outcome transformations preserve
\(P_{\mathrm{med}}\). For binary outcomes with 1 favourable,
\(P_{\mathrm{med}}\) equals one-half plus half the risk-difference
natural indirect effect. We show why assumptions at fixed mediator
values may not identify this probability for continuous mediators. We
derive outer bounds from the nested outcome margins. For Gaussian
mediator and conditional outcome distributions, we establish the exact
attainable range without assuming a Gaussian coupling. For finite
supports, we derive sharp bounds under coordinatewise and block
independence, characterise when corresponding endpoints coincide, and
derive sharp sensitivity intervals. We assessed joint coverage for the
outer bounds and the sharp bounds under coordinatewise independence. The
numerical delta method met the prespecified criterion in none of seven
designs and the standard bootstrap in two, both for the outer bounds. In
the binary design, differences in estimated coverage reflected Monte
Carlo variation. In an analysis of United States birth records, the
estimated upper bound for \(P_{\mathrm{med}}\) was \(0.4981\) under
block independence and \(0.5002\) under coordinatewise independence.
Both estimates were close to one-half.\par}
\par
\clearpage

\makeatletter
\patchcmd{\section}{-3.5ex}{-2ex}{}{}
\patchcmd{\section}{2.3ex}{1ex}{}{}
\patchcmd{\subsection}{-3.25ex}{-1.5ex}{}{}
\patchcmd{\subsection}{1.5ex}{.75ex}{}{}
\makeatother
\setlength{\parskip}{2pt plus 1pt minus 1pt}
\spaceskip=.195em plus .125em minus .083em\relax

\section{Introduction}\label{sec-intro}

Causal mediation analysis decomposes a total treatment effect into a
natural direct effect and a natural indirect effect (NIE)
(\citeproc{ref-pearl2001}{Pearl, 2001}; \citeproc{ref-robins1992}{Robins
and Greenland, 1992}; \citeproc{ref-vanderweele2015}{VanderWeele,
2015}). Let \(Y(x,M(x'))\) denote the nested potential outcome with
treatment fixed at \(x\) and the mediator set to its value under \(x'\)
(0 for control, 1 for treatment). The NIE is the mean of the individual
mediated shift \(Y(1, M(1)) - Y(1, M(0))\). As a difference of marginal
means, the NIE measures the average change in outcome units without
determining the proportion of individuals with a favourable change. In
Table~\ref{tbl-nie}, Scenarios A and C both have an NIE of 5 outcome
units, whereas 100\% and 25\% of individuals, respectively, have a
favourable mediated shift.

We define the \emph{probability of mediated shift},
\(P_{\mathrm{med}}\), as the probability of a favourable mediated shift
plus half the probability of a tie. The comparison extends the
tie-adjusted probability of superiority
(\citeproc{ref-vargha2000}{Vargha and Delaney, 2000}) and the causal
Mann--Whitney estimand for total effects (\citeproc{ref-fay2018wmw}{Fay
\emph{et al.}, 2018}). Here, the comparison applies to the two nested
potential outcomes for the same individual (see also
\citeproc{ref-lu2018ordinal}{Lu \emph{et al.}, 2018};
\citeproc{ref-yu2025mannwhitney}{Yu \emph{et al.}, 2025}). On the
probability scale \([0,1]\), \(P_{\mathrm{med}}\) is invariant to
strictly increasing outcome transformations and is collapsible over
baseline covariates. For outcomes with three or more values,
\(P_{\mathrm{med}}\) complements the NIE. The ordering of the outcomes
determines the comparisons for \(P_{\mathrm{med}}\), whereas the NIE
retains the additive scale used in cost--benefit or dose--response
calculations.

Once the marginal distributions of \(Y(1,M(1))\) and \(Y(1,M(0))\) are
identified, the difference of their means identifies the NIE
(\citeproc{ref-imai2010}{Imai \emph{et al.}, 2010};
\citeproc{ref-vanderweele2015}{VanderWeele, 2015}). When the conditional
mediator distribution has an atomless component, assumptions at fixed
mediator values alone may be insufficient to identify both nested
outcome distributions (Section~\ref{sec-identification}). Even when both
outcome distributions are identified, the tie-adjusted score for
outcomes with three or more ordered levels can be nonadditive on the
supports of the nested outcomes. The marginal distributions can then be
insufficient to determine \(P_{\mathrm{med}}\). Identification requires
addressing two cross-world couplings, each a joint distribution with
specified marginals. In general, the observed data identify neither the
joint distribution of the potential mediators \((M(1), M(0))\) nor the
conditional joint distribution of \((Y(1,M(1)), Y(1,M(0)))\) given the
potential mediator pair.

In the literature on total effects, unobserved dependence between
potential outcomes limits identification of the probability of benefit
(\citeproc{ref-tian2000}{Tian and Pearl, 2000}). Sharp bounds are
available for ordinal relative treatment effects
(\citeproc{ref-lu2020ordinal}{Lu \emph{et al.}, 2020}). In mediation
analysis, previous work gives bounds for the NIE under weakened
cross-world assumptions (\citeproc{ref-miles2017partial}{Miles \emph{et
al.}, 2017}) and for mediated probabilities of causation with binary
variables (\citeproc{ref-dawid2016mediation}{Dawid \emph{et al.}, 2016};
\citeproc{ref-murtas2017bounds}{Murtas \emph{et al.}, 2017};
\citeproc{ref-rubinstein2025}{Rubinstein \emph{et al.}, 2025}). For
binary outcomes, the coupling can change the probability of benefit
while the NIE on the risk-difference scale fixes the tie-adjusted
probability (Equation~\ref{eq-binary}). For general ordered outcomes, we
ask which conditions identify the tie-adjusted probability with
continuous or mixed mediators. We then ask what sharp bounds follow
under different restrictions on cross-world dependence and when
corresponding endpoints coincide. Finally, we ask how far the response
margins and both couplings can depart from their references before the
interval includes one-half.\looseness=-1\relax

This article makes five contributions.

First, we show that \(P_{\mathrm{med}}\) is a one-to-one affine function
of the NIE on the risk-difference scale for binary outcomes. With three
or more outcome values, \(P_{\mathrm{med}}\) can depend on cross-world
couplings (Section~\ref{sec-estimand}).

Second, we establish point identification under A1--A5, with A2 in its
joint form, and the conditional distribution equalities for the nested
outcomes. We show when the fixed-mediator assumptions suffice to
establish these equalities and when additional restrictions are required
(Section~\ref{sec-identification}).

Third, without Assumption A5, we derive outer bounds over couplings of
the nested margins. For Gaussian mediator and conditional outcome
distributions, we establish the exact attainable range for positive,
negative and zero natural indirect effects (Section~\ref{sec-bounds}).

Fourth, on finite supports, we characterise \(I_{\mathrm{C}}\) under
A1--A4 with joint A2 as a nested optimal transportation problem with Lu
\emph{et al.} (\citeproc{ref-lu2020ordinal}{2020}) off-diagonal costs
and diagonal~cost~\(\tfrac12\). We establish the inclusion
\(I_{\mathrm{B}} \subseteq I_{\mathrm{C}} \subseteq I_{\mathrm{U}}\) for
block, coordinatewise and unrestricted couplings, respectively. We also
give finite tests for equality of corresponding endpoints, strict gaps
and point identification (Section~\ref{sec-finite}; Supplementary
Material D.4).

Fifth, on finite supports, we derive sharp joint sensitivity intervals
and breakdown frontiers (\citeproc{ref-masten2020frontiers}{Masten and
Poirier, 2020}) and prove that compatible potential outcome
distributions attain every value in the interval
(Section~\ref{sec-joint-tv}). Proofs and auxiliary derivations are in
the Supplementary Material.

\section{The Estimand}\label{sec-estimand}

\subsection{Notation and definition}\label{notation-and-definition}

Let \(X \in \{0,1\}\) denote treatment, \(M\) the mediator, \(Y\) the
outcome, and \(C\) pretreatment covariates. Let \(Y(x,m)\) be the
outcome under \(X=x\) and \(M=m\), and \(M(x)\) the mediator under
\(X=x\). The nested outcome \(Y(x, M(x'))\) is the outcome under
treatment \(x\) with the mediator at the value it would take under
\(x'\). Write \(Y_1=Y(1,M(1))\) and \(Y_0=Y(1,M(0))\). We hold treatment
fixed at 1 in both potential outcomes. Holding treatment fixed at 0
gives the pure-indirect counterpart, which can differ when treatment and
the mediator interact (Supplementary Material B.5). The pair
\((Y_1, Y_0)\) is generally unobserved for a given individual. When
\(M(1)=M(0)\), the two nested outcomes coincide. Write \(D=Y_1-Y_0\) for
the individual mediated shift. On the difference scale, the natural
indirect effect is \(\mathrm{NIE}=\E[D]\), assuming the nested outcomes
have finite means. Throughout, \(C\), \(M\) and \(Y\) take values in
standard Borel spaces to ensure the existence of regular conditional
distributions. We represent the ordered outcome on the real line and
assume that the transformation \(g\) in Theorem~\ref{thm-invariance} is
measurable. For countable or real ordered scales, a strictly increasing
representation preserves \(P_{\mathrm{med}}\) by
Theorem~\ref{thm-invariance}.

\begin{definition}[Probability of mediated
shift]\protect\hypertarget{def-pmed}{}\label{def-pmed}

Order the outcome from less to more favourable. The probability of
mediated shift is \[
P_{\mathrm{med}} = P(Y_1 > Y_0) + \tfrac12 P(Y_1 = Y_0).
\]

\end{definition}

For outcome values \(y_1,y_0\) of \(Y_1,Y_0\), respectively, let
\(\mathbb{I}(A)\) equal 1 when \(A\) holds and 0 otherwise. Define \[
\operatorname{score}(y_1,y_0)=\mathbb{I}(y_1>y_0)+\tfrac12\mathbb{I}(y_1=y_0).
\] Thus \(P_{\mathrm{med}}=\E[\operatorname{score}(Y_1,Y_0)]\). For
numerical outcomes, \(P_{\mathrm{med}} = P(D > 0) + \tfrac12 P(D = 0)\).
Because
\(P_{\mathrm{med}} = \tfrac12 + \tfrac12\{P(Y_1 > Y_0) - P(Y_1 < Y_0)\}\),
one-half marks equal probabilities of favourable and unfavourable
shifts; without ties, \(P_{\mathrm{med}} = P(Y_1 > Y_0)\) is the
proportion benefiting. With ties weighted by one-half, reversing the
outcome ordering changes \(P_{\mathrm{med}}\) to \(1-P_{\mathrm{med}}\).
For binary outcomes, the same weighting makes \(P_{\mathrm{med}}\)
independent of the coupling of the nested outcomes
(Equation~\ref{eq-binary}). When \(M(1)=M(0)=m\), both nested outcomes
equal \(Y(1,m)\), and the score is one-half. Two independent draws from
the same conditional outcome distribution also yield an expected score
of one-half, although their probability of a tie can differ
(Theorem~\ref{thm-identification}). The definition requires only that
any two outcome values be equal or ordered; it applies to continuous,
count, ordinal, and binary outcomes.\looseness=-1\relax

The NIE and \(P_{\mathrm{med}}\) are expectations of different functions
of the same pair of nested outcomes. Because \(y_1-y_0\) is additive in
its arguments, its expectation depends only on the marginal
distributions of \(Y_1\) and \(Y_0\) (the nested margins). When the
outcome takes three or more values, the function
\(\operatorname{score}\) is generally not of the form
\(g(y_1) + h(y_0)\), and \(P_{\mathrm{med}}\) can therefore depend on
the joint distribution. Table~\ref{tbl-nie} illustrates three
populations with the same NIE and different values of
\(P_{\mathrm{med}}\). In Scenario C, the two measures lie on opposite
sides of their respective null values (\(0\) and \(0.5\)).

\subsection{Properties}\label{properties}

\begin{theorem}[Invariance under strictly increasing
transformations]\protect\hypertarget{thm-invariance}{}\label{thm-invariance}

Let \(S\) be a set with \(P(Y_1 \in S, Y_0 \in S) = 1\). If \(g\) is
strictly increasing on \(S\), then \(P_{\mathrm{med}}\) for
\((g(Y_1), g(Y_0))\) equals \(P_{\mathrm{med}}\) for \((Y_1, Y_0)\). If
\(g\) is strictly decreasing on \(S\), then \(P_{\mathrm{med}}\) for
\((g(Y_1), g(Y_0))\) equals \(1 - P_{\mathrm{med}}\) for
\((Y_1, Y_0)\).\looseness=-1\relax

\end{theorem}

The result for strictly decreasing transformations retains the
greater-than comparison on the transformed scale. Reversing the
comparison to preserve the original direction of favourability leaves
\(P_{\mathrm{med}}\) unchanged.

A strictly increasing transformation preserves strict order and, being
injective, neither creates nor removes ties. The invariance concerns the
estimand; it does not extend to noninjective coarsenings such as
dichotomisation. The estimand \(P_{\mathrm{med}}\) is also collapsible:
averaging conditional values over the covariate distribution yields the
marginal value, because \(P_{\mathrm{med}}\) is an expectation of the
score.

For a binary outcome with \(1\) the favourable value,
\(\operatorname{score}(y_1,y_0) = \tfrac12 + \tfrac12(y_1 - y_0)\) on
\(\{0,1\}^2\), and therefore
\begin{equation}\protect\phantomsection\label{eq-binary}{
P_{\mathrm{med}} = \tfrac12 + \tfrac12 \{P(Y_1 = 1) - P(Y_0 = 1)\} = \tfrac12 + \tfrac12\,\mathrm{NIE}_{RD}
}\end{equation} under every coupling of the two nested outcomes, where
\(\mathrm{NIE}_{RD}\) is the NIE on the risk-difference scale. For
binary outcomes, identification of the nested margins therefore suffices
to identify \(P_{\mathrm{med}}\). At the same treatment level,
\(P_{\mathrm{med}}\) and \(\mathrm{NIE}_{RD}\) provide equivalent
information. The probability of benefit \(P(Y_1 = 1, Y_0 = 0)\) is
generally not uniquely determined by the nested margins, because a
coupling can raise \(P(Y_1 = 1, Y_0 = 0)\) and \(P(Y_1 = 0, Y_0 = 1)\)
by equal amounts.

\section{Point Identification}\label{sec-identification}

\spaceskip=.175em plus .125em minus .083em\relax

Point identification means that the observed distribution determines a
unique \(P_{\mathrm{med}}\). An atom is a value to which a distribution
assigns positive probability. The atomless component is the restriction
of the distribution to the remaining values. Let \(\mathcal{M}\) denote
the standard Borel space in which \(M\) takes values, and write
\(\indep\) for independence and \(F_{A\mid B}\) for the distribution of
\(A\) given \(B\).\looseness=-1\relax

\begin{enumerate}
\def\labelenumi{(\alph{enumi})}
\tightlist
\item
  \textbf{(A1) Single-world ignorability.} (i) \emph{Joint treatment
  exchangeability:} \(\{Y(x,m),\allowbreak M(x)\} \indep X \mid C\) for
  all \(x \in \{0,1\}\) and \(m \in \mathcal{M}\), and (ii)
  \emph{Mediator--outcome exchangeability within treatment arms:}
  \(Y(x,m) \indep M \mid X = x, C\) for all \(x \in \{0,1\}\) and
  \(m \in \mathcal{M}\). For each fixed \(x,m\), the joint distribution
  of the controlled potential outcome \(Y(x,m)\) and the potential
  mediator \(M(x)\) is the same across observed treatment arms for
  almost every covariate value. Within each arm \(X=x\), \(Y(x,m)\) is
  independent of \(M\) given \(C\).\looseness=-1\relax
\item
  \textbf{(A2) Cross-world independence.}
  \(Y(x,m) \indep \{M(0), M(1)\} \mid C\) for all \(x \in \{0,1\}\) and
  \(m \in \mathcal{M}\). That is, each controlled potential outcome
  \(Y(x,m)\) is independent of both potential mediators jointly given
  \(C\). For each fixed \(x\) and \(m\), joint A2 implies the pairwise
  conditions \(Y(x,m) \indep M(x') \mid C\) for \(x'=0,1\). Each
  condition concerns one of the two potential mediators. Stronger block
  conditions, in which the whole vector of controlled potential outcomes
  is independent of the mediator pair, appear in Murtas \emph{et al.}
  (\citeproc{ref-murtas2017bounds}{2017}) and as Assumption 9 of
  Rubinstein \emph{et al.} (\citeproc{ref-rubinstein2025}{2025}); each
  implies joint A2.\looseness=-1\relax
\item
  \textbf{(A3) Consistency.} \(M = M(X)\) and \(Y = Y(X,M)\); thus, a
  unit observed at \(X=x\) and \(M=m\) has \(M(x)=m\) and \(Y(x,m)=Y\).
\item
  \textbf{(A4) Positivity.} (i) \emph{Treatment positivity:}
  \(0 < P(X = 1 \mid C) < 1\). Both treatment arms have positive
  probability for almost every covariate value. (ii) \emph{Directional
  mediator overlap:} the control mediator distribution is absolutely
  continuous with respect to the treated distribution,
  \(F_{M\mid X=0,C} \ll F_{M\mid X=1,C}\), almost surely in \(C\).
\item
  \textbf{(A5) Cross-world coupling independence.} For almost every
  covariate value, (i) \emph{Conditional independence of the potential
  mediator values:} \(M(1) \indep M(0) \mid C\), and (ii)
  \emph{Conditional independence of the nested outcomes at unequal
  mediator values:} \(Y_1 \indep Y_0 \mid M(1) = m_1, M(0) = m_0, C\)
  for almost every pair with \(m_1 \neq m_0\) under the joint
  distribution of \((M(1), M(0))\) given \(C\).
\end{enumerate}

Assumption A1 is a single-world condition on potential variables under
one intervention assignment, whereas A2 and A5 are cross-world
conditions linking potential variables under conflicting treatment or
mediator assignments. Joint A2 implies A1(ii) under A1(i), A3 and
treatment positivity. In Section~\ref{sec-joint-tv},
Theorem~\ref{thm-joint-tv} relaxes A1(ii) and A2 while retaining A1(i).
If the mediator takes values in a common countable set, A1, A3, A4 and
pairwise A2 identify the two marginal means whose difference is the
natural indirect effect.\looseness=-1\relax

Under A4(ii), every measurable set of mediator values with probability
zero under treatment must have probability zero under control, for
almost every covariate value. In Supplementary Material B.2, both
mediator supports are \([0,1]\), whereas the value \(M=0\) has
probability \(1/2\) under control and probability zero under treatment.
The control mediator distribution therefore violates the absolute
continuity requirement in A4(ii). The two models constructed in
Supplementary Material B.2 induce the same observed distribution and
yield \(P_{\mathrm{med}}\) values of 0.57 and 0.25.\looseness=-1\relax

Under A1(i), A3 and A4(i), the conditional distribution of \(M(x)\)
given \(C\) is \(F_{M\mid X=x,C}\) for \(x=0,1\). Under A5(i), the joint
conditional distribution of \(M(1)\) and \(M(0)\) is the product of
these two distributions. Lai \emph{et al.}
(\citeproc{ref-lai2025crossworld}{2026}) use a condition of the form of
A5(i) for path-specific effects with multiple mediators. When
\(M(1)=M(0)=m\), both nested outcomes equal \(Y(1,m)\) and A5(ii)
imposes no restriction.\looseness=-1\relax

In stratum \(C=c\), changing \(Y(1,m)\) on an event of probability zero
preserves its joint distributions with the variables in the independence
assumptions stated at fixed mediator values. The event of probability
zero may depend on \(m\). Each event \(\{M(x)=m\}\) for which \(m\) is
not an atom has probability zero. The union of these events, however,
has positive probability if the conditional distribution of \(M(x)\) has
an atomless component of positive mass. The assumptions at fixed
mediator values therefore do not by themselves justify substituting
\(M(x)\) for \(m\).

\emph{Conditional distributions of the nested outcomes.} For almost
every covariate value \(c\) and almost every \((m_1,m_0)\) under the
joint distribution of \((M(1),M(0))\) given \(C=c\), assume that the
conditional distribution of \(Y_j=Y(1,M(j))\) given \(M(1)=m_1\),
\(M(0)=m_0\) and \(C=c\) equals the conditional distribution of \(Y\)
given \(X=1\), \(M=m_j\) and \(C=c\), for \(j=0,1\). If the mediator
takes values in a common countable set, A1--A4 with joint A2 imply these
equalities at every mediator pair of positive conditional probability
for almost every covariate value. More generally, we assume the
conditional distribution equalities directly whenever they do not follow
from the stated assumptions. In particular, assumptions at fixed
mediator values alone need not establish the equalities when the
conditional mediator distribution has an atomless component or when its
atoms vary with the covariates.\looseness=-1\relax

\begin{proposition}[Identification with an atomless mediator
component]\protect\hypertarget{prp-nested}{}\label{prp-nested}

~

\begin{enumerate}
\def\labelenumi{(\roman{enumi})}
\item
  There exist two models with \(\mathrm{Uniform}(0,1)\) potential
  mediators that satisfy A1--A4 at each fixed mediator value and both
  parts of A5. They induce the same joint distribution of the observed
  variables, with \(P_{\mathrm{med}}\) equal to \(0.5\) and \(1\) and
  the NIE equal to \(0\) and \(0.5\), respectively.
\item
  Let \(U\) be a latent variable taking values in a measurable space
  \((\mathcal U,\mathcal F)\). Suppose that \(Y(1,m)=f(m,U)\) for all
  \(m\) on a single event of probability one, where \(f\) is measurable
  with respect to \(\mathcal B(\mathcal M)\otimes\mathcal F\) and
  \(U\indep\{M(1),M(0)\}\mid C\). Let \(\nu_{x,c}\) denote the
  distribution of \(M(x)\) given \(C=c\). Suppose that
  \(\nu_{0,c}\ll\nu_{1,c}\) for almost every \(c\) and that A5 holds.
  Then there exists a conditional distribution \(G(m,c)\) of \(Y(1,m)\)
  given \(C=c\) that also represents the conditional distribution of
  \(Y_0\) given \(M(0)=m\) and \(C=c\). For almost every \(c\),
  \(G(m,c)\) is a point mass for almost every \(m\) under the atomless
  component of \(\nu_{0,c}\).
\end{enumerate}

\end{proposition}

The first part of Proposition~\ref{prp-nested} shows that A5 does not
resolve the identification problem arising from substitution at random
mediator values. Both models in Supplementary Material B.1 satisfy A5,
although Model II violates the conditional distribution equality for
\(Y_0\). The second part concerns a structural model in which a common
response function represents \(Y(1,m)\) simultaneously for all mediator
values. In a nonparametric structural equation model with independent
errors, let \(U=(C,\varepsilon_Y)\), where \(\varepsilon_Y\) denotes the
outcome error. Under A1(i), A3 and A4, \(\nu_{0,c}\ll\nu_{1,c}\) for
almost every \(c\). Given the response-function representation in
Proposition~\ref{prp-nested}(ii), A5 then implies that, within almost
every covariate stratum, the conditional distribution of \(Y(1,m)\) is a
point mass for almost every \(m\) under the atomless component of
\(\nu_{0,c}\). At atoms of \(\nu_{0,c}\), the conditional distribution
of \(Y(1,m)\) may still be nondegenerate. The Gaussian reference family
below uses outcome errors indexed by world. The bounds in
Section~\ref{sec-bounds} drop A5 altogether.\looseness=-1\relax

\begin{theorem}[Identification]\protect\hypertarget{thm-identification}{}\label{thm-identification}

Under A1, A2 in joint form, A3, A4, both parts of A5 and the stated
conditional distribution equalities for the nested outcomes,
\begin{equation}\protect\phantomsection\label{eq-gformula}{
P_{\mathrm{med}} = \E_{C}\left[
\begin{aligned}
&\iiiint \operatorname{score}(y_1,y_0)\, \mathrm{d}F_{Y\mid X=1, M=m_1, C}(y_1)\, \mathrm{d}F_{Y\mid X=1,M=m_0,C}(y_0) \\
&\quad{}\times \mathrm{d}F_{M\mid X=1,C}(m_1)\, \mathrm{d}F_{M\mid X=0,C}(m_0)
\end{aligned}
\right].
}\end{equation}

\end{theorem}

Under A1--A4 and the conditional distribution equalities for the nested
outcomes, the observed distribution identifies the marginal
distributions of \(Y(1,M(1))\) and \(Y(1,M(0))\) for almost every
covariate value. The expression in brackets in
Equation~\ref{eq-gformula} is the Mann--Whitney functional of these two
distributions. To evaluate this functional, draw one mediator value
independently from each treatment group's conditional distribution
within the same covariate stratum. For each mediator value, draw an
outcome independently from the corresponding conditional outcome
distribution under treatment (cf.
\citeproc{ref-vanderweele2015}{VanderWeele, 2015}). Averaging the
expected scores over \(C\) gives the right-hand side of
Equation~\ref{eq-gformula} without imposing A5.\looseness=-1\relax

Under A5 and the other conditions of Theorem~\ref{thm-identification},
this average equals \(P_{\mathrm{med}}\), the expected score comparing
the two nested outcomes of the same individual. When \(M(1)=M(0)=m\),
both nested outcomes equal \(Y(1,m)\), and the score is \(\tfrac12\).
Two independent draws from the same conditional outcome distribution
also have an expected score of \(\tfrac12\). Consequently,
identification of \(P_{\mathrm{med}}\) requires no additional coupling
assumption at equal mediator values.\looseness=-1\relax

For the additive Gaussian reference model, \(\beta_0,\theta_0\) are
intercepts, \(\beta_1,\theta_1\) treatment coefficients,
\(\boldsymbol{\beta}_C,\boldsymbol{\theta}_C\) covariate coefficients,
and \(\varepsilon_M,\varepsilon_Y\) errors, in mediator and outcome
order. The coefficient \(\theta_2\) is the mediator slope: \[
\begin{aligned}
M &= \beta_0+\beta_1 X+\boldsymbol{\beta}_C^\top C+\varepsilon_M,\\
Y &= \theta_0+\theta_1 X+\theta_2 M+\boldsymbol{\theta}_C^\top C+\varepsilon_Y,
\end{aligned}
\] with mutually independent zero-mean normal errors
\(\varepsilon_M, \varepsilon_Y\) independent of \((X, C)\), with
variances \(\sigma_M^2, \sigma_Y^2 > 0\). The mediator slope
\(\theta_2\) is the same at both treatment levels. Replace A5 with a
Gaussian coupling in which the mediator and outcome error pairs are each
bivariate normal and are independent of one another given \(C\). Write
\(\rho_M\) for the conditional correlation of the errors in \(M(1)\) and
\(M(0)\), and \(\rho_Y\) for the conditional correlation of the errors
in \(Y_1\) and \(Y_0\). We assume that both correlations are constant
across covariate strata. Conditional on \(C\), \(\rho_M\) is also the
correlation between \(M(1)\) and \(M(0)\). Conditional on \(C\), the
common terms cancel in the additive model, and \(D = Y_1 - Y_0\)
therefore has mean \(\beta_1\theta_2\). When
\(\operatorname{Var}(D\mid C)>0\), \(D\) is conditionally normal
and\looseness=-1\relax
\begin{equation}\protect\phantomsection\label{eq-gauss}{
P_{\mathrm{med}} = \Phi\left( \frac{\beta_1\theta_2}{\sqrt{2\theta_2^2\sigma_M^2(1-\rho_M) + 2\sigma_Y^2(1-\rho_Y)}} \right),
}\end{equation} where \(\Phi\) is the standard normal distribution
function. At zero variance, \(D = \beta_1\theta_2\) almost surely and
\(P_{\mathrm{med}} = \operatorname{score}(\beta_1\theta_2, 0)\).
Assumption A5 corresponds to \(\rho_M = \rho_Y = 0\). Supplementary
Material B.4 derives the variance from the two error pairs and shows
that, within the specified Gaussian family and for
\(\beta_1\theta_2 \ne 0\), increasing either correlation moves
\(P_{\mathrm{med}}\) weakly away from \(\tfrac12\) in the direction of
the NIE. If \(\beta_1 = 0\) and \(\rho_M = 1\), the potential mediators
coincide almost surely given \(C\). Both nested outcomes then equal the
same potential outcome, which forces \(\rho_Y = 1\) and gives a score of
\(\tfrac12\). When \(|\rho_M|<1\), a Gaussian coupling admits a jointly
measurable response process generated independently of the potential
mediators given \(C\) if and only if \(\rho_Y=1\) (Supplementary
Material C.3a).

\spaceskip=.195em plus .125em minus .083em\relax

\section{Bounds Without Cross-World Coupling
Independence}\label{sec-bounds}

Under A1--A4 and the conditional distribution equalities in
Section~\ref{sec-identification}, the margins of \(Y_1\) and \(Y_0\) are
identified. Without A5, their joint distribution is generally unknown.
We derive outer bounds over all couplings of these margins and determine
which scores are attainable under the mediation model for Gaussian
distributions and finite supports. In Section~\ref{sec-joint-tv}, we
also relax A1(ii) and joint A2.\looseness=-1\relax

\subsection{Outer bounds over couplings of the nested
margins}\label{outer-bounds-over-couplings-of-the-nested-margins}

For an outcome threshold \(t\), let \(F_j(t)=P(Y_j\le t\mid C)\) for
\(j=0,1\). Write \(F(t-)\) for the left limit at
\(t\).\looseness=-1\relax

\begin{proposition}[Coupling bounds for the tie-adjusted
score]\protect\hypertarget{prp-coupling}{}\label{prp-coupling}

For distribution functions \(F_1, F_0\), set
\(\Delta_{F_1,F_0}(t) = F_0(t) - F_1(t-)\) and
\(\Lambda(F_1, F_0) = \sup_{t, t' \in \mathbb{R}:\, t < t'} \tfrac12\bigl[\Delta_{F_1,F_0}(t) + \Delta_{F_1,F_0}(t')\bigr]\).
Every coupling of \(Y_1 \sim F_1\) and \(Y_0 \sim F_0\) satisfies
\(\Lambda(F_1, F_0) \le \E\{\operatorname{score}(Y_1, Y_0)\} \le 1 - \Lambda(F_0, F_1)\).

\end{proposition}

The proof bounds the score below by a sum of two functions, each
depending on one outcome. Exchanging \(Y_1\) and \(Y_0\) in the lower
bound and subtracting from one gives the upper bound because the two
scores sum to one (Supplementary Material C.1). Averaging the
stratumwise bounds over \(C\) yields valid outer bounds on marginal
\(P_{\mathrm{med}}\).

For mixed margins, we use Proposition~\ref{prp-coupling} as an outer
bound. For continuous margins,
\(\Lambda(F_1,F_0) = \sup_t \{F_0(t) - F_1(t)\}\), the one-sided
Kolmogorov distance between the two margins. The resulting bound is that
of Makarov (\citeproc{ref-makarov1982}{1982}; see also
\citeproc{ref-fan2010}{Fan and Park, 2010}). For finite ordinal margins,
the two bounds agree with the sharp bounds of Lu \emph{et al.}
(\citeproc{ref-lu2020ordinal}{2020}) under the transformation
\((1+\gamma)/2\) from their relative treatment effect \(\gamma\) to the
tie-adjusted score.\looseness=-1\relax

In the Gaussian model of Equation~\ref{eq-gauss}, both nested outcomes
are normal with standard deviation
\(\tau = (\theta_2^2\sigma_M^2 + \sigma_Y^2)^{1/2}\) given \(C\) and
means that differ by \(\beta_1\theta_2\). With
\(L_{\mathrm{G}} = 2\Phi\bigl(\lvert \beta_1\theta_2\rvert/(2\tau)\bigr) - 1\),
the bounds are \([L_{\mathrm{G}}, 1]\) for \(\beta_1\theta_2 > 0\) and
\([0, 1-L_{\mathrm{G}}]\) for \(\beta_1\theta_2 < 0\).

Any potential outcome distribution satisfying the retained assumptions
induces a coupling of the nested margins, whereas the converse fails
(Example 1, Section~\ref{sec-finite}). Fix a stratum. Let
\(\mathcal{A}\) be the class of joint distributions of \((M(1), M(0))\)
and the jointly measurable potential outcome process \(\{Y(1,m)\}_m\) in
which the mediator margins are the identified ones, each \(Y(1,m)\) has
the identified distribution \(G_m\) of \(Y\) given \(X=1,M=m,C\) and is
independent of the mediator pair (joint A2), and the conditional
distribution equalities for the nested outcomes hold. Both parts of A5
are dropped.

With Gaussian mediator margins and conditional outcome distributions, we
need not assume Gaussian dependence. Over \(\mathcal A\), the attainable
range is \((L_{\mathrm G},1]\) for \(\beta_1\theta_2>0\), \((0,1)\) for
\(\beta_1\theta_2=0\) and \([0,1-L_{\mathrm G})\) for
\(\beta_1\theta_2<0\) (Supplementary Material C.3). The lower bound for
a positive NIE and the upper bound for a negative NIE can be approached
arbitrarily closely, although neither is attained. When the NIE is zero,
every Gaussian coupling in Equation~\ref{eq-gauss} gives \(\tfrac12\),
although every score in \((0,1)\) is attainable over \(\mathcal A\). The
same ranges hold for jointly measurable response processes generated
independently of the mediator pair given \(C\), without imposing
continuity (Supplementary Material C.3a).\looseness=-1\relax

Positive dependence alone does not make the independence value a lower
bound. For two normal margins, a stochastically increasing coupling with
Spearman correlation 0.30 gives a score of 0.60, compared with 0.68
under independence (Supplementary Material C.4). The construction does
not establish compatibility with the mediation model.\looseness=-1\relax

\subsection{Finite supports: three classes of
couplings}\label{sec-finite}

Let the mediator take values \(j = 1, \ldots, J\) and the outcome the
ordered levels \(1, \ldots, K\), within a fixed covariate stratum
(suppressing \(C\)). Write \(p_{xj} = P(M = j \mid X = x)\) and let
\(p_x\) be the vector of those probabilities. Remove categories with
\(p_{1j}=0\) (hence \(p_{0j}=0\) by A4(ii)), which cannot enter a nested
outcome. Write \(g_j(k) = P(Y = k \mid X = 1, M = j)\),
\(V_j = Y(1,j)\), and \(W_x = V_{M(x)}\); then
\(P_{\mathrm{med}} = \E\{\operatorname{score}(W_1, W_0)\}\) and equal
mediator values give a score of \(\tfrac12\). Let \(\mathcal{T}\) be the
transportation polytope, the set of nonnegative \(J \times J\) joint
probability tables \(\mu\) with row totals \(p_1\) and column totals
\(p_0\). Each table is a mediator coupling.

\begin{enumerate}
\def\labelenumi{(\alph{enumi})}
\tightlist
\item
  \(\mathcal{C}\), coordinatewise independence: each \(V_j\) has
  distribution \(g_j\) and is independent of \((M(1), M(0))\). Class
  \(\mathcal{C}\), the finite-support form of \(\mathcal{A}\), applies
  joint A2 separately to each controlled potential outcome
  \(V_j=Y(1,j)\). The potential mediator values \(M(1)\) and \(M(0)\)
  may be dependent. When the two mediator values differ, the nested
  outcomes may be dependent given both mediator values.
\item
  \(\mathcal{B}\), block independence: the whole vector
  \((V_1, \ldots, V_J)\) is independent of \((M(1), M(0))\). This
  restriction is strictly stronger than joint A2 and is implied by a
  nonparametric structural equation model with independent errors
  (Supplementary Material B).
\item
  \(\mathcal{U}\), all couplings of the nested margins
  \(r_x = \sum_j p_{xj} g_j\), the class of
  Proposition~\ref{prp-coupling}. Class \(\mathcal{U}\) is an outer
  benchmark, not a causal model obtained by dropping joint A2.
\end{enumerate}

In the language of principal stratification, a point
\(\mu \in \mathcal{T}\) is a distribution of the mediator's principal
strata (\citeproc{ref-frangakis2002}{Frangakis and Rubin, 2002}), with
margins fixed by the data. The product \(p_1 \otimes p_0\) is the
counterfactual intermediate independence condition named by Tong
\emph{et al.} (\citeproc{ref-tong2025}{2025}), which is A5(i). Classes
\(\mathcal{B}\) and \(\mathcal{C}\) restrict how the response vector may
depend on stratum membership: as a whole, or one coordinate at a time.

For class \(s\in\{\mathrm{B},\mathrm{C},\mathrm{U}\}\), the score
interval \(I_s=[L_s,U_s]\) has endpoints \(L_s\) and \(U_s\). The
intervals satisfy
\(I_{\mathrm{B}} \subseteq I_{\mathrm{C}} \subseteq I_{\mathrm{U}}\).
Under block independence, the interval \(I_{\mathrm C}\) provides an
outer bound on \(I_{\mathrm B}\) that can be computed by linear
programming. Theorem~\ref{thm-classes}(i) gives necessary and sufficient
conditions for their corresponding endpoints to coincide. For mediator
values \(a \ne b\), let \(\ell_{ab}\) and \(u_{ab}\) be the minimum and
maximum of \(\E\{\operatorname{score}(V_a, V_b)\}\) over couplings of
\(g_a\) and \(g_b\), the local bounds of Lu \emph{et al.}
(\citeproc{ref-lu2020ordinal}{2020}), and set
\(\ell_{aa} = u_{aa} = \tfrac12\). Every distribution in class
\(\mathcal{C}\) extends to a full potential outcome model that
reproduces the observed distribution and satisfies A1--A4 (Lemma S1 in
Supplementary Material D.1). The endpoints below are therefore attained
by causal models, not only by formal couplings.\looseness=-1\relax

\begin{theorem}[Sharp identified set for coordinatewise
couplings]\protect\hypertarget{thm-transport}{}\label{thm-transport}

Within a fixed covariate stratum, under A1--A4 with A2 in joint form,
the identified set for \(P_{\mathrm{med}}\) is \[
I_{\mathrm{C}} = \Big[\, \min_{\mu \in \mathcal{T}} \sum_{a,b} \mu_{ab}\, \ell_{ab},\ \ \max_{\mu \in \mathcal{T}} \sum_{a,b} \mu_{ab}\, u_{ab} \Big].
\] Both endpoints are attained, and every intermediate value is
attained.

\end{theorem}

Within a covariate stratum, coordinatewise independence allows the
coupling of \(g_a\) and \(g_b\) to vary across mediator pairs \((a,b)\)
for which \(a \ne b\) and \(\mu_{ab}>0\). Under block independence, one
joint distribution \(q\) of the response vector must apply to all
mediator pairs with positive joint probability in that stratum. Write
\(V = (V_1, \ldots, V_J)\), let \(\Gamma\) be the set of distributions
of \(V\) with coordinate margins \(g_j\) and
\(F(\mu, q) = \sum_{a,b} \mu_{ab}\, \E_q[\operatorname{score}(V_a, V_b)]\),
which is bilinear on \(\mathcal{T} \times \Gamma\).\looseness=-1\relax

Theorem~\ref{thm-classes} addresses two questions. When can one response
distribution attain the endpoint obtained with separate couplings for
each mediator pair? When can coordinatewise independence yield the same
endpoint as unrestricted coupling of the nested
margins?\looseness=-1\relax

\begin{theorem}[Equality and gap
classification]\protect\hypertarget{thm-classes}{}\label{thm-classes}

~

\begin{enumerate}
\def\labelenumi{(\roman{enumi})}
\item
  \(I_{\mathrm{B}}\) is the image of \(F\) on
  \(\mathcal{T} \times \Gamma\) and is a compact interval whose
  endpoints are attained at pairs of vertices. Its lower endpoint equals
  that of \(I_{\mathrm{C}}\) if and only if some vertex \(\mu\) of
  \(\mathcal{T}\) that is optimal for the lower endpoint of
  \(I_{\mathrm{C}}\) admits one \(q \in \Gamma\) with
  \(\E_q[\operatorname{score}(V_a,V_b)] = \ell_{ab}\) for every mediator
  pair in \(E = \{(a,b) : a \ne b,\ \mu_{ab} > 0\}\). For each such
  vertex, checking whether such a \(q \in \Gamma\) exists is a finite
  linear program, whose failure is certified by functions \(\phi_j\) on
  the support \(\operatorname{supp} g_j\) with
  \(\sum_j \phi_j(v_j) \le \sum_{(a,b) \in E} \{\operatorname{score}(v_a,v_b) - \ell_{ab}\}\)
  for every \(v = (v_1,\ldots,v_J) \in \prod_j \operatorname{supp} g_j\)
  and \(\sum_j \E_{g_j}[\phi_j] > 0\). The lower endpoint of
  \(I_{\mathrm{B}}\) exceeds that of \(I_{\mathrm{C}}\) if and only if
  such a certificate exists at every mediator vertex optimal for the
  lower endpoint of \(I_{\mathrm{C}}\).
\item
  Let \((\alpha, \psi)\) be an optimal dual solution for the lower
  endpoint of \(I_{\mathrm{U}}\), with
  \(\alpha_k + \psi_l \le \operatorname{score}(k,l)\) for all
  \(k,l \in \{1,\ldots,K\}\), and
  \(d_{ab} = \ell_{ab} - \E_{g_a}[\alpha] - \E_{g_b}[\psi] \ge 0\). Here
  \(\E_{g_a}[\alpha]=\sum_k g_a(k)\alpha_k\). Then the gap between the
  lower endpoints of \(I_{\mathrm{C}}\) and \(I_{\mathrm{U}}\) is
  \(\min_{\mu\in\mathcal{T}} \sum_{a,b}\mu_{ab} d_{ab}\). The gap is
  zero if and only if, for every set \(A\) of rows with \(p_{1a} > 0\),
  \(\sum_{a\in A} p_{1a} \le \sum_{b\in N(A)} p_{0b}\), where \(N(A)\)
  is the set of columns joined to \(A\) by a cell with \(d_{ab} = 0\).
\end{enumerate}

For the upper endpoint in (i), use mediator vertices optimal for the
upper endpoint of \(I_{\mathrm{C}}\). Equality requires one such vertex
and one response distribution \(q\) attaining \(u_{ab}\) for every
mediator pair \((a,b)\) with \(a \ne b\) and \(\mu_{ab}>0\). Use
\(u_{ab}-\operatorname{score}(v_a,v_b)\) in the certificate.

In (ii), take an optimal dual for the upper endpoint of
\(I_{\mathrm{U}}\), with \(\alpha_k+\psi_l\ge\operatorname{score}(k,l)\)
for all \(k,l \in \{1,\ldots,K\}\). Set
\(d^+_{ab}=\E_{g_a}[\alpha]+\E_{g_b}[\psi]-u_{ab} \ge 0\). The upper
endpoint of \(I_{\mathrm{U}}\) exceeds that of \(I_{\mathrm{C}}\) by
\(\min_{\mu\in\mathcal{T}}\sum_{a,b}\mu_{ab}d^+_{ab}\). This gap is zero
exactly when the same Hall inequalities hold on the cells with
\(d^+_{ab}=0\). Together, (i) and (ii) determine every case of equality,
one-sided equality, and strict inclusion among \(I_{\mathrm{B}}\),
\(I_{\mathrm{C}}\), and \(I_{\mathrm{U}}\).

\end{theorem}

Example 1 illustrates how the restrictions on the joint distribution of
the potential outcomes affect the bounds. Let the mediator take values
in \(\{0,1\}\), with \(P\{M(1)=1\}=P\{M(0)=1\}=1/10\), and let
\(g_0=g_1\) be uniform on three ordered levels. The resulting intervals
are \(I_{\mathrm B}=\{1/2\}\), \(I_{\mathrm C}=[7/15,8/15]\) and
\(I_{\mathrm U}=[1/3,2/3]\) (Supplementary Material C.2 and D.5).
Because the potential mediator values differ with probability at most
\(1/5\), the nested outcomes must coincide for at least four-fifths of
the population. This restriction narrows \(I_{\mathrm C}\) relative to
\(I_{\mathrm U}\). The two unequal mediator pairs have equal
probabilities. Under block independence, their conditional mean scores
sum to one whenever these probabilities are positive. Consequently,
\(P_{\mathrm{med}}=\tfrac12\).\looseness=-1\relax

The inequalities in part (ii) generalise the condition of Hall
(\citeproc{ref-hall1935representatives}{1935}, Theorem 1) to probability
masses. The proof uses the feasibility theorem of Gale
(\citeproc{ref-gale1957flows}{1957}). A condition on the graph of
response coordinates suffices for equality of the corresponding
endpoints in part (i). Take a vertex of \(\mathcal{T}\) that is optimal
for the matching endpoint of \(I_{\mathrm{C}}\), ignore its diagonal
cells, and join \(a\) and \(b\) when cell \((a,b)\) or \((b,a)\) is
positive. Suppose this graph on the response coordinates is a forest,
and at that vertex cells \((a,b)\) and \((b,a)\) do not both have
positive probability unless \(\ell_{ab} = u_{ab}\). Then one joint
distribution of \(V\) has the locally optimal pair distributions as its
margins, by the classical acyclicity result for consistency of marginals
(\citeproc{ref-atserias2020consistency}{Atserias and Kolaitis, 2020}).
Supplementary Material D.4 gives exact criteria for point identification
of each set; binary outcomes satisfy all three criteria, recovering
Equation~\ref{eq-binary}.\looseness=-1\relax

\begingroup\setstretch{1.46}\enlargethispage{.4\baselineskip}

Supplementary Material D.5 gives a family in which, for \(K > J\),
\(I_{\mathrm{B}}\) is strictly narrower than
\(I_{\mathrm{C}} = I_{\mathrm{U}}\).

For finitely many covariate strata with fixed weights, we form the
couplings in \(\mathcal{U}\) within strata. Because the restrictions
apply separately within each covariate stratum, the population endpoints
are weighted averages of the corresponding stratum endpoints. In every
stratum, \(L_{\mathrm B}\geq L_{\mathrm C}\geq L_{\mathrm U}\) and
\(U_{\mathrm B}\leq U_{\mathrm C}\leq U_{\mathrm U}\). Consequently,
with strictly positive stratum weights, two corresponding population
endpoints coincide if and only if they coincide in every stratum.

\subsection{Joint sensitivity on finite supports}\label{sec-joint-tv}

We now allow departures from A1(ii) and joint A2 as well as A5,
retaining treatment exchangeability under A1(i), consistency (A3) and
positivity (A4). The radius \(\delta\) limits departures from the
reference response margins, \(r_M\) limits dependence between potential
mediator values and \(r_Y\) limits dependence between nested outcomes
conditional on unequal mediator values. Index mediator values by \(a,b\)
and outcome values by \(u,v\). Let \(Z_{ab}(u,v)\) be the probability
that \((M(1),M(0))=(a,b)\) and \((W_1,W_0)=(u,v)\) in the given stratum.
Summing over \(v\) and \(u\) gives \(Z^1_{ab}(u)\) and \(Z^0_{ab}(v)\),
respectively. Both arrays sum to the joint probability \(\mu_{ab}\) of
the mediator pair \((a,b)\). When \(\mu_{ab}>0\), dividing by
\(\mu_{ab}\) gives the conditional response margins. For probability
masses \(P\) and \(Q\), write
\(d_{\mathrm{TV}}(P,Q)=\tfrac12\lVert P-Q\rVert_1\) for their total
variation distance, where \(\lVert P-Q\rVert_1\) sums absolute
differences over cells. The radii \(\delta\), \(r_M\), and \(r_Y\) each
lie in \([0,1]\). Conditions (a)--(c) bound each departure, and (d)
enforces compatibility with the observed treated mediator--outcome
distribution.\looseness=-1\relax

\par\endgroup

\begin{enumerate}
\def\labelenumi{(\alph{enumi})}
\tightlist
\item
  \(\mu\in\mathcal T\) and
  \(d_{\mathrm{TV}}(\mu,p_1\otimes p_0)\le r_M\), where
  \(p_1\otimes p_0\) is the product of the two mediator margins.
\item
  For each mediator pair \((a,b)\) with \(\mu_{ab}>0\), the first and
  second outcome margins of \(Z_{ab}/\mu_{ab}\) lie within \(\delta\) in
  total variation of \(g_a\) and \(g_b\), respectively.
\item
  For mediator pairs \((a,b)\) with \(a\ne b\) and \(\mu_{ab}>0\),
  \(Z_{ab}/\mu_{ab}\) lies within \(r_Y\) in total variation of the
  product of its own margins. For \(a=b\), \(Z_{aa}\) is supported on
  \(u=v\).
\item
  For each \(a,u\), \(\sum_b Z^1_{ab}(u)=p_{1a}g_a(u)\).
\end{enumerate}

\begin{theorem}[Sharp joint sensitivity
interval]\protect\hypertarget{thm-joint-tv}{}\label{thm-joint-tv}

Fix a covariate stratum and the radii \((\delta,r_M,r_Y)\). Under A1(i),
A3, A4 and conditions (a)--(d), the identified set for
\(P_{\mathrm{med}}\) is the compact interval \([L_\delta,U_\delta]\)
(with \(r_M\) and \(r_Y\) suppressed). The lower endpoint \(L_\delta\)
and upper endpoint \(U_\delta\) are the minimum and maximum,
respectively, of
\(\sum_{a,b,u,v}\operatorname{score}(u,v)\,Z_{ab}(u,v)\) over the masses
satisfying (a)--(d). Both endpoints and every value between them are
attained by potential outcome distributions that reproduce the observed
distribution and satisfy the stated restrictions.

At \((\delta,r_M,r_Y)=(0,0,0)\), the interval reduces to the A5
reference value with response margins fixed at \(g_j\). At
\((\delta,r_M,r_Y)=(0,1,1)\), the interval is \(I_{\mathrm{C}}\). With
finitely many covariate strata, use the stratum probabilities as
weights. Average the stratum lower endpoints to obtain the population
lower endpoint, and the stratum upper endpoints to obtain the population
upper endpoint.

\end{theorem}

At specified radii \((\delta,r_M,r_Y)\), an upper endpoint below
one-half implies that unfavourable shifts are more probable under every
admissible distribution. A lower endpoint above one-half implies the
reverse. Increasing any radius can only widen the interval or leave it
unchanged. The breakdown frontier
(\citeproc{ref-masten2020frontiers}{Masten and Poirier, 2020})
identifies the combinations of radii at which the interval first
includes one-half. Supplementary Material D.8 gives the proof and
computation.\looseness=-1\relax

\section{Estimation and Inference}\label{sec-estimation}

\begingroup\setstretch{1.46}

Under Theorem~\ref{thm-identification}, we estimate \(P_{\mathrm{med}}\)
by g-computation. Under partial identification, we estimate the two
bound endpoints. Write \(f_M(m \mid x,c;\hat{\boldsymbol{\beta}})\) and
\(f_Y(y \mid x,m,c;\hat{\boldsymbol{\theta}})\) for the fitted
conditional distributions of the mediator and outcome, respectively,
where \(\hat{\boldsymbol{\beta}}\) and \(\hat{\boldsymbol{\theta}}\) are
the corresponding parameter estimates. For each individual \(i\) and
draw \(k = 1,\ldots,R\) at \(C_i\), we sample \(M_{ik}(1)\) and
\(M_{ik}(0)\) independently, then draw one treated outcome at each
mediator value with independent errors. We average
\(\operatorname{score}\bigl(Y_{ik}(1,M_{ik}(1)),Y_{ik}(1,M_{ik}(0))\bigr)\)
over individuals and draws. When the mediator values coincide,
independent draws from their common outcome distribution preserve the
expected score of \(1/2\).\looseness=-1\relax

Suppose the observations are i.i.d., both models are correctly specified
and the parameter estimators are consistent. Let \(h(c,\eta)\) denote
the expected score for one simulated pair given \(C=c\), where \(\eta\)
collects the parameters of both models. Suppose \(h\) is jointly
measurable and \(h(c,\cdot)\) is continuous at the true parameter value
for almost every \(c\) under the distribution of \(C\). Then
\(n^{-1}\sum_{i=1}^n h(C_i,\hat\eta)\) converges in probability to the
functional in Equation~\ref{eq-gformula}. Conditional on the observed
data, the \(nR\) simulated scores are independent and lie in \([0,1]\).
The variance of their average is therefore at most \(1/(4nR)\). Thus, as
\(n\to\infty\), the simulated average is consistent for any fixed
\(R\geq1\), although simulation error can contribute to sampling
variability. For binary outcomes, identified nested margins suffice
without A5 (Equation~\ref{eq-binary}). Under the additive Gaussian
model, with the observed data held fixed, the simulated average
converges as \(R\to\infty\) to Equation~\ref{eq-gauss} evaluated at the
fitted parameters and \(\rho_M=\rho_Y=0\), provided the fitted variance
of \(D\) is positive.\looseness=-1\relax

The R package \texttt{probmed} (\citeproc{ref-probmed}{Tofighi, 2026b})
implements g-computation for Gaussian and Bernoulli outcomes. When
empirical standardisation is needed, \texttt{probmed} samples covariate
vectors with replacement and uses the same vector for both outcomes in
each pair. Conditional on the observed data, the variance of the mean
score for \(B\) independent pairs is at most \(1/(4B)\). With \(B\)
fixed, increasing \(n\) alone need not eliminate simulation error. A
companion manuscript (\citeproc{ref-tofighi2026quantifying}{Tofighi,
2026c}) adapts model-based constrained optimisation to construct
likelihood-ratio confidence intervals under a Gaussian model, evaluates
finite-sample bias and interval coverage, and illustrates estimation and
inference using \texttt{probmed} in psychological
research.\looseness=-1\relax

In the NHEFS application, we resample individuals, refit both models and
evaluate Equation~\ref{eq-gauss} at \(\rho_M=\rho_Y=0\). The 2.5th and
97.5th percentiles of the bootstrap estimates give the 95\% confidence
interval for \(P_{\mathrm{med}}\).\looseness=-1\relax

For finite supports, we substitute observed cell proportions for
population probabilities. For \(I_{\mathrm{U}}\), we solve two
transportation problems using the estimated nested margins. For
\(I_{\mathrm{C}}\), we optimise the outcome coupling for each mediator
pair, then the mediator coupling (Theorem~\ref{thm-transport}). For
\(I_{\mathrm{B}}\), we minimise and maximise the expected score over
response vector distributions at each vertex of the mediator
transportation polytope (Theorem~\ref{thm-classes}). The extreme values
across vertices give the endpoints. Each linear programme for
\(I_{\mathrm B}\) has \(K^J\) variables. The basis search examines
\(\binom{J^2}{2J-1}\) subsets of cells, 126 for \(J=3\) and over two
million for \(J=5\). For the natality data (\(J=3\), \(K=4\), 12 to 15
vertices per stratum), computing all three intervals took less than one
second.\looseness=-1\relax

In Theorem~\ref{thm-joint-tv}, linear programming suffices when
\(\delta=0\) or \(r_Y=1\). Otherwise, the product of unknown conditional
response margins in (c) can make the feasible set nonconvex. For fixed
\(\delta\) and \(r_M\), \(r_Y^\star\) is the smallest \(r_Y\) for which
the interval includes one-half, or \(\infty\) if none exists. We bound
\(r_Y^\star\) by linearising the product and allowing for an error of at
most \(2\delta^2\) in the radius. For the natality data at
\(\delta=1\%\) and \(r_M=0\), we checked these bounds numerically by
solving the original bilinear problem with SCIP (Supplementary Material
D.8).\looseness=-1\relax

Small changes in cell probabilities can change the optimal coupling.
Under the conditions of Theorem 3.1 of Fang and Santos
(\citeproc{ref-fang2019inference}{2019}), standard bootstrap consistency
requires full Hadamard differentiability of the endpoint function
tangentially to the support of the Gaussian limit of the centred and
scaled cell proportion estimates. Multiple optima alone do not imply
failure of differentiability. For binary outcomes with both success
probabilities strictly between zero and one, all couplings give the same
expected score, an affine function of the two probabilities
(Equation~\ref{eq-binary}).\looseness=-1\relax

The numerical delta method of Hong and Li
(\citeproc{ref-hong2018Numerical}{2018}) approximates the directional
derivative by evaluating the endpoint function at estimated and
perturbed cell probabilities. In Section~\ref{sec-simulation}, we
compare joint coverage for both methods in designs with identical
uniform nested outcome margins or rare mediator or outcome
categories.\looseness=-1\relax

\par\endgroup

\section{Joint Coverage of the Lower and Upper
Bounds}\label{sec-simulation}

\begingroup\setstretch{1.36}\setlength{\parskip}{1pt}\relpenalty=10000\relax

We assessed 95\% intervals for both bounds on \(P_{\mathrm{med}}\) in
seven finite-support designs (G1--G7). None of three step sizes for the
numerical delta method met the pilot criterion under block independence
(\(\mathcal B\)). Only \(s_n=n^{-1/4}\) qualified under coordinatewise
independence (\(\mathcal C\)) and unrestricted coupling
(\(\mathcal U\)). We compared both methods for these classes in 1,900
replications per design and sample size (Supplementary Material
E.2).\looseness=-1\relax

We estimated joint coverage as the proportion of intervals containing
both population bounds. To account for Monte Carlo uncertainty, we
required the two-sided 90\% exact binomial confidence interval for
coverage to lie within \([0.93,0.97]\) at every sample size for a given
method, class and design.\looseness=-1\relax

In G2--G4, the two nested outcomes had identical uniform marginal
distributions. At \(n\geq 2,000\), estimated joint coverage ranged from
0.594 to 0.869 for the standard bootstrap and from 0.925 to 0.983 for
the numerical delta method. In all 12 combinations of design, sample
size and class, estimated coverage was closer to 0.95 for the numerical
delta method.\looseness=-1\relax

In G5, one mediator category had probability 0.02 under treatment. At
\(n=500\), estimated coverage for class \(\mathcal C\) was 0.676 for the
numerical delta method and 0.862 for the standard bootstrap. In G6,
based on observed natality cell frequencies, the corresponding estimates
for class \(\mathcal U\) were 0.766 and 0.945 at \(n=3,506,298\). At the
largest sample sizes in G5 and G6, bootstrap coverage ranged from 0.941
to 0.952 across both classes.\looseness=-1\relax

The numerical delta method met the criterion in none of the seven
designs. The standard bootstrap met it only for class \(\mathcal U\) in
G1 and G6. In G1, the binary outcome yields the same bounds in both
classes. We simulated the classes separately. Thus, the difference in
estimated coverage between classes in G1 reflects Monte Carlo variation.
In G6 at \(n=3,506,298\), the 90\% confidence intervals for joint
coverage in both classes lay entirely below \(0.93\) for the numerical
delta method and entirely within \([0.93, 0.97]\) for the standard
bootstrap. At \(n=100,000\), however, the lower limit of the 90\%
confidence interval for standard bootstrap coverage in class
\(\mathcal C\) fell below 0.93. Because neither method met the criterion
for both classes at both sample sizes, we chose to report the natality
bounds without confidence intervals.\looseness=-1\relax

\par\endgroup

\section{Applications}\label{sec-applications}

We examine whether the direction of mediated change depends on how the
potential outcomes are paired. In the smoking cessation analysis, we
vary the correlations in a Gaussian model. In the birth-record analysis,
we compare the bounds under block and coordinatewise
independence.\looseness=-1\relax

\subsection{Weight gain after smoking cessation and blood
pressure}\label{sec-nhefs}

\begingroup\setstretch{1.46}\setlength{\parskip}{1pt}

We use the complete-case extract of the National Health and Nutrition
Examination Survey I Epidemiologic Follow-up Study (NHEFS) distributed
with the R package \texttt{causaldata} version 0.1.4
(\citeproc{ref-causaldata}{Huntington-Klein and Barrett, 2024}). At
baseline (1971--1975), all participants smoked cigarettes and were aged
25--74 years. Treatment \(X\) indicates whether participants reported
having quit smoking by the first follow-up (1982--1984). The mediator
\(M\) is weight change in kilograms from baseline to follow-up, and the
outcome is systolic blood pressure (SBP) at follow-up. Baseline
covariates are sex, race, age, education, smoking intensity, years of
smoking, exercise, physical activity, and weight, with squares of age,
intensity, years of smoking, and weight.\looseness=-1\relax

We fitted the additive Gaussian models in
Section~\ref{sec-identification} to 1,537 individuals with recorded SBP
at follow-up. Of the 1,537 participants, 387 reported quitting and 1,150
did not. Because lower SBP is favourable, we analysed \(-\)SBP. With
treatment fixed at quitting, we compared each individual's potential SBP
under the weight change that would follow quitting with that under the
weight change that would follow continued smoking. Smoking cessation and
weight change were assessed over the same period. The data do not
establish whether quitting preceded the weight change attributed to
cessation or whether that change preceded the SBP
measurement.\looseness=-1\relax

After adjustment for baseline covariates, participants who quit smoking
gained an estimated 3.50 kg more, on average, than those who continued
smoking (Table~\ref{tbl-nhefs}). On the original scale, the estimated
NIE corresponded to an increase in SBP of 0.84 mmHg (95\% confidence
interval {[}0.41, 1.36{]}). Under the identification assumptions,
including A5, the estimated \(P_{\mathrm{med}}\) was 0.486 (95\%
confidence interval {[}0.478, 0.493{]}). Thus, an increase in SBP
through weight change was estimated to be 2.78 percentage points more
probable than a decrease.\looseness=-1\relax

The estimated proportion mediated was 0.46. When we included a
treatment--mediator interaction, the estimated \(P_{\mathrm{med}}\) was
0.483 (\(p=0.48\) for the interaction). With 1,000,000 simulated shifts
based on independent draws from the empirical residual distributions,
the estimate was 0.485 (Monte Carlo standard error 0.0005). For positive
SBP values, \(-\mathrm{SBP}\) and \(-\log(\mathrm{SBP})\) preserve the
same ordering and hence the same \(P_{\mathrm{med}}\). Refitting the
Gaussian outcome model on the transformed scale gave 0.485, compared
with 0.486 for \(-\mathrm{SBP}\).\looseness=-1\relax

At \(\rho_Y=0\), increasing the mediator error correlation \(\rho_M\)
from \(-1\) to 1 reduced the estimate from 0.48619 to 0.48605. At
\(\rho_M=\rho_Y=0\), mediator error accounted for approximately 1\% of
the variance of the mediated shift in Equation~\ref{eq-gauss}. With
independent outcome errors, optimisation over mediator couplings on 100,
200 or 400 equally weighted quantile points per margin gave {[}0.4860,
0.4863{]} to four decimal places.\looseness=-1\relax

The estimate was more sensitive to the outcome error correlation
\(\rho_Y\) (Supplementary Figure 5). At \(\rho_M=0\), increasing
\(\rho_Y\) from 0 to 1 reduced the estimate from 0.486 to 0.367. At the
fitted parameter values, the maximum over Gaussian couplings was 0.490.
Thus, an increase in SBP was more probable than a decrease throughout
this family. With the same fitted Gaussian margins, the attainable range
in class \(\mathcal A\) was \([0,1-L_{\mathrm G})\), where
\(1-L_{\mathrm G}\approx 0.9804\). The fitted margins alone therefore do
not determine which direction is more probable.\looseness=-1\relax

\par\endgroup

\subsection{Pre-pregnancy smoking, gestational age, and the Apgar
score}\label{sec-natality}

The second application uses the 2021 natality public-use file of the
National Center for Health Statistics. We analyse 3,506,298 singleton
live births with recorded pre-pregnancy smoking, gestational age,
five-minute Apgar score, maternal age, and live-birth order. Treatment
is any cigarette smoking in the three months before pregnancy. The
mediator is gestational age in three categories (at most 33, 34 to 36,
and at least 37 weeks). The outcome is the five-minute Apgar score in
four ordered categories (0 to 3, 4 to 6, 7 to 8, and 9 to 10), with
larger values favourable. With pre-pregnancy smoking fixed at \(X=1\),
we compare the potential Apgar categories under the gestational ages
that would follow smoking and no smoking, respectively. A higher
category under the former constitutes a favourable shift. We stratify
births by maternal age (under 35 or 35 and older) and parity (first or
later birth). Within each stratum, we estimate the conditional
distributions from the observed cell frequencies. We weight each
stratum's estimates by its share of births in the analysis. A causal
interpretation requires, among other conditions, single-world
ignorability (A1) given maternal age and parity. Conditioning on live
birth may induce selection bias. We use this application to illustrate
how coupling assumptions affect identification.\looseness=-1\relax

Under A5, the estimated \(P_{\mathrm{med}}\) was 0.4947
(Table~\ref{tbl-natality}). At the observed cell frequencies, the
interval under block independence, {[}0.4889, 0.4981{]}, excluded
one-half. Under coordinatewise independence, the interval widened to
{[}0.48776, 0.50021{]}. At its upper endpoint, a favourable mediated
shift was approximately 0.04 percentage points more probable than an
unfavourable shift. Thus, relaxing block independence allowed only a
small reversal. Unrestricted coupling of the nested margins widened the
interval further to {[}0.4797, 0.5082{]}.\looseness=-1\relax

The intervals widened in this order in every stratum. For first births
to mothers under 35, both \(I_{\mathrm B}\) and \(I_{\mathrm C}\)
included one-half. In the other three strata, both lay below one-half.
We report plug-in estimates without confidence intervals for the reasons
given in Section~\ref{sec-simulation}.\looseness=-1\relax

\begin{figure}[!t]

\centering{

\includegraphics[width=1\linewidth,height=\textheight,keepaspectratio,alt={In panel A, with Apgar margins fixed, the mediator coupling radius must reach about 2.3\% before the estimated range can include one-half, even with unrestricted outcome coupling. In panel B, allowing larger changes in the Apgar margins reduces the outcome coupling radius required to include one-half.}]{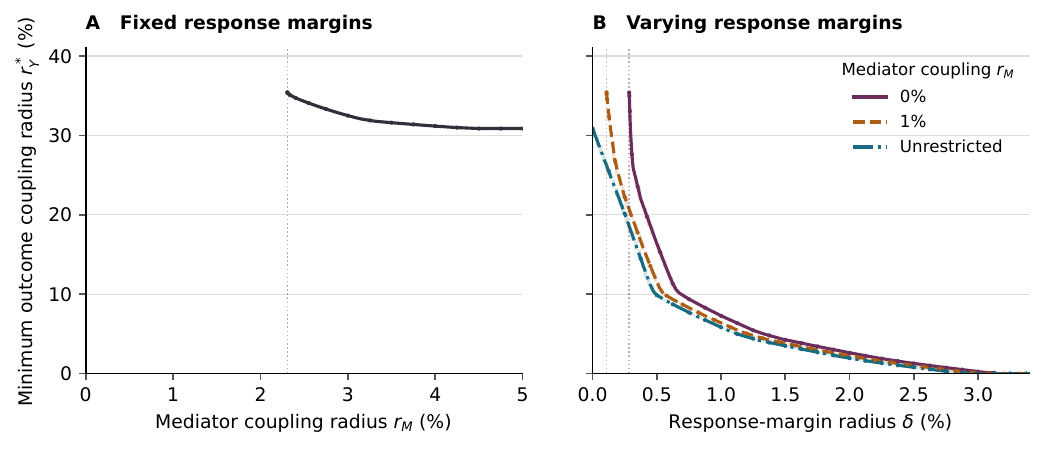}

}

\caption{\label{fig-natality-frontier}Sensitivity thresholds in the
birth-record analysis. Panel A varies the mediator coupling radius
\(r_M\) with fixed Apgar margins (\(\delta=0\)). Panel B varies the
maximum departure \(\delta\) from the reference Apgar margins for
\(r_M=0\), \(r_M=1\%\) and unrestricted mediator coupling. In both
panels, \(r_Y^\star\) is the smallest outcome coupling radius for which
the estimated interval for \(P_{\mathrm{med}}\) includes one-half.
Dotted vertical lines mark thresholds with unrestricted outcome
coupling. Curves connect bracket midpoints. Shaded bands bound
\(r_Y^\star\) between evaluated radii by monotonicity. The calculations
account for linearisation error when \(\delta>0\) (Supplementary
Material D.8).\\
{Alt text: In panel A, with Apgar margins fixed, the mediator coupling
radius must reach about 2.3\% before the estimated range can include
one-half, even with unrestricted outcome coupling. In panel B, allowing
larger changes in the Apgar margins reduces the outcome coupling radius
required to include one-half.}}

\end{figure}

We next examined when favourable and unfavourable shifts could be
equally probable. We applied Theorem~\ref{thm-joint-tv} with common
radii across strata and weighted endpoints by observed birth shares.
Because the A5 estimate remains feasible and lies below one-half, the
interval contains one-half if and only if its upper endpoint is at least
one-half (Figure~\ref{fig-natality-frontier}).\looseness=-1\relax

With independent potential gestational-age categories (\(r_M=0\)) and
\(\delta=1\%\), the upper endpoint was below one-half at \(r_Y=7.25\%\).
At \(r_Y=7.31\%\), a feasible coupling gave a score above one-half.
Thus, the smallest outcome coupling radius compatible with equal
probabilities lies in \((7.25\%,7.31\%]\).\looseness=-1\relax

Within each gestational-age category, we compared the Apgar distribution
among smokers in each maternal-age and birth-order stratum with that
pooled across strata. The birth-weighted mean total variation distance
was 1.5\%. This average provides a reference for \(\delta\), which
bounds each conditional margin's departure from its reference
distribution for every mediator pair with positive probability
(Supplementary Material D.8).\looseness=-1\relax

The observed data do not identify the sensitivity parameters. At the
observed cell frequencies, Figure~\ref{fig-natality-frontier} shows when
equal probabilities are compatible with the restrictions. The analysis
retains treatment exchangeability given maternal age and parity and does
not address selection bias from restriction to live
births.\looseness=-1\relax

\setlength{\parskip}{3pt plus 1pt minus 1pt}

\section{Discussion}\label{sec-discussion}

The natural indirect effect (NIE) describes the average change in the
outcome through the mediator, whereas \(P_{\mathrm{med}}\) is the
probability of a favourable mediated shift plus half the probability of
a tie. For a binary outcome coded 1 for a favourable response, the
risk-difference NIE and \(P_{\mathrm{med}}\) provide equivalent
information when evaluated at the same treatment level. For outcomes
with three or more ordered values, however, a positive NIE can occur
even when unfavourable mediated shifts are more probable than favourable
shifts (Table~\ref{tbl-nie}, scenario C). Because the comparison of the
two nested potential outcomes depends only on their ordering,
\(P_{\mathrm{med}}\) is invariant to strictly increasing transformations
of the outcome.\looseness=-1\relax

For outcomes with three or more ordered values, the distinction between
the NIE and \(P_{\mathrm{med}}\) also extends to their identification.
Although the difference between the marginal means of \(Y_1\) and
\(Y_0\) determines the NIE, identification of \(P_{\mathrm{med}}\)
generally requires additional information about their joint
distribution. Under A1--A4 and the conditional distribution equalities
for the nested outcomes, the two marginal distributions are identified.
Assumption A5 further specifies the dependence between the potential
mediator values and the conditional dependence between the nested
outcomes when the mediator values differ. Together, these assumptions
identify \(P_{\mathrm{med}}\)
(Theorem~\ref{thm-identification}).\looseness=-1\relax

Because the independence conditions in A5 cannot generally be verified
from the observed data, we examined the extent to which
\(P_{\mathrm{med}}\) is identified without A5. For Gaussian mediator and
conditional outcome distributions, we derived the exact attainable range
of \(P_{\mathrm{med}}\) without requiring a Gaussian coupling. For
finite mediator and outcome supports, we derived sharp bounds under
block and coordinatewise independence and characterised the conditions
under which their lower or upper endpoints coincide. By comparison, the
bounds obtained by considering all couplings of the nested margins need
not be attainable under the restrictions imposed by the mediation
model.\looseness=-1\relax

The birth-record analysis illustrates the substantive implications of
these restrictions. For all births combined, the estimated upper bound
for \(P_{\mathrm{med}}\) was 0.4981 under block independence and 0.5002
under coordinatewise independence (Table~\ref{tbl-natality}). Thus, at
the observed cell frequencies, block independence implied that
unfavourable mediated shifts were more probable than favourable shifts,
whereas coordinatewise independence allowed either direction. Given that
the observed data do not determine the cross-world dependence,
researchers who rely on A5 for point identification should examine how
sensitive their conclusions are to departures from A5.
Figure~\ref{fig-natality-frontier} illustrates how the magnitude of the
departure required for \(P_{\mathrm{med}}=1/2\) depends on the
restrictions placed on the conditional response distributions. The joint
sensitivity analysis in Theorem~\ref{thm-joint-tv} also accommodates
departures from A1(ii) and joint A2 while retaining treatment
exchangeability given the measured covariates, an assumption the
observed data cannot verify.\looseness=-1\relax

\begingroup\setstretch{1.55}

Our characterisation of the conditions under which the bound endpoints
coincide is limited to finite mediator and outcome supports and finitely
many covariate strata. Extending this characterisation to continuous
supports would require accounting for equal potential mediator values
and selecting couplings measurably across covariate strata. A related
question is the extent to which restrictions on positive dependence
narrow the bounds. In addition to these identification problems, further
work is needed on semiparametric estimation of the identifying
functional in Theorem~\ref{thm-identification} and inference for the
bound endpoints. In our simulations, neither method met the joint
coverage criterion across all seven designs. In G2--G4 at
\(n\geq 2,000\), estimated coverage was closer to 0.95 for the numerical
delta method than for the standard bootstrap. The reverse held at the
largest sample sizes in G5 and G6, where some categories were rare.
Further research is needed to determine when each method provides
reliable joint coverage.\looseness=-1\relax

\par\endgroup
\begingroup\clubpenalty=10000\relax\hyphenpenalty=10000\relax\widowpenalties 3 10000 10000 0\relax

In the three populations in Table~\ref{tbl-nie}, the average mediated
gain was five units, although the proportion of individuals experiencing
a gain ranged from one-quarter to one. In Scenario C, for example,
three-quarters of the individuals experienced a loss despite the
positive average mediated gain. When differences in outcome means have a
substantive interpretation, the NIE describes the average change in the
outcome through the mediator. The bounds on \(P_{\mathrm{med}}\)
indicate whether the observed distribution and the assumptions suffice
to determine which direction of mediated change is more
probable.\looseness=-1\relax

\par\endgroup

\section*{Data Availability}\label{data-availability}
\addcontentsline{toc}{section}{Data Availability}

The smoking cessation analysis uses the \texttt{nhefs\_complete} data
set distributed with the R package \texttt{causaldata} version 0.1.4
(\citeproc{ref-causaldata}{Huntington-Klein and Barrett, 2024}). We
excluded observations with missing systolic blood pressure. The natality
analysis uses birth counts aggregated from the
\href{https://www.cdc.gov/nchs/data_access/vitalstatsonline.htm}{2021
natality public-use file} distributed by the National Center for Health
Statistics. The aggregated birth counts, analysis code and simulation
records for the present article are not included in this preprint. The
Figshare collection (\citeproc{ref-tofighi2026collection}{Tofighi,
2026a}) contains the Imagery data, R code and Gaussian simulation
results for the companion article.

\section*{Acknowledgements}\label{acknowledgements}
\addcontentsline{toc}{section}{Acknowledgements}

The companion manuscript (\citeproc{ref-tofighi2026quantifying}{Tofighi,
2026c}) cites this article as the original source of the probability of
mediated shift and draws on the identification results and sharp bounds
derived here. It develops constrained likelihood inference for
\(P_{\mathrm{med}}\) and illustrates its use in the social sciences. The
two articles share basic properties of \(P_{\mathrm{med}}\), the
examples in Table~\ref{tbl-nie}, three counterexamples and parts of the
identification argument and supplementary proofs.

I developed the theoretical framework and derived and verified the
mathematical results. Under my direction, OpenAI Codex Sol and
Anthropic's Claude Sonnet and Opus assisted with R programming,
numerical checks, and editing for grammar and language. I reviewed the
AI-assisted work and take full responsibility for the manuscript.

This research received no specific grant from any funding agency in the
public, commercial, or not-for-profit sectors.

\section*{References}\label{references}
\addcontentsline{toc}{section}{References}

\protect\phantomsection\label{refs}

\clearpage

\section*{Tables}\label{tables}
\addcontentsline{toc}{section}{Tables}

\setlength{\abovecaptionskip}{5pt}
\setlength{\tabcolsep}{2.5pt}
\setlength{\LTpre}{0pt}
\setlength{\LTpost}{0pt}
\renewcommand{\arraystretch}{0.75}

\begin{longtable}[]{@{}
  >{\raggedright\arraybackslash}p{(\linewidth - 6\tabcolsep) * \real{0.1300}}
  >{\raggedright\arraybackslash}p{(\linewidth - 6\tabcolsep) * \real{0.7100}}
  >{\raggedleft\arraybackslash}p{(\linewidth - 6\tabcolsep) * \real{0.0800}}
  >{\raggedleft\arraybackslash}p{(\linewidth - 6\tabcolsep) * \real{0.0800}}@{}}
\caption{Three populations with the same natural indirect effect and
different values of \(P_{\mathrm{med}}\). Shifts are in outcome units.
All illustrated shifts are nonzero, and \(P_{\mathrm{med}}\) is
therefore the proportion with a positive
shift.}\label{tbl-nie}\tabularnewline
\toprule\noalign{}
\begin{minipage}[b]{\linewidth}\raggedright
Scenario
\end{minipage} & \begin{minipage}[b]{\linewidth}\raggedright
Mediated shift \(D\)
\end{minipage} & \begin{minipage}[b]{\linewidth}\raggedleft
NIE
\end{minipage} & \begin{minipage}[b]{\linewidth}\raggedleft
\(P_{\mathrm{med}}\)
\end{minipage} \\
\midrule\noalign{}
\endfirsthead
\toprule\noalign{}
\begin{minipage}[b]{\linewidth}\raggedright
Scenario
\end{minipage} & \begin{minipage}[b]{\linewidth}\raggedright
Mediated shift \(D\)
\end{minipage} & \begin{minipage}[b]{\linewidth}\raggedleft
NIE
\end{minipage} & \begin{minipage}[b]{\linewidth}\raggedleft
\(P_{\mathrm{med}}\)
\end{minipage} \\
\midrule\noalign{}
\endhead
\bottomrule\noalign{}
\endlastfoot
A & A gain of 5 for every person & 5.0 & 1.00 \\
B & A gain of 14 for half; a loss of 4 for the other half & 5.0 &
0.50 \\
C & A gain of 26 for a quarter; a loss of 2 for three quarters & 5.0 &
0.25 \\
\end{longtable}

\setlength{\tabcolsep}{6pt}

\begin{longtable}[]{@{}lrr@{}}
\caption{Mediated effect of quitting smoking on \(-\)SBP through weight
change in the NHEFS (\(n = 1537\)). The final column gives 95\%
percentile bootstrap confidence intervals based on 2,000 resamples. The
last three rows give ranges of \(P_{\mathrm{med}}\) at the fitted
parameter values. At the fitted parameters, the class \(\mathcal A\)
upper limit \(1-L_{\mathrm G}\approx 0.9804\) is not
attained.}\label{tbl-nhefs}\tabularnewline
\toprule\noalign{}
Quantity & Estimate & 95\% interval \\
\midrule\noalign{}
\endfirsthead
\toprule\noalign{}
Quantity & Estimate & 95\% interval \\
\midrule\noalign{}
\endhead
\bottomrule\noalign{}
\endlastfoot
\(\beta_1\), quitting \(\to\) weight change (kg) & 3.50 & \\
\(\theta_2\), weight change \(\to -\)SBP (mmHg per kg) & -0.241 & \\
NIE (\(-\)SBP, mmHg) & -0.84 & {[}-1.36, -0.41{]} \\
\(P_{\mathrm{med}}\) under A5 & 0.486 & {[}0.478, 0.493{]} \\
Gaussian couplings, all \((\rho_M, \rho_Y)\) & {[}0.000, 0.490{]} & \\
Couplings of nested margins (Proposition~\ref{prp-coupling}) & {[}0.000,
0.980{]} & \\
Class \(\mathcal A\) (Supplementary Material C.3) &
\([0,1-L_{\mathrm G})\) & \\
\end{longtable}

\setlength{\tabcolsep}{1.8pt}

\begin{longtable}[]{@{}
  >{\raggedright\arraybackslash}p{(\linewidth - 10\tabcolsep) * \real{0.2000}}
  >{\raggedleft\arraybackslash}p{(\linewidth - 10\tabcolsep) * \real{0.1200}}
  >{\raggedleft\arraybackslash}p{(\linewidth - 10\tabcolsep) * \real{0.0800}}
  >{\raggedleft\arraybackslash}p{(\linewidth - 10\tabcolsep) * \real{0.2000}}
  >{\raggedleft\arraybackslash}p{(\linewidth - 10\tabcolsep) * \real{0.2000}}
  >{\raggedleft\arraybackslash}p{(\linewidth - 10\tabcolsep) * \real{0.2000}}@{}}
\caption{Natality: \(P_{\mathrm{med}}\) for the five-minute Apgar score
through gestational age, under A5 and over the three classes of
couplings, by maternal age and parity. The A5 column gives the score
under product draws at the observed cell frequencies. The three ranges
use the same frequencies and the optimisation procedures in
Section~\ref{sec-estimation}.}\label{tbl-natality}\tabularnewline
\toprule\noalign{}
\begin{minipage}[b]{\linewidth}\raggedright
Stratum
\end{minipage} & \begin{minipage}[b]{\linewidth}\raggedleft
Births
\end{minipage} & \begin{minipage}[b]{\linewidth}\raggedleft
A5
\end{minipage} & \begin{minipage}[b]{\linewidth}\raggedleft
\(I_{\mathrm{B}}\)
\end{minipage} & \begin{minipage}[b]{\linewidth}\raggedleft
\(I_{\mathrm{C}}\)
\end{minipage} & \begin{minipage}[b]{\linewidth}\raggedleft
\(I_{\mathrm{U}}\)
\end{minipage} \\
\midrule\noalign{}
\endfirsthead
\toprule\noalign{}
\begin{minipage}[b]{\linewidth}\raggedright
Stratum
\end{minipage} & \begin{minipage}[b]{\linewidth}\raggedleft
Births
\end{minipage} & \begin{minipage}[b]{\linewidth}\raggedleft
A5
\end{minipage} & \begin{minipage}[b]{\linewidth}\raggedleft
\(I_{\mathrm{B}}\)
\end{minipage} & \begin{minipage}[b]{\linewidth}\raggedleft
\(I_{\mathrm{C}}\)
\end{minipage} & \begin{minipage}[b]{\linewidth}\raggedleft
\(I_{\mathrm{U}}\)
\end{minipage} \\
\midrule\noalign{}
\endhead
\bottomrule\noalign{}
\endlastfoot
Under 35, first & 1,212,799 & 0.4970 & {[}0.4918, 0.5006{]} & {[}0.4906,
0.5028{]} & {[}0.4801, 0.5132{]} \\
Under 35, later & 1,603,206 & 0.4948 & {[}0.4900, 0.4974{]} & {[}0.4889,
0.4995{]} & {[}0.4829, 0.5053{]} \\
35 or older, first & 162,413 & 0.4904 & {[}0.4804, 0.4970{]} &
{[}0.4795, 0.4992{]} & {[}0.4681, 0.5102{]} \\
35 or older, later & 527,880 & 0.4899 & {[}0.4816, 0.4945{]} &
{[}0.4805, 0.4968{]} & {[}0.4724, 0.5047{]} \\
All births & 3,506,298 & 0.4947 & {[}0.4889, 0.4981{]} & {[}0.4878,
0.5002{]} & {[}0.4797, 0.5082{]} \\
\end{longtable}


\begin{CSLReferences}{1}{1}
\bibitem[\citeproctext]{ref-atserias2020consistency}
Atserias, A. and Kolaitis, P. G. (2020) Consistency, acyclicity, and
positive semirings. arXiv:2009.09488. Available at:
\url{https://arxiv.org/abs/2009.09488}.

\bibitem[\citeproctext]{ref-dawid2016mediation}
Dawid, A. P., Murtas, R. and Musio, M. (2016) Bounding the probability
of causation in mediation analysis. In \emph{Topics on Methodological
and Applied Statistical Inference} (eds T. Di Battista, E. Moreno, and
W. Racugno), pp. 75--84. Cham: Springer. DOI:
\href{https://doi.org/10.1007/978-3-319-44093-4_8}{10.1007/978-3-319-44093-4\_8}.

\bibitem[\citeproctext]{ref-fan2010}
Fan, Y. and Park, S. S. (2010) Sharp bounds on the distribution of
treatment effects and their statistical inference. \emph{Econometric
Theory}, \textbf{26}, 931--951. DOI:
\href{https://doi.org/10.1017/S0266466609990168}{10.1017/S0266466609990168}.

\bibitem[\citeproctext]{ref-fang2019inference}
Fang, Z. and Santos, A. (2019) Inference on directionally differentiable
functions. \emph{The Review of Economic Studies}, \textbf{86}, 377--412.
DOI:
\href{https://doi.org/10.1093/restud/rdy049}{10.1093/restud/rdy049}.

\bibitem[\citeproctext]{ref-fay2018wmw}
Fay, M. P., Brittain, E. H., Shih, J. H., et al. (2018) Causal estimands
and confidence intervals associated with {Wilcoxon}--{Mann}--{Whitney}
tests in randomized experiments. \emph{Statistics in Medicine},
\textbf{37}, 2923--2937. DOI:
\href{https://doi.org/10.1002/sim.7799}{10.1002/sim.7799}.

\bibitem[\citeproctext]{ref-frangakis2002}
Frangakis, C. E. and Rubin, D. B. (2002) Principal stratification in
causal inference. \emph{Biometrics}, \textbf{58}, 21--29. DOI:
\href{https://doi.org/10.1111/j.0006-341X.2002.00021.x}{10.1111/j.0006-341X.2002.00021.x}.

\bibitem[\citeproctext]{ref-gale1957flows}
Gale, D. (1957) A theorem on flows in networks. \emph{Pacific Journal of
Mathematics}, \textbf{7}, 1073--1082. DOI:
\href{https://doi.org/10.2140/pjm.1957.7.1073}{10.2140/pjm.1957.7.1073}.

\bibitem[\citeproctext]{ref-hall1935representatives}
Hall, P. (1935) On representatives of subsets. \emph{Journal of the
London Mathematical Society}, \textbf{s1-10}, 26--30. DOI:
\href{https://doi.org/10.1112/jlms/s1-10.37.26}{10.1112/jlms/s1-10.37.26}.

\bibitem[\citeproctext]{ref-hong2018Numerical}
Hong, H. and Li, J. (2018) The numerical delta method. \emph{Journal of
Econometrics}, \textbf{206}, 379--394. DOI:
\href{https://doi.org/10.1016/j.jeconom.2018.06.007}{10.1016/j.jeconom.2018.06.007}.

\bibitem[\citeproctext]{ref-causaldata}
Huntington-Klein, N. and Barrett, M. (2024) \emph{{causaldata}: Example
Data Sets for Causal Inference Textbooks}. DOI:
\href{https://doi.org/10.32614/CRAN.package.causaldata}{10.32614/CRAN.package.causaldata}.

\bibitem[\citeproctext]{ref-imai2010}
Imai, K., Keele, L. and Yamamoto, T. (2010) Identification, inference
and sensitivity analysis for causal mediation effects. \emph{Statistical
Science}, \textbf{25}, 51--71. DOI:
\href{https://doi.org/10.1214/10-STS321}{10.1214/10-STS321}.

\bibitem[\citeproctext]{ref-lai2025crossworld}
Lai, E.-Y., Yu, J.-C. and Huang, Y.-T. (2026) Reframing cross-world
independence in multimediator causal models. {arXiv} preprint,
{arXiv}:2510.14559v2. Available at:
\url{https://arxiv.org/abs/2510.14559v2}.

\bibitem[\citeproctext]{ref-lu2018ordinal}
Lu, J., Ding, P. and Dasgupta, T. (2018) Treatment effects on ordinal
outcomes: Causal estimands and sharp bounds. \emph{Journal of
Educational and Behavioral Statistics}, \textbf{43}, 540--567. DOI:
\href{https://doi.org/10.3102/1076998618776435}{10.3102/1076998618776435}.

\bibitem[\citeproctext]{ref-lu2020ordinal}
Lu, J., Zhang, Y. and Ding, P. (2020) Sharp bounds on the relative
treatment effect for ordinal outcomes. \emph{Biometrics}, \textbf{76},
664--669. DOI:
\href{https://doi.org/10.1111/biom.13148}{10.1111/biom.13148}.

\bibitem[\citeproctext]{ref-makarov1982}
Makarov, G. D. (1982) Estimates for the distribution function of a sum
of two random variables when the marginal distributions are fixed.
\emph{Theory of Probability \& Its Applications}, \textbf{26}, 803--806.
DOI: \href{https://doi.org/10.1137/1126086}{10.1137/1126086}.

\bibitem[\citeproctext]{ref-masten2020frontiers}
Masten, M. A. and Poirier, A. (2020) Inference on breakdown frontiers.
\emph{Quantitative Economics}, \textbf{11}, 41--111. DOI:
\href{https://doi.org/10.3982/QE1288}{10.3982/QE1288}.

\bibitem[\citeproctext]{ref-miles2017partial}
Miles, C. H., Kanki, P., Meloni, S., et al. (2017) On partial
identification of the natural indirect effect. \emph{Journal of Causal
Inference}, \textbf{5}, 20160004. DOI:
\href{https://doi.org/10.1515/jci-2016-0004}{10.1515/jci-2016-0004}.

\bibitem[\citeproctext]{ref-murtas2017bounds}
Murtas, R., Dawid, A. P. and Musio, M. (2017) New bounds for the
probability of causation in mediation analysis. {arXiv} preprint,
{arXiv}:1706.04857. Available at:
\url{https://arxiv.org/abs/1706.04857}.

\bibitem[\citeproctext]{ref-pearl2001}
Pearl, J. (2001) Direct and indirect effects. In: \emph{{Proceedings of
the Seventeenth Conference on Uncertainty in Artificial Intelligence}},
pp. 411--420. San Francisco, CA: Morgan Kaufmann.

\bibitem[\citeproctext]{ref-robins1992}
Robins, J. M. and Greenland, S. (1992) Identifiability and
exchangeability for direct and indirect effects. \emph{Epidemiology},
\textbf{3}, 143--155. DOI:
\href{https://doi.org/10.1097/00001648-199203000-00013}{10.1097/00001648-199203000-00013}.

\bibitem[\citeproctext]{ref-rubinstein2025}
Rubinstein, M., Cuellar, M. and Malinsky, D. (2025) Mediated
probabilities of causation. \emph{Journal of Causal Inference},
\textbf{13}, 20240019. DOI:
\href{https://doi.org/10.1515/jci-2024-0019}{10.1515/jci-2024-0019}.

\bibitem[\citeproctext]{ref-tian2000}
Tian, J. and Pearl, J. (2000) Probabilities of causation: Bounds and
identification. \emph{Annals of Mathematics and Artificial
Intelligence}, \textbf{28}, 287--313. DOI:
\href{https://doi.org/10.1023/A:1018912507879}{10.1023/A:1018912507879}.

\bibitem[\citeproctext]{ref-tofighi2026collection}
Tofighi, D. (2026a) {Probability of Mediated Shift}: Empirical analyses
and {Gaussian} simulation results. Figshare. DOI:
\href{https://doi.org/10.6084/m9.figshare.c.8905582.v1}{10.6084/m9.figshare.c.8905582.v1}.

\bibitem[\citeproctext]{ref-probmed}
Tofighi, D. (2026b) \emph{{probmed}: Probabilistic Effect Sizes for
Causal Mediation Analysis}. R package version 0.4.2. Available at:
\url{https://github.com/Data-Wise/probmed}.

\bibitem[\citeproctext]{ref-tofighi2026quantifying}
Tofighi, D. (2026c) Quantifying the mechanism: The probability of
mediated shift as a measure of stochastic superiority and scale-free
effect size. Manuscript in preparation. {Department of Mathematics and
Statistics, University of New Mexico}.

\bibitem[\citeproctext]{ref-tong2025}
Tong, J., Kahan, B. C., Harhay, M. O., et al. (2025) Semiparametric
principal stratification analysis beyond monotonicity. \emph{Statistica
Sinica}.

\bibitem[\citeproctext]{ref-vanderweele2015}
VanderWeele, T. J. (2015) \emph{Explanation in Causal Inference: Methods
for Mediation and Interaction}. New York, NY: Oxford University Press.

\bibitem[\citeproctext]{ref-vargha2000}
Vargha, A. and Delaney, H. D. (2000) A critique and improvement of the
{CL} common language effect size statistics of {McGraw} and {Wong}.
\emph{Journal of Educational and Behavioral Statistics}, \textbf{25},
101--132. DOI:
\href{https://doi.org/10.3102/10769986025002101}{10.3102/10769986025002101}.

\bibitem[\citeproctext]{ref-yu2025mannwhitney}
Yu, A., Ge, L. and Elwert, F. (2025) Detecting and understanding the
difference between natural mediation effects and their randomized
interventional analogues. {arXiv} preprint, {arXiv}:2407.02671v2.
Available at: \url{https://arxiv.org/abs/2407.02671v2}.

\end{CSLReferences}
\end{document}


\maketitle

Results are numbered as in the main text; results stated only in this
supplement carry the prefix S. Throughout, \(X \in \{0,1\}\), \(M\),
\(Y\), and \(C\) denote observed treatment, mediator, outcome, and
pretreatment covariates, with potential mediators \(M(j)\), controlled
outcomes \(Y(x,m)\), nested outcomes \(Y_j = Y(1,M(j))\) (\(j=0,1\)),
and \(\indep\) for independence. Write \(\mathbb{I}(A)\) for the
indicator of \(A\); then
\(\operatorname{score}(u,v) = \mathbb{I}(u>v) + \tfrac12\mathbb{I}(u=v)\)
satisfies \(\operatorname{score}(u,v) + \operatorname{score}(v,u) = 1\)
for all \(u, v\).

\section{Supplementary Material A: Proof of Theorem
1}\label{supplementary-material-a-proof-of-theorem-1}

\emph{Proof.} Let \(g\) be a measurable transformation that is strictly
monotone on a set \(S\) with \(P(Y_1\in S,Y_0\in S)=1\). Write
\(\tilde Y_j=g(Y_j)\) for \(j=0,1\). Because \(g\) is injective on
\(S\), \[
P(\tilde Y_1=\tilde Y_0)=P(Y_1=Y_0).
\]

If \(g\) is strictly increasing on \(S\), then
\(P(\tilde Y_1>\tilde Y_0)=P(Y_1>Y_0)\). Invariance follows from
Definition 1.

If \(g\) is strictly decreasing on \(S\), then
\(P(\tilde Y_1>\tilde Y_0)=P(Y_1<Y_0)\). Consequently, \[
\begin{aligned}
&P(\tilde Y_1>\tilde Y_0)+\tfrac12P(\tilde Y_1=\tilde Y_0)\\
&\quad=P(Y_1<Y_0)+\tfrac12P(Y_1=Y_0)\\
&\quad=1-P_{\mathrm{med}}.\qquad\square
\end{aligned}
\]

\section{Supplementary Material B: Point
Identification}\label{supplementary-material-b-point-identification}

This appendix establishes the identification results in Section 3 and
shows why containment of the mediator supports does not suffice for A4.

Consider the causal graph with arrows \(C\to(X,M,Y)\), \(X\to(M,Y)\) and
\(M\to Y\). A finest fully randomised causally interpretable structured
tree graph (FFRCISTG) implies A1 without implying A2
(\citeproc{ref-robins2011}{Robins and Richardson, 2011}). Under a
nonparametric structural equation model with independent errors
(NPSEM-IE), the response process \(\{Y(1,m)\}_m\) is independent of the
pair \((M(1),M(0))\) given \(C\). This block independence condition is
stronger than the corresponding coordinatewise independence condition in
A2. With jointly measurable structural functions and under A4, the
NPSEM-IE also implies the conditional distribution equalities for the
nested outcomes. Neither causal model determines the joint distribution
of the two potential mediators.

Proposition 1(ii) establishes a further restriction on the
response-function representation. Let \(\nu_{x,c}\) denote the
conditional distribution of \(M(x)\) given \(C=c\). Under
\(\nu_{0,c}\ll\nu_{1,c}\) for almost every \(c\) and A5, the conditional
distribution \(G(m,c)\) in Proposition 1(ii) is a point mass for almost
every \(m\) under the atomless component of \(\nu_{0,c}\), in almost
every covariate stratum.

For finite mediator and outcome supports, A1--A4 together with block
independence yield the identified set \(I_{\mathrm B}\) in Section 4.2
without imposing A5. For binary outcomes, the two endpoints coincide.

\subsection{B.1 Proof of Proposition
1}\label{b.1-proof-of-proposition-1}

\emph{Proof.} \emph{Part 1 (Two models with one observed distribution).}
Take \(C = \emptyset\), \(X \sim \text{Bernoulli}(0.5)\), and
independent \(\text{Uniform}(0,1)\) variables \(M(1), M(0), Z_1, Z_2\)
independent of \(X\). Set \(Y(0,m) = Z_2\) for all \(m\), and \[
Y(1,m) = \begin{cases}
Z_1, & m = M(1), \\
0 \text{ (Model II) or } Z_2 \text{ (Model I)}, & m = M(0) \ne M(1), \\
Z_2, & \text{otherwise.}
\end{cases}
\] Both constructions are jointly measurable in \((m, \omega)\). Because
\(P\{M(x) = m\} = 0\) for each fixed \(m\), every finite vector
\((Y(1,t_1),\ldots,Y(1,t_k))\) equals \((Z_2,\ldots,Z_2)\) almost surely
and is independent of \((M(1),M(0))\), establishing fixed-\(m\) A1 and
joint A2; A3 holds by construction, A4 by uniform mediators, and A5(i)
by independence. Given \((M(1), M(0))\), \((Y_1, Y_0)\) equals
\((Z_1, Z_2)\) in Model I and \((Z_1, 0)\) in Model II, establishing
A5(ii) in both. Both models induce the same observed distribution
(\(Y = Z_1\) if \(X=1\), \(Y = Z_2\) if \(X=0\), \(Y \indep M \mid X\)),
yet \((P_{\mathrm{med}}, \mathrm{NIE})\) equals \((0.5, 0)\) in Model I
and \((1, 0.5)\) in Model II.

\emph{Part 2 (Response-function representation).} We first show that the
response function admits a representation using a latent variable with a
standard Borel state space. Every set in
\(\mathcal B(\mathcal M)\otimes\mathcal F\) belongs to the
\(\sigma\)-field generated by a countable collection of measurable
rectangles, because the sets with this property form a \(\sigma\)-field
containing all measurable rectangles. Apply this argument to the sets
\(\{(m,u):f(m,u)\leq q\}\) for \(q\in\mathbb Q\). Let \(B_1,B_2,\ldots\)
denote the sets in \(\mathcal F\) appearing as the second factors of
these rectangles. Define \[
T(u)=\bigl(\mathbb I_{B_n}(u)\bigr)_{n\geq1},
\qquad Z=T(U).
\]

The function \(f\) is measurable with respect to the \(\sigma\)-field
generated by the map \((m,u)\mapsto(m,T(u))\). By the Doob--Dynkin
factorisation lemma, there exists a Borel measurable function \(h\) on
\(\mathcal M\times\{0,1\}^{\mathbb N}\) such that \[
f(m,u)=h(m,T(u))
\] for all \((m,u)\). Consequently, \(Y(1,m)=h(m,Z)\) simultaneously for
all \(m\) on an event of probability one. In particular,
\(Y_j=h(M(j),Z)\) almost surely for \(j=0,1\). Conditional independence
of \(U\) and the potential mediator pair given \(C\) implies the
corresponding independence of \(Z\) and the potential mediator pair.

Let \(K_c\) be a regular conditional distribution of \(Z\) given
\(C=c\). For each Borel set \(B\subseteq\mathbb R\), define \[
G(m,c)(B)
=\int \mathbb I\{h(m,z)\in B\}\,K_c(\mathrm dz).
\] Because \(h\) is jointly measurable and \(K_c\) is a probability
kernel, \(G(m,c)(B)\) is measurable in \((m,c)\) for every Borel set
\(B\). Thus, \(G\) is a probability kernel. For each \(m\), \(G(m,c)\)
is a version of the conditional distribution of \(Y(1,m)\) given
\(C=c\). Because \(Y_0=h(M(0),Z)\) almost surely and
\(Z\indep M(0)\mid C\), \(G(m,c)\) also represents the conditional
distribution of \(Y_0\) given \(M(0)=m\) and \(C=c\).

By conditional independence and A5(i), the conditional distribution of
\((Z,M(1),M(0))\) given \(C=c\) is \[
K_c\otimes\nu_{1,c}\otimes\nu_{0,c}
\] for almost every \(c\). Let \(Z_c\) have distribution \(K_c\). For
almost every \(c\) and \((\nu_{1,c}\otimes\nu_{0,c})\)-almost every pair
\((s,t)\), the conditional distribution of \((Y_1,Y_0)\) given
\(M(1)=s\), \(M(0)=t\) and \(C=c\) equals the distribution of \[
\bigl(h(s,Z_c),h(t,Z_c)\bigr).
\] Fix a stratum in which these equalities, \(\nu_{0,c}\ll\nu_{1,c}\)
and A5(ii) hold. Suppress \(c\) in the notation for the mediator
distributions. By A5(ii), \[
h(s,Z_c)\indep h(t,Z_c)
\] for \((\nu_1\otimes\nu_0)\)-almost every pair with \(s\ne t\).

If \(\nu_0\) has no atomless component, the conclusion is vacuous.
Otherwise, remove its atoms and normalise the remaining measure to
obtain an atomless probability measure \(\nu\). Because
\(\nu\ll\nu_0\ll\nu_1\), we have \[
\nu\otimes\nu\ll\nu_1\otimes\nu_0.
\] The diagonal has probability zero under \(\nu\otimes\nu\). Thus,
\(h(s,Z_c)\) and \(h(t,Z_c)\) are independent for
\(\nu\otimes\nu\)-almost every pair \((s,t)\).

For \(q\in\mathbb Q\), define \[
H_t=\mathbb I\{h(t,Z_c)\leq q\}
-P\{h(t,Z_c)\leq q\}.
\] For every Borel set \(A\subseteq\mathcal M\), boundedness and joint
measurability permit application of Fubini's theorem, giving \[
\begin{aligned}
\mathbb E\left[
\left\{\int_A H_t\,\nu(\mathrm dt)\right\}^{2}
\right]
&=\iint_{A\times A}\mathbb E(H_sH_t)\,\nu(\mathrm ds)\,\nu(\mathrm dt)\\
&=0.
\end{aligned}
\]

Because \(\mathcal M\) is a standard Borel space, its Borel
\(\sigma\)-field admits a countable generating \(\pi\)-system
\(\mathcal P\) containing \(\mathcal M\). Because \(\mathcal P\) is
countable, the equalities \[
\int_A H_t\,\nu(\mathrm dt)=0
\] for \(A\in\mathcal P\) hold simultaneously on an event of probability
one. Uniqueness of finite signed measures implies that \(H_t=0\) for
\(\nu\)-almost every \(t\) on this event. Applying Fubini's theorem to
\(\lvert H_t\rvert\) gives \(H_t=0\) almost surely for \(\nu\)-almost
every \(t\).

Because the rational numbers form a countable set, for \(\nu\)-almost
every \(t\), the distribution function of \(h(t,Z_c)\) takes only the
values zero and one at every rational threshold. Hence \(G(t,c)\) is a
point mass for \(\nu\)-almost every \(t\). Any other version of the
conditional distribution of \(Y_0\) given \(M(0)\) and \(C\) agrees with
\(G(m,c)\) for almost every \((m,c)\) under the joint distribution of
\(M(0)\) and \(C\). Because the atomless component of \(\nu_{0,c}\) is
absolutely continuous with respect to \(\nu_{0,c}\), the point-mass
conclusion holds for every such version.~\(\square\)

\emph{Remark S1 (Role of absolute continuity and the conditional
distribution equality in Model~II).} The point-mass conclusion of
Proposition 1(ii) need not hold without \(\nu_0\ll\nu_1\). If
\(M(1) \sim \text{Uniform}[0,1]\), \(M(0) \sim \text{Uniform}[2,3]\)
independently, and \(Y(1,m) = 0\) for \(m \le 1\) while
\(Y(1,m) = m + U\) (\(U \sim N(0,1)\) independent of \((M(1),M(0))\))
for \(m > 1\), then A4 fails, A5 holds (\(Y_1 = 0\)), and \(Y(1,t)\) is
nondegenerate on \([2,3]\). In Part 1, Model I satisfies the conditional
distribution equalities of Section 3, whereas Model II violates the
equality for \(Y_0\) (\(Y_0 = 0\) while
\(Y \mid X=1, M=m_0 \sim \text{Uniform}(0,1)\)).

\subsection{B.2 Support containment does not suffice for
A4}\label{b.2-support-containment-does-not-suffice-for-a4}

Fix \(C\) and let \(X \sim \text{Bernoulli}(0.5)\),
\(M(1) \sim \text{Uniform}[0,1]\),
\(M(0) \sim \tfrac12\delta_0 + \tfrac12\text{Uniform}[0,1]\), and
\(\xi_1, \xi_0, \xi_c \sim N(0,1)\) be mutually independent. Both models
share \(\operatorname{supp}(M(0)) = \operatorname{supp}(M(1)) = [0,1]\)
while violating A4(ii) at \(m=0\) (\(P(M=0\mid X=0)=\tfrac12\),
\(P(M=0\mid X=1)=0\)). Set \(Y(0,m) = m + \xi_c\) and \[
Y(1,m) = \begin{cases} m + \xi_1, & m = M(1), \\ \mu(m) + \xi_0, & m \ne M(1), \end{cases}
\] with \(\mu(m) = m\) in Model A, and \(\mu(0) = 10\), \(\mu(m) = m\)
(\(m \ne 0\)) in Model B. For each fixed \(m\), \(Y(1,m)=\mu(m)+\xi_0\)
almost surely. The independence assumptions on \(X\), the potential
mediators and the errors imply A1 and joint A2. Consistency holds by
construction. Independence of \(M(1)\) and \(M(0)\) gives A5(i). Because
\(M(1)\ne M(0)\) almost surely, the nested outcomes are
\(Y_1=M(1)+\xi_1\) and \(Y_0=\mu(M(0))+\xi_0\). Conditional on the
potential mediators, independence of \(\xi_1\) and \(\xi_0\) gives
A5(ii).

The two models induce the same observed distribution. Their conditional
distributions of \(Y_0\) differ only at \(M(0)=0\). The observed
mediator equals zero with probability one-half under control and
probability zero under treatment. The resulting values of
\((P_{\mathrm{med}},\mathrm{NIE})\), rounded to two decimal places, are
\((0.57,0.25)\) in Model A and \((0.25,-4.75)\) in Model B
(\texttt{code/check\_a4\_positivity.R}).

\subsection{B.3 Proof of Theorem 2}\label{b.3-proof-of-theorem-2}

\emph{Proof.} For almost every covariate value \(c\), let
\(\nu_x=F_{M\mid X=x,C=c}\) and \(G_m=F_{Y\mid X=1,M=m,C=c}\). By A1(i),
A3, A4(i) and A5(i), the conditional distribution of \((M(1),M(0))\)
given \(C=c\) is \(\nu_1\otimes\nu_0\). By A4(i), any two versions of
the conditional outcome distribution agree for \(\nu_1\)-almost every
\(m\), for almost every \(c\). Because \(\nu_0\ll\nu_1\) by A4(ii), they
also agree for \(\nu_0\)-almost every \(m\).

By the conditional distribution equalities and A5(ii),
\((Y_1, Y_0) \mid M(1)=m_1, M(0)=m_0, C=c \sim G_{m_1} \otimes G_{m_0}\)
for \((\nu_1 \otimes \nu_0)\)-almost every pair with \(m_1 \ne m_0\). On
the diagonal \(m_1 = m_0 = m\), \(Y_1 = Y_0\) gives conditional score
\(\tfrac12\), which matches
\(\E_{G_m \otimes G_m}[\operatorname{score}(U,V)] = \tfrac12\) by
exchangeability and
\(\operatorname{score}(u,v)+\operatorname{score}(v,u)=1\). Integrating
over \(\nu_1 \otimes \nu_0\) and averaging over \(C\) yields the
identifying functional in Theorem 2. \(\square\)

\emph{Remark S2 (Discrete versus atomless mediators).} Given the
conditional distribution equalities for the nested outcomes, the proof
of Theorem 2 requires only A1(i), A3, A4 and A5. When the mediator takes
values in a common countable set, A1--A4 with joint A2 imply these
equalities. For almost every covariate value, the assumptions at fixed
mediator values then hold simultaneously at all values in that set. At
each mediator pair of positive conditional probability,
\(Y_j=Y(1,m_j)\). If the possible mediator values vary with the
covariates, discreteness within each stratum alone does not ensure that
the fixed-mediator assumptions hold simultaneously at those values.

When the conditional mediator distribution has an atomless component, a
pair \((m_1,m_0)\) may include a value \(m_j\) for which
\(P\{M(j)=m_j\mid C=c\}=0\). Proposition 1 shows that the assumptions at
fixed mediator values need not determine the conditional distributions
of the nested outcomes in this case. We therefore assume the conditional
distribution equalities directly whenever they do not follow from the
other assumptions.

The identifying functional in Theorem 2 can be evaluated from the
observed distribution without A5. Under the remaining assumptions of
Theorem 2, A5 ensures that the functional equals \(P_{\mathrm{med}}\).

\subsection{B.4 The Gaussian closed
form}\label{b.4-the-gaussian-closed-form}

Write \(\mu_M(C) = \beta_0 + \boldsymbol{\beta}_C^\top C\) and
\(\mu_Y(C) = \theta_0 + \boldsymbol{\theta}_C^\top C\), with
\(M(x) = \mu_M(C) + \beta_1 x + \varepsilon_M^{(x)}\) and
\(Y_x = \mu_Y(C) + \theta_1 + \theta_2 M(x) + \varepsilon_Y^{(x)}\).
Given \(C\), the bivariate normal pairs
\((\varepsilon_M^{(1)}, \varepsilon_M^{(0)})\) and
\((\varepsilon_Y^{(1)}, \varepsilon_Y^{(0)})\) are independent, with
zero means, variances \(\sigma_M^2, \sigma_Y^2 > 0\), and correlations
\(\rho_M, \rho_Y\). Cancelling the common terms \(\mu_M(C)\),
\(\mu_Y(C)\), and \(\theta_1\) yields \[
D = Y_1 - Y_0 = \beta_1\theta_2 + \theta_2(\varepsilon_M^{(1)} - \varepsilon_M^{(0)}) + (\varepsilon_Y^{(1)} - \varepsilon_Y^{(0)}),
\] which is conditionally normal given \(C\) with mean
\(\beta_1\theta_2\) and variance \[
\operatorname{Var}(D \mid C) = 2\theta_2^2\sigma_M^2(1-\rho_M) + 2\sigma_Y^2(1-\rho_Y).
\] When \(\operatorname{Var}(D \mid C) > 0\), ties have probability zero
and
\(P_{\mathrm{med}} = \Phi\bigl(\beta_1\theta_2 / \sqrt{\operatorname{Var}(D \mid C)}\bigr)\)
(constant in \(C\)); when \(\operatorname{Var}(D \mid C) = 0\),
\(D = \beta_1\theta_2\) almost surely and
\(P_{\mathrm{med}} = \operatorname{score}(\beta_1\theta_2, 0)\). Because
\(\operatorname{Var}(D \mid C)\) is nonincreasing in
\((\rho_M, \rho_Y)\), \(P_{\mathrm{med}}\) is weakly monotone in each
correlation: nondecreasing if \(\beta_1\theta_2 > 0\), nonincreasing if
\(\beta_1\theta_2 < 0\), and equal to \(\tfrac12\) if
\(\beta_1\theta_2 = 0\). If \(\beta_1 = 0\) and \(\rho_M = 1\), then
\(M(1) = M(0)\) almost surely given \(C\), forcing \(Y_1 = Y_0\),
\(\rho_Y = 1\), and \(P_{\mathrm{med}} = \tfrac12\).

\subsection{B.5 Treatment--mediator
interaction}\label{b.5-treatmentmediator-interaction}

\begingroup\setstretch{1.46}\setlength{\parskip}{3pt}\setlength{\abovedisplayskip}{6pt}\setlength{\belowdisplayskip}{6pt}

Let \(x\) denote the treatment level held fixed in both potential
outcomes and \(j\) the treatment level that determines the mediator
value \(M(j)\). For \(x,j \in \{0,1\}\), set \(W_{xj} = Y(x, M(j))\) and
\(S_x(c) = \E\{\operatorname{score}(W_{x1}, W_{x0}) \mid C=c\}\); the
main text studies \(P_{\mathrm{med}} = \E_C[S_1(C)]\).

For almost every covariate value \(c\), assume \(0<P(X=1\mid C=c)<1\)
and write \(F_j=F_{M\mid X=j,C=c}\). The directional overlap condition
depends on the treatment level held fixed in the two nested outcomes. At
\(x=0\), the condition is \(F_1\ll F_0\). At \(x=1\), it is
\(F_0\ll F_1\).

Under A1(i) and A3, \(F_j\) is the conditional distribution of \(M(j)\)
given \(C=c\). To identify the marginal distribution of \(W_{xj}\), we
use the conditional distribution equality \[
F_{W_{xj}\mid M(j)=m,C=c}=F_{Y\mid X=x,M=m,C=c}
\] for \(F_j\)-almost every \(m\). We assume this equality directly
whenever it does not follow from the assumptions at fixed mediator
values (Remark S2). For general ordered outcomes, the two marginal
distributions need not determine \(S_x(c)\).

\emph{Gaussian outcome.} Given \(C=c\), let \(M(j) = \mu_j(c) + e_{Mj}\)
with \(\beta_1(c) = \mu_1(c) - \mu_0(c)\), and
\(W_{xj} = \eta_x(c) + \theta_M(x,c) M(j) + e_{Y,xj}\), where
\(\theta_M(x,c) = \theta_2(c) + \theta_3(c) x\). Under the bivariate
normal coupling of B.4 (independent zero-mean pairs \((e_{M1}, e_{M0})\)
and \((e_{Y,x1}, e_{Y,x0})\) given \(C=c\), with variances
\(\sigma_M^2(c), \sigma_{Y,x}^2(c)\) and correlations
\(\rho_M(c), \rho_{Y,x}(c)\)), \[
\begin{aligned}
D_x &= W_{x1} - W_{x0} = \beta_1(c)\theta_M(x,c) + \theta_M(x,c)(e_{M1}-e_{M0}) + (e_{Y,x1}-e_{Y,x0}), \\
v_x(c) &= \operatorname{Var}(D_x \mid C=c) = 2\theta_M(x,c)^2\sigma_M^2(c)[1-\rho_M(c)] + 2\sigma_{Y,x}^2(c)[1-\rho_{Y,x}(c)].
\end{aligned}
\] Hence
\(S_x(c) = \Phi\bigl(\beta_1(c)\theta_M(x,c)/\sqrt{v_x(c)}\bigr)\) when
\(v_x(c)>0\) and
\(\operatorname{score}\bigl(\beta_1(c)\theta_M(x,c), 0\bigr)\) when
\(v_x(c)=0\). If \(M(1)=M(0)\) almost surely given \(C=c\), then
\(W_{x1}=W_{x0}\), and consequently \(S_x(c)=\tfrac12\). The converse
need not hold.

The observed data do not identify the correlations \(\rho_M(c)\) and
\(\rho_{Y,x}(c)\). At \(x=1\), Assumption A5 sets both correlations to
zero. At \(x=0\), the corresponding restriction on the nested outcomes
requires a separate assumption.

\begingroup\interlinepenalty=10000

Averaging \(S_x(C)\) over the distribution of \(C\) gives the population
score. If \(\beta_1(c)\theta_M(x,c)\) and \(v_x(c)\) are constant across
covariate strata, the conditional score is the same in every stratum.

\par\endgroup

\emph{Binary outcome.} For \(Y\in\{0,1\}\), with 1 denoting a favourable
response, let \[
g_x(m,c)=P(Y=1\mid X=x,M=m,C=c).
\] Under the preceding identification conditions, the two conditional
risks are \[
r_{xj}(c)=P(W_{xj}=1\mid C=c)=\int g_x(m,c)\,\mathrm{d}F_j(m),\qquad j=0,1.
\] For every coupling of the two nested outcomes, \[
S_x(c)=\tfrac12+\tfrac12\{r_{x1}(c)-r_{x0}(c)\}.
\] Thus, once the two risks are identified, neither independence of the
potential mediators nor conditional independence of the nested outcomes
is required to identify \(S_x(c)\).

For binary \(M\) with \(p_j = P(M=1 \mid X=j, C=c)\), \[
r_{x1}(c) - r_{x0}(c) = (p_1 - p_0)\bigl[g_x(1,c) - g_x(0,c)\bigr].
\] Suppose \(M \mid (X=j, C=c) \sim N(\mu_j(c), \sigma_{Mj}^2(c))\),
where the mediator variances are positive and may differ between
treatment conditions. We model \(g_x(m,c)\) using a probit or logit link
with linear predictor \(\eta_x(c) + \theta_M(x,c) m\).

\emph{Probit link.} Writing
\(r_{xj}(c) = P\{Z - \theta_M(x,c)[M(j)-\mu_j(c)] \le \eta_x(c) + \theta_M(x,c)\mu_j(c) \mid C=c\}\)
with independent \(Z \sim N(0,1)\) yields \[
r_{xj}(c) = \Phi\!\left(\frac{\eta_x(c) + \theta_M(x,c)\mu_j(c)}{\sqrt{1 + \theta_M(x,c)^2\sigma_{Mj}^2(c)}}\right).
\]

\emph{Logit link.} With \(\operatorname{expit}(t) = (1+e^{-t})^{-1}\)
and standard normal density \(\phi\), \[
\begin{aligned}
r_{xj}(c) &= \int_{-\infty}^{\infty} \operatorname{expit}\!\left(\eta_x(c) + \theta_M(x,c)[\mu_j(c) + \sigma_{Mj}(c) z]\right) \phi(z)\,\mathrm{d}z \\
&\approx \sum_{k=1}^K w_k\,\operatorname{expit}\!\left(\eta_x(c) + \theta_M(x,c) m_{jk}(c)\right),
\end{aligned}
\] where \((z_k, w_k)_{k=1}^K\) are normalised standard-normal
quadrature nodes and weights (\(\sum_{k=1}^K w_k = 1\)) and
\(m_{jk}(c) = \mu_j(c) + \sigma_{Mj}(c) z_k\).

\par\endgroup

\section{Supplementary Material C: Bounds Without
A5}\label{supplementary-material-c-bounds-without-a5}

Without A5, the marginal distributions of the two nested outcomes
generally do not determine \(P_{\mathrm{med}}\). We first derive bounds
over all couplings of these distributions and show how restrictions
imposed by the mediation model can narrow the bounds. We then
characterise the attainable values of \(P_{\mathrm{med}}\) under
Gaussian mediator and conditional outcome distributions and examine the
implications of positive dependence.

\subsection{C.1 Proof of Proposition
2}\label{c.1-proof-of-proposition-2}

\emph{Proof.} For thresholds \(t < t'\), define
\(\alpha(u) = \tfrac12\mathbb{I}(u\ge t) + \tfrac12\mathbb{I}(u\ge t')\)
and \(\psi(v) = -\tfrac12\mathbb{I}(v>t) - \tfrac12\mathbb{I}(v>t')\).
Then \(\alpha(u)+\psi(v) \le \operatorname{score}(u,v)\) for all
\(u,v\): if \(u<v\), then \(u\ge s \Rightarrow v>s\) at each threshold
\(s \in \{t, t'\}\), giving at most \(0\); if \(u=v\), at most one
threshold equals \(u\) (\(t<t'\)), giving at most \(\tfrac12\); if
\(u>v\), each threshold contributes at most \(\tfrac12\), giving at most
\(1\). Taking expectations under any coupling of \(Y_1 \sim F_1\) and
\(Y_0 \sim F_0\), and using
\(P(Y_1 \ge s) - P(Y_0 > s) = F_0(s) - F_1(s-) = \Delta_{F_1,F_0}(s)\),
gives \[
\E[\operatorname{score}(Y_1, Y_0)] \ge \E[\alpha(Y_1)] + \E[\psi(Y_0)] = \tfrac12\bigl[\Delta_{F_1,F_0}(t) + \Delta_{F_1,F_0}(t')\bigr].
\] Taking the supremum over \(t < t'\) yields \(\Lambda(F_1,F_0)\).
Swapping \((Y_1,Y_0)\) and using
\(\operatorname{score}(u,v)+\operatorname{score}(v,u)=1\) gives the
upper bound \(1 - \Lambda(F_0,F_1)\).

\begingroup\setstretch{1.43}
To justify averaging the bounds over \(C\), let \(Q_{1,c}\) denote the
conditional quantile function of \(Y_1\) given \(C=c\). For each \(c\),
the countable set \[
\mathcal T_c=\mathbb Q\cup\{Q_{1,c}(u):u\in\mathbb Q\cap(0,1)\}
\] contains every atom of \(F_{1\mid c}\). At any other threshold, the
value of \(\Delta_{F_{1\mid c},F_{0\mid c}}\) is the limit of its values
along rational thresholds decreasing to that threshold. Consequently,
restricting the supremum to \(t,t'\in\mathcal T_c\) with \(t<t'\) leaves
the lower bound unchanged. Index the elements of \(\mathcal T_c\) by a
fixed countable set, writing them as \(t_k(c)\). Each \(t_k\) is
measurable because conditional quantiles at fixed probabilities are
measurable functions of \(c\). The functions \(F_{j\mid c}(t)\) and
\(F_{1\mid c}(t-)\) are jointly measurable in \((c,t)\). For each pair
of indices \(k,l\), evaluate the expression defining the lower bound at
\(t_k(c)\) and \(t_l(c)\) when \(t_k(c)<t_l(c)\), and assign it the
value \(-1\) otherwise. The lower bound is therefore the supremum of
countably many measurable functions. Interchanging the two margins gives
the same conclusion for the upper bound. For almost every \(c\), the
conditional distribution of \((Y_1,Y_0)\) given \(C=c\) is a coupling of
\(F_{1\mid c}\) and \(F_{0\mid c}\). Applying the bounds within each
such stratum and averaging over \(C\) yields the bounds on
\(P_{\mathrm{med}}\) by the law of iterated expectations. \(\square\)

\emph{Remark S3 (Special cases and numerical check).} For continuous
margins, \(\Lambda(F_1,F_0) = \sup_t\{F_0(t) - F_1(t)\}\); for two
normal distributions with common standard deviation \(\tau\) and mean
difference \(\beta_1\theta_2 > 0\), the supremum at the midpoint equals
\(2\Phi\bigl(\beta_1\theta_2/(2\tau)\bigr) - 1\). Over 3,000 random
discrete pairs on 2--7 points (\texttt{lpSolve},
\texttt{code/check\_tieadj\_bounds.R}), both bounds were attained to
within \(6 \times 10^{-16}\), matching Lu \emph{et al.}
(\citeproc{ref-lu2020ordinal}{2020}); Proposition 2 claims validity
only.

\par\endgroup
\clearpage

\subsection{C.2 Proof of Example 1}\label{c.2-proof-of-example-1}

\emph{Proof.} Each nested outcome is uniform on \(\{0,1,2\}\). Couplings
of two such variables are one-third of doubly stochastic \(3 \times 3\)
matrices, whose extreme points are the six permutation matrices (scores
\(1/3\) and \(2/3\) on the two cyclic permutations, \(1/2\) on the other
four); hence \(I_{\mathrm{U}} = [1/3, 2/3]\). Over \(\mathcal{A}\),
\(r = P\{M(1) \ne M(0)\} \le 1/5\). Diagonal pairs score \(\tfrac12\)
while off-diagonal pairs have uniform conditional margins with scores in
\([1/3, 2/3]\), giving
\(\tfrac12 - r/6 \le P_{\mathrm{med}} \le \tfrac12 + r/6\) and thus
\(I_{\mathrm{C}} \subseteq [7/15, 8/15]\).

To attain the lower endpoint, set \(\mu_{00}=4/5\),
\(\mu_{10}=\mu_{01}=1/10\) and \(\mu_{11}=0\). Let \(W\) be uniform on
\(\{0,1,2\}\) and independent of the potential mediators. When the
potential mediator values coincide, set \(Y(1,0)=Y(1,1)=W\). When they
differ, set \[
Y(1,M(1))=W,\qquad Y(1,M(0))=(W+1)\bmod 3.
\] For either ordering of the unequal mediator values, each controlled
potential outcome is uniform conditional on the mediator pair. Thus,
coordinatewise independence holds. The conditional expected score is
\(1/3\) when the mediator values differ, giving
\(P_{\mathrm{med}}=7/15\). Replacing \(W+1\) by \(W-1\) gives \(8/15\).
Mixtures of these two constructions preserve the conditional margins and
attain every intermediate value (Panel A of Supplementary
Figure~\ref{fig-separating}).

Under block independence, the conditional joint distribution of
\((Y(1,0),Y(1,1))\) is the same for both unequal mediator pairs whenever
they have positive probability. Because the two mediator margins are
identical, each unequal pair has probability \(r/2\). Interchanging the
two arguments of the score function replaces
\(\operatorname{score}(u,v)\) by \(1-\operatorname{score}(u,v)\).
Consequently, unequal mediator pairs contribute \(r/2\) to
\(P_{\mathrm{med}}\), and equal mediator pairs contribute \((1-r)/2\).
Hence \(I_{\mathrm B}=\{1/2\}\).~\(\square\)

\clearpage

\subsection{C.3 Gaussian location
shift}\label{c.3-gaussian-location-shift}

\textbf{Proposition S1 (Gaussian location shift).} \emph{Suppose the
mediator margins and the conditional outcome distributions \(G_m\) are
the Gaussian distributions specified in B.4, with
\(\sigma_M,\sigma_Y>0\). We do not require either pair of errors in B.4
to have a bivariate normal distribution. Let
\(\tau^2=\theta_2^2\sigma_M^2+\sigma_Y^2\) and
\(L_{\mathrm G}=2\Phi\{|\beta_1\theta_2|/(2\tau)\}-1\). The set of
\(P_{\mathrm{med}}\) values attained over \(\mathcal A\) is} \[
\begin{cases}
(L_{\mathrm G},1] & \text{if }\beta_1\theta_2>0,\\
(0,1) & \text{if }\beta_1\theta_2=0,\\
{}[0,1-L_{\mathrm G}) & \text{if }\beta_1\theta_2<0.
\end{cases}
\] \emph{The lower endpoint is excluded for a positive shift, the upper
endpoint for a negative shift and both endpoints for zero shift.}

\emph{Proof.} When \(\beta_1\theta_2=0\), the nested outcomes have equal
finite means. A score of zero or one would require a strict ordering
almost surely because ties contribute one half. The zero-shift
constructions in C.3a attain every interior value and use only the
stated margins and the substitution argument there. Assume henceforth
that \(\beta_1\theta_2\ne0\).

By translation invariance, take \(M(0) \sim N(0, \sigma_M^2)\) with
density \(f_0\), \(M(1) \sim N(\beta_1, \sigma_M^2)\) with density
\(f_1\), \(G_m = N(\theta_2 m, \sigma_Y^2)\), and
\(\tau^2 = \theta_2^2\sigma_M^2 + \sigma_Y^2\). Replacing \(M\) by
\(-M\) maps \((\beta_1,\theta_2) \mapsto (-\beta_1,-\theta_2)\)
bijectively on \(\mathcal{A}\) with score unchanged, allowing us to
assume \(\beta_1 > 0\); we take \(\theta_2 > 0\) until the final step.

\emph{Lower bound and nonattainment.} Write
\(\eta = \theta_2(m_1 - m_0)\) and
\(\gamma(m_1, m_0) = \max\{0, 2\Phi(\eta/(2\sigma_Y)) - 1\}\).
Conditional on \(M(1)=m_1\) and \(M(0)=m_0\), the event
\(Y_0\leq t<Y_1\) implies \(Y_1>Y_0\) and has probability at least
\(G_{m_0}(t)-G_{m_1}(t)\). Taking the supremum over rational \(t\) and
using the continuity of the two conditional distribution functions gives
\[
P(Y_1>Y_0\mid M(1)=m_1,M(0)=m_0)\geq\gamma(m_1,m_0)
\] for almost every pair under the mediator coupling \(\mu\). When
\(m_1=m_0\), the nested outcomes coincide, giving a score of
\(\tfrac12\) and \(\gamma(m_1,m_0)=0\). Integrating over \(\mu\) gives
\[
P_{\mathrm{med}} \ge \E_\mu[\gamma] + \tfrac12 P\{M(1) = M(0)\}.
\] At \(t_* = \beta_1\theta_2/2\),
\(\gamma(m_1, m_0) \ge G_{m_0}(t_*) - G_{m_1}(t_*)\) pointwise;
integrating over the mediator margins yields
\(\E_\mu[\gamma] \ge \Phi(t_*/\tau) - \Phi((t_* - \beta_1\theta_2)/\tau) = L_{\mathrm{G}}\).
Equality \(\E_\mu[\gamma] = L_{\mathrm{G}}\) requires
\(\gamma(m_1,m_0) = G_{m_0}(t_*) - G_{m_1}(t_*)\) \(\mu\)-almost
everywhere, which rules out \(m_1 < m_0\) and forces
\(m_1 + m_0 = \beta_1\) whenever \(m_1 > m_0\). Any such coupling must
place all mass of \(M(1)\) below \(\beta_1/2\) and of \(M(0)\) above
\(\beta_1/2\) on the diagonal, giving
\(P\{M(1)=M(0)\} = q = \int \min(f_0, f_1) = 2\Phi(-\beta_1/(2\sigma_M)) > 0\).
Thus \(P_{\mathrm{med}} \ge L_{\mathrm{G}} + q/2 > L_{\mathrm{G}}\) if
\(\E_\mu[\gamma] = L_{\mathrm{G}}\), and
\(P_{\mathrm{med}} \ge \E_\mu[\gamma] > L_{\mathrm{G}}\) otherwise.

\emph{Approach to \(L_{\mathrm{G}}\).} Because \(f_0 > f_1\) iff
\(m < \beta_1/2\) and \(m \mapsto \beta_1 - m\) exchanges \(f_0\) and
\(f_1\), drawing \(M(1)=M(0)\) from \(\min(f_0,f_1)/q\) with probability
\(q\) and \(M(0)\) from \(\{f_0 - \min(f_0,f_1)\}/(1-q)\) with
\(M(1) = \beta_1 - M(0)\) otherwise preserves both margins and attains
\(\E_\mu[\gamma] = L_{\mathrm{G}}\). Let \(H\) be the distribution
function of \(\min(f_0,f_1)/q\). For \(\xi \in (0,1)\), replace the
diagonal component by \(M(0) = H^{-1}(U)\) and
\(M(1) = H^{-1}((U+\xi)\bmod 1)\) (\(U \sim \text{Uniform}(0,1)\)); this
yields a coupling \(\mu_\xi\) with unchanged margins, zero diagonal
mass, and \(\E_{\mu_\xi}[\gamma] \to L_{\mathrm{G}}\) as \(\xi \to 0\)
by bounded continuity of \(\gamma\). Conditional on \((m_1, m_0)\),
attain score \(\gamma\) exactly by taking a shared \(Z \sim N(0,1)\)
when \(\eta < 0\) (score \(0\)), and when \(\eta > 0\) setting
\(\ell = 2\Phi(\eta/(2\sigma_Y)) - 1\),
\(Y_1 = \theta_2 m_1 + \sigma_Y\Phi^{-1}(V)\),
\(Y_0 = \theta_2 m_0 + \sigma_Y\Phi^{-1}((V+\ell)\bmod 1)\)
(\(V \sim \text{Uniform}(0,1)\) independent of the pair,
\(Y_0 = \theta_2 m_0\) on \(V = 1-\ell\)). When \(0<V<1-\ell\), \[
\Phi^{-1}(V+\ell)-\Phi^{-1}(V)
\geq 2\Phi^{-1}\{(1+\ell)/2\}
=\eta/\sigma_Y.
\] The inequality follows because the centred interval is the unique
shortest interval containing standard normal probability \(\ell\), as
shown in C.3a. Hence \(Y_1\leq Y_0\), with equality only at
\(V=(1-\ell)/2\). When \(V>1-\ell\), the transformed rank for \(Y_0\) is
\(V+\ell-1<V\). Because \(\eta>0\), \(Y_1>Y_0\). The equality and
boundary events have probability zero. The conditional score is
therefore \(\ell=\gamma\).

Setting \(Y(1,m) = \theta_2 m + \sigma_Y Z'\) (\(Z' \sim N(0,1)\)
independent) at all other \(m\) places the distribution in
\(\mathcal{A}\). The construction assigns the paired residuals at the
realised mediator inputs. Section C.3a gives a different construction in
which a random input independent of the mediator pair generates the
entire response process.

\emph{Upper endpoint, interior, and reversed sign.} Every admissible
Gaussian coupling of B.4 belongs to \(\mathcal A\). In the centred
coordinates, set \(Y(1,m)=\theta_2m+\sigma_Y E_j\) at \(m=M(j)\) for
\(j=0,1\). At all other mediator values, use a common standard normal
error \(Z'\), independent of the mediator pair and \((E_1,E_0)\). The
standardised errors \((E_1,E_0)\) have the joint distribution specified
in B.4. If \(\rho_M=1\) and \(\beta_1=0\), the inputs coincide and B.4
requires \(E_1=E_0\). Otherwise the inputs differ almost surely. Each
fixed input coincides with either mediator with probability zero.
Proposition S3 specifies which of these joint distributions admit an
independent response process. For \(\beta_1\theta_2>0\), let
\(x=\beta_1\theta_2/(2\tau)\). As \(\rho_M\) and \(\rho_Y\) vary over
\([-1,1]\), \(\operatorname{Var}(D\mid C)\) ranges from \(0\) to
\(4\tau^2\). The Gaussian couplings therefore attain every value in
\([\Phi(x),1]\), where \(\Phi(x)>L_{\mathrm G}=2\Phi(x)-1\). The upper
endpoint is attained when \(\rho_M=\rho_Y=1\). Convexity of
\(\mathcal{A}\) and linearity of \(P_{\mathrm{med}}\) yield all
intermediate values in \((L_{\mathrm{G}}, 1]\). For \(\theta_2<0\),
replacing \(Y\) by \(-Y\) maps the class \(\mathcal A\) for
\((\beta_1,\theta_2)\) bijectively onto the corresponding class for
\((\beta_1,-\theta_2)\) and replaces \(P_{\mathrm{med}}\) by
\(1-P_{\mathrm{med}}\) (Theorem 1). The attainable range over
\(\mathcal A\) is \([0, 1 - L_{\mathrm{G}})\) and the Gaussian coupling
range is \([0, 1 - \Phi(\lvert\beta_1\theta_2\rvert/(2\tau))]\).
\(\square\)

\begin{figure}[!htb]

\centering{

\includegraphics[width=0.9\linewidth,height=\textheight,keepaspectratio,alt={For positive mediated shifts in the Gaussian model, the attainable score range extends from an open lower endpoint to one. Its lower endpoint rises with the standardised shift and stays below the lower endpoint in the Gaussian coupling family.}]{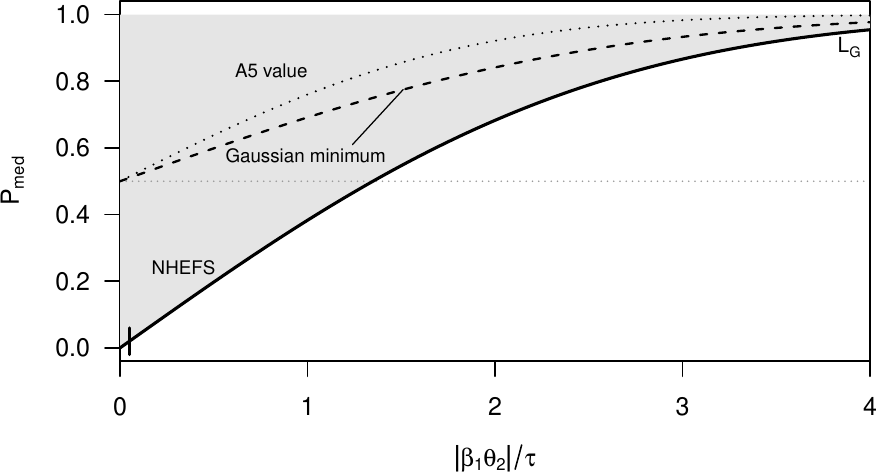}

}

\caption{\label{fig-gauss-range}Gaussian location shift with
\(\beta_1\theta_2 > 0\): values of \(P_{\mathrm{med}}\) as functions of
\(\lvert \beta_1\theta_2\rvert/\tau\). The shaded region is the
attainable range \((L_{\mathrm{G}}, 1]\) over \(\mathcal{A}\); its lower
edge
\(L_{\mathrm{G}} = 2\Phi\{\lvert \beta_1\theta_2\rvert/(2\tau)\} - 1\)
(solid) is the Makarov bound, attained over couplings of the nested
margins and not over \(\mathcal{A}\). The dashed curve gives the minimum
attainable value \(\Phi\{\lvert \beta_1\theta_2\rvert/(2\tau)\}\) within
the Gaussian coupling family, and the dotted curve gives the A5 value
\(\Phi\{\lvert \beta_1\theta_2\rvert/(\sqrt{2}\,\tau)\}\). Between the
solid and dashed curves lie values in \(\mathcal{A}\) that no Gaussian
coupling attains. The tick marks the NHEFS fit, for which
\(\beta_1\theta_2 < 0\); its values are one minus the plotted values.}

\end{figure}

Supplementary Figure~\ref{fig-gauss-range} plots these ranges against
\(\lvert \beta_1\theta_2\rvert/\tau\) for \(\beta_1\theta_2 > 0\); for
\(\beta_1\theta_2 < 0\) each curve is replaced by one minus its value.
The NHEFS fit lies near the left edge, where \(L_{\mathrm{G}}\) is close
to \(0\) and the range over \(\mathcal{A}\) covers almost all of
\([0, 1]\).

\newpage

For the National Health and Nutrition Examination Survey I Epidemiologic
Follow-up Study (NHEFS) fit with negative systolic blood pressure
(\(-\)SBP) as the outcome, \(\beta_1\theta_2 = -0.843\),
\(\tau = 17.13\), and \(L_{\mathrm{G}} = 0.0196\), giving the attainable
range \([0,1-L_{\mathrm G})\). The upper limit
\(1-L_{\mathrm G}\approx 0.9804\) is not attained
(\texttt{jrssb/results/nhefs.csv}).

\clearpage

\subsection{C.3a Independent response
processes}\label{c.3a-independent-response-processes}

The construction in C.3 allows the joint distribution of the responses
at two mediator values to depend on the realised mediator pair. We now
examine whether the attainable range of \(P_{\mathrm{med}}\) changes
when a random input independent of the mediator pair generates the
entire response process.

We condition on \(C=c\) and use the notation of B.4. Write
\(a_Y(c)=\mu_Y(c)+\theta_1\) for the outcome intercept at treatment 1.
Let \(\mathcal P\) comprise distributions with the identified mediator
margins and a jointly measurable representation \(Y(1,m)=g(m,C,W)\) that
holds for all \(m\) on one event of probability one, with
\(W\indep (M(1),M(0))\mid C\).

For almost every \(c\), the conditional distribution of \(g(m,c,W)\)
given \(C=c\) is \(G_m=N(a_Y(c)+\theta_2m,\sigma_Y^2)\) for every \(m\).
We impose no continuity, stationarity or joint Gaussianity across
inputs.

Write \(M_j=M(j)\) and \(X_*=(M_1,M_0)\). Within the stratum,
independence gives \[
E\{f(X_*,W)\mid X_*\}=\left.\int f(x,w)\,\mathrm dP_W(w)\right|_{x=X_*}
\] for any integrable jointly measurable \(f\), by Fubini's theorem
under the product distribution. For each fixed \(m\), \(Y(1,m)\) is
independent of \(X_*\). Applying the identity to indicators of
\(g(M_j,c,W)\) in Borel sets gives the conditional distribution
\(G_{M_j}\) of \(Y_j\) given \(X_*\). Thus
\(\mathcal P\subseteq\mathcal A\).

\textbf{Proposition S2.} \emph{The set of scores attained over
\(\mathcal P\) equals the set in Proposition S1.}

\emph{Proof.} Subtract \(\mu_M(c)\) from both mediators and
\(a_Y(c)+\theta_2\mu_M(c)\) from both outcomes. Write \(A=\beta_1\),
\(b=\theta_2\) and \(s=\sigma_Y\). In these coordinates
\(G_m=N(bm,s^2)\). For \(Ab>0\), reverse the mediator sign if necessary
so that \(A,b>0\). Proposition S1 excludes the lower endpoint. We
construct response processes using a random variable independent of the
mediator pair and show that the resulting scores approach
\(L_{\mathrm G}\).

Let \(Q(u)=\Phi^{-1}(u)\) for \(0<u<1\) and \(Q(0)=0\). Write
\(\operatorname{frac}(u)=u-\lfloor u\rfloor\) for the fractional part of
\(u\). For \(m<A/2\), set \(\ell(m)=2\Phi\{b(A-2m)/(2s)\}-1\) and
\(h_n(m)=\lceil n\ell(m)\rceil/n\) for integers \(n\ge2\). Set both
functions to zero elsewhere. With \(W\) uniform on \((0,1)\) and
independent of the mediator pair, take \[
g_n(m,W)=bm+sQ\!\left(\operatorname{frac}(W+h_n(m))\right).
\] For each fixed mediator value \(m\), \(g_n(m,W)\) has distribution
\(G_m\) because the shifted rank is uniform.

Let \(f_j\) denote the density of \(M_j\), \(r=\min(f_0,f_1)\) and
\(q=\int r\). With probability \(1-q\), draw \(M_0=m\) from
\((f_0-r)/(1-q)\) and set \(M_1=A-m\). Reflection exchanges the two
densities. For \(h=h_n(m)<1\), the error rank at \(M_1\) is \(W\) and
the rank at \(M_0\) is \(\operatorname{frac}(W+h)\). If \(W>1-h\), both
the rank and the location favour \(Y_1\). For \(0<W<1-h\), \[
Q(W+h)-Q(W)\ge 2Q((1+h)/2)\ge b(A-2m)/s.
\] The centred interval is the unique shortest interval of normal mass
\(h\) because the mass of \([x,x+L]\) has derivative
\(\phi(x+L)-\phi(x)\), positive below \(-L/2\) and negative above it for
\(L>0\), where \(\phi\) is the standard normal density. The second
inequality follows from \(h\ge\ell(m)\). Equality can occur only at the
centred rank. This rank and the boundary \(W=1-h\) have probability
zero. If \(h=1\), the ranks coincide and \(Y_1>Y_0\) almost surely. Thus
the conditional score is \(h\).

With probability \(q\), select a level set of \(h_n\) according to its
probability under the overlap density \(r/q\). Let \(H\) be the
distribution function conditional on that set. For an independent
uniform \(U\), take \(M_0=H^{-1}(U)\) and
\(M_1=H^{-1}(\operatorname{frac}(U-1/n))\). Assign any finite value in
the set at rank zero. Both conditional margins are unchanged and
atomless. The errors coincide within the set, so \(Y_1>Y_0\) precisely
when \(U<1/n\), up to a null event. This gives a score of \(1/n\) and
restores both overlap margins.

At \(t=bA/2\), the difference \(G_m(t)-G_{A-m}(t)\) equals \(\ell(m)\)
on reflected pairs. The two overlap margins cancel in the integrated
difference. Hence \(\int(f_0-r)\ell=L_{\mathrm G}\) by C.3. Since
\(0\le h_n-\ell<1/n\) and \(0<q<1\), the score \(P_n\) satisfies \[
0<P_n-L_{\mathrm G}=\int(f_0-r)(h_n-\ell)+q/n<1/n.
\] Taking \(M_1=M_0+A\) and a common independent normal error gives
score one. With probability \(u\) choose this translated pair in place
of the constructed pair. Independently, with probability \(u\) choose
the common-error process in place of \(g_n\). Keep all process
randomness independent of all mediator draws and their selection. All
four combinations preserve the margins. The score is a polynomial in
\(u\) with endpoint values \(P_n\) and one. The intermediate value
theorem and \(P_n\to L_{\mathrm G}\) give the entire positive-shift
range. Replacing \(Y\) by \(-Y\) complements the score for a negative
shift.

At zero shift, equal finite means exclude both endpoints. Fix
\(p\in(0,1)\) and \(d=1-p\). For a uniform rank \(U\), the rank
\(\operatorname{frac}(U+d)\) exceeds \(U\) with probability \(p\) and
never equals it. Use independent uniform variables \(U,W\) and assign
any finite mediator value at rank zero.

\begin{enumerate}
\def\labelenumi{\arabic{enumi}.}
\tightlist
\item
  If \(A=0\) and \(b\ne0\), let \(F\) be the common mediator
  distribution function. Take \(M_0=F^{-1}(U)\) and
  \(M_1=F^{-1}(\operatorname{frac}(U+d))\). Interchange the ranks if
  \(b<0\). A common independent normal error gives score \(p\).
\item
  If \(b=0\) and \(A\ne0\), take \(M_1=M_0+A\) with \(M_0\) independent
  of \(W\), and set \(g(m,W)=sQ(\operatorname{frac}(W+dm/A))\).
\item
  If \(A=b=0\), use the mediator ranks in case 1 without interchanging
  them and set \(g(m,W)=sQ(\operatorname{frac}(W+F(m)))\).
\end{enumerate}

In cases 2 and 3, conditional on the pair, the outcome rank at \(M_0\)
is uniform and the rank at \(M_1\) advances by \(d\) modulo one. Both
constructions therefore give score \(p\). \(\square\)

\clearpage

Proposition S2 establishes that \(\mathcal P\) and \(\mathcal A\) yield
the same attainable values of \(P_{\mathrm{med}}\). The two classes need
not yield the same joint distributions of \((M_1,M_0,Y_1,Y_0)\). We next
characterise which Gaussian couplings in B.4 admit an independent
response process. A Gaussian coupling admits such a representation if
some member of \(\mathcal P\) generates its joint distribution of
\((M_1,M_0,Y_1,Y_0)\).

\textbf{Proposition S3.} \emph{With \(\sigma_M,\sigma_Y>0\), a Gaussian
coupling of B.4 admits an independent response process if and only if at
least one of the following holds.}

\begin{enumerate}
\def\labelenumi{\arabic{enumi}.}
\tightlist
\item
  \(\rho_Y=1\).
\item
  \(\rho_M=1\) and \(\beta_1\ne0\).
\item
  \(\rho_M=-1\).
\end{enumerate}

\emph{Proof.} Return to the original coordinates. A common independent
standard normal error suffices for case 1. For cases 2 and 3 take
\(Z\sim N(0,I_2)\) independent of the mediator pair,
\(v(t)=(\cos t,\sin t)^\top\) and \(\vartheta=\arccos\rho_Y\). Set \[
g(m,c,Z)=a_Y(c)+\theta_2m+\sigma_Y v\{t_c(m)\}^\top Z.
\] In case 2, \(M_1=M_0+\beta_1\), so take
\(t_c(m)=\frac{\vartheta[m-\mu_M(c)]}{\beta_1}\). In case 3,
\(M_1+M_0=2\kappa\) with \(\kappa=\mu_M(c)+\beta_1/2\). Take
\(t_c(m)=\vartheta\,\mathbf 1\{m\ge\kappa\}\). The midpoint has
probability zero. In both cases the angles differ by \(\pm\vartheta\)
almost surely. Conditional on the mediator pair, the standardised errors
are jointly normal with standard normal margins and correlation
\(\cos\vartheta=\rho_Y\). The conditional distribution is the same for
almost every mediator pair, including when \(\rho_Y=\pm1\).

If \(\rho_M=1\) and \(\beta_1=0\), the inputs coincide almost surely,
forcing \(\rho_Y=1\) regardless of \(\theta_2\). For any representation
write \(R(m)=\{g(m,c,W)-a_Y(c)-\theta_2m\}/\sigma_Y\) and
\(K(u,v)=E[R(u)R(v)]\). By substitution and B.4,
\(K(M_1,M_0)=E[E_1E_0\mid M_1,M_0]=\rho_Y\) almost surely for the
standardised errors \(E_j=R(M_j)\). When \(|\rho_M|<1\), the mediator
density is positive on \(\mathbb R^2\), so \(K=\rho_Y\) Lebesgue-almost
everywhere.

For each bounded interval \(I\) of positive length,
\(E\int_I R(m)^2\,\mathrm dm=|I|\) by Tonelli's theorem. Almost every
path is locally square integrable. Put
\(T_I=|I|^{-1}\int_I R(m)\,\mathrm dm\). Since \(E|R(u)R(v)|\le1\),
Fubini's theorem gives \(E[T_IT_J]=\rho_Y\) for all such \(I,J\),
including \(I=J\). Hence \(E[(T_I-T_J)^2]=0\). On one event of
probability one, all intervals with rational endpoints have average
\(T=T_{[0,1]}\). Continuity of the indefinite integral extends the
identity to all endpoints. Lebesgue differentiation gives \(R(m)=T\) for
almost every \(m\in\mathbb R\) on that event. Thus
\(1=E\int_0^1 R(m)^2\,\mathrm dm=E[T^2]=\rho_Y\). \(\square\)

Suppose a member of \(\mathcal P\) generates a Gaussian coupling of B.4
with \(|\rho_M|<1\). Then, with probability one, \(R(m)=T\) for
Lebesgue-almost every \(m\). Equivalently, by Tonelli's theorem, for
Lebesgue-almost every fixed mediator value this equality holds almost
surely. Replacing the residual at one fixed input by an independent
standard normal leaves the joint distribution of the mediators and
nested outcomes unchanged.

In the Gaussian model of B.4, A5 implies \(\rho_M=\rho_Y=0\). The
resulting coupling belongs to \(\mathcal A\) by the construction in C.3
but admits no independent response process by Proposition S3. More
generally, the Gaussian mediator distributions are atomless and mutually
absolutely continuous. Under A5, Proposition 1(ii) would require \(G_m\)
to be a point mass for almost every \(m\), whereas \(\sigma_Y>0\). Thus
no member of \(\mathcal P\) satisfies A5. By Proposition S2, however, a
member of \(\mathcal P\) attains the same value of \(P_{\mathrm{med}}\)
as the A5 coupling.

Under reflection, \(K(m,2\kappa-m)=\rho_Y\) for almost every \(m\)
because \(M_0\) has a positive density. Choose \(m_n\ne\kappa\) in this
set tending to \(\kappa\). Put \(U_n=R(m_n)\) and
\(V_n=R(2\kappa-m_n)\). Almost sure path continuity at \(\kappa\) gives
\(U_nV_n\to R(\kappa)^2\) almost surely. Since
\(E[(U_nV_n)^2]\le(EU_n^4\,EV_n^4)^{1/2}=3\), uniform integrability
gives \(\rho_Y=E[R(\kappa)^2]=1\). Mean-square continuity there gives
\(2(1-\rho_Y)=\|U_n-V_n\|_2^2\to0\) directly. Thus, when \(\rho_M=-1\),
either form of continuity at \(\kappa\) requires \(\rho_Y=1\). Cases 1
and 2 admit continuous response processes. Proposition S2 imposes
neither continuity condition and therefore does not establish the
attainable range under either restriction.

\subsection{\texorpdfstring{C.4 Positive dependence need not increase
\(P_{\mathrm{med}}\)}{C.4 Positive dependence need not increase P\_\{\textbackslash mathrm\{med\}\}}}\label{c.4-positive-dependence-need-not-increase-p_mathrmmed}

In the Gaussian coupling family of B.4, increasing either error
correlation cannot decrease \(P_{\mathrm{med}}\) when the mediated mean
shift is positive. We examine whether positive dependence between two
normally distributed outcomes is sufficient to give a score at least as
large as the score under independence.

Let \((U, V)\) have uniform margins on \((0,1)\). Divide the unit square
into \(8 \times 8\) cells and assign cell \((i,j)\) probability
\(p_{ij} = A_{ij}/6720\), where \[
A = \begin{pmatrix}
105&105&630&0&0&0&0&0\\
105&105&30&120&480&0&0&0\\
105&105&30&120&60&420&0&0\\
105&105&30&120&60&84&336&0\\
105&105&30&120&60&84&336&0\\
105&105&30&120&60&84&56&280\\
105&105&30&120&60&84&56&280\\
105&105&30&120&60&84&56&280
\end{pmatrix}.
\] Within a cell, draw the coordinates independently and uniformly.
Every row and column sums to 840, and the margins are uniform. For each
\(j\), the sum of the first \(j\) entries of row \(i\) is nonincreasing
in \(i\), which makes \(V\) stochastically increasing in \(U\). Set
\(Y_1 = \delta + \Phi^{-1}(U)\) and \(Y_0 = \Phi^{-1}(V)\) with
\(\delta = \sqrt2\,\Phi^{-1}(0.68)\); under independence
\(P(Y_1 > Y_0) = 0.68\). Under this coupling ties have probability zero
and \(P(Y_1 > Y_0) = 0.5996\). With \(m_i = (i - 1/2)/8\), the Spearman
correlation is \(12\sum_{i,j} p_{ij} m_i m_j - 3 = 39/128\).

Thus, although \(V\) is stochastically increasing in \(U\), the
probability of a favourable shift decreases from 0.68 under independence
to 0.5996 under this coupling. The construction concerns two normal
marginal distributions and does not establish compatibility with the
mediation model. The script \texttt{code/check\_positive\_dependence.R}
verifies the margins, stochastic increase, correlation and integrals.

\subsection{C.5 The two couplings fixed by
A5}\label{c.5-the-two-couplings-fixed-by-a5}

Assumption A5 restricts two joint distributions. A5(i) specifies
conditional independence of \(M(1)\) and \(M(0)\) given \(C\). For
almost every pair of distinct mediator values, A5(ii) specifies
conditional independence of \(Y_1\) and \(Y_0\) given the mediator pair
and \(C\). When \(M(1)=M(0)\), both nested outcomes equal \(Y(1,M(0))\),
and the score is one-half.

Supplementary Table~\ref{tbl-couplings} summarises the results obtained
by retaining or relaxing each part of A5. Throughout the table, we
retain A1, joint A2, A3, A4 and the conditional distribution equalities
for the nested outcomes.

\begingroup\small\setstretch{1.22}

\begin{longtable}[]{@{}
  >{\raggedright\arraybackslash}p{(\linewidth - 6\tabcolsep) * \real{0.2500}}
  >{\raggedright\arraybackslash}p{(\linewidth - 6\tabcolsep) * \real{0.2500}}
  >{\raggedright\arraybackslash}p{(\linewidth - 6\tabcolsep) * \real{0.2500}}
  >{\raggedright\arraybackslash}p{(\linewidth - 6\tabcolsep) * \real{0.2500}}@{}}
\caption{Values of \(P_{\mathrm{med}}\) when each part of A5 is retained
or dropped. In the third row
\(\bar\ell = \sum_{a,b} p_{1a}p_{0b}\ell_{ab}\) and
\(\bar u = \sum_{a,b} p_{1a}p_{0b}u_{ab}\), with
\(\ell_{aa} = u_{aa} = \tfrac12\), and the attainment step of Theorem 3
is applied with \(\mu_{ab} = p_{1a}p_{0b}\). The Gaussian ranges in the
last row also hold over \(\mathcal P\) without imposing
continuity.}\label{tbl-couplings}\tabularnewline
\toprule\noalign{}
\begin{minipage}[b]{\linewidth}\raggedright
Mediator pair
\end{minipage} & \begin{minipage}[b]{\linewidth}\raggedright
Nested outcomes given distinct mediator values and \(C\)
\end{minipage} & \begin{minipage}[b]{\linewidth}\raggedright
\(P_{\mathrm{med}}\)
\end{minipage} & \begin{minipage}[b]{\linewidth}\raggedright
Source
\end{minipage} \\
\midrule\noalign{}
\endfirsthead
\toprule\noalign{}
\begin{minipage}[b]{\linewidth}\raggedright
Mediator pair
\end{minipage} & \begin{minipage}[b]{\linewidth}\raggedright
Nested outcomes given distinct mediator values and \(C\)
\end{minipage} & \begin{minipage}[b]{\linewidth}\raggedright
\(P_{\mathrm{med}}\)
\end{minipage} & \begin{minipage}[b]{\linewidth}\raggedright
Source
\end{minipage} \\
\midrule\noalign{}
\endhead
\bottomrule\noalign{}
\endlastfoot
Independent, A5(i) & Independent, A5(ii) & point value & Theorem 2 \\
Unrestricted & Independent, A5(ii) & discretised transportation range
(NHEFS) & Section 7.1 \\
Independent, A5(i) & Unrestricted & \([\bar\ell, \bar u]\) (finite
supports) & Theorem 3 \\
Unrestricted & Unrestricted & \(I_{\mathrm{C}}\) (finite supports). For
Gaussian margins, \((L_{\mathrm G},1]\), \((0,1)\) and
\([0,1-L_{\mathrm G})\) for positive, zero and negative shifts,
respectively. & Theorem 3 and Propositions S1 and S2 \\
\end{longtable}

\endgroup

\clearpage

\begin{figure}

\centering{

\pandocbounded{\includegraphics[keepaspectratio,alt={The left panel pairs potential mediator values and distinguishes equal from distinct values. The right panel pairs nested outcomes conditional on distinct mediator values. The two parts of A5 impose independence at the corresponding stages.}]{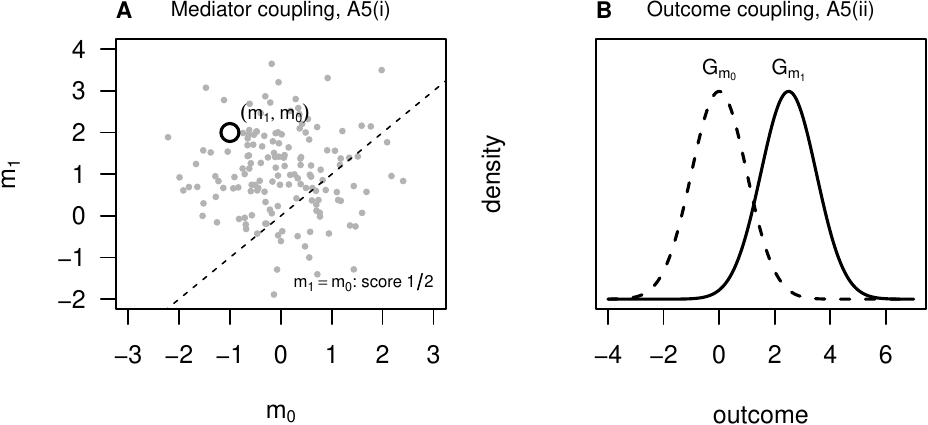}}

}

\caption{\label{fig-couplings}The two couplings fixed by A5. A: the
joint distribution of \((M(1), M(0))\) given \(C\), which A5(i) fixes to
independence; the grey points are illustrative independent draws. On the
diagonal \(m_1 = m_0\) (dashed) the two nested outcomes coincide and
score \(\tfrac12\) under every coupling. B: at an off-diagonal pair
\((m_1, m_0)\) (open circle), the nested outcomes have distributions
\(G_{m_1}\) and \(G_{m_0}\), and A5(ii) fixes their coupling to
independence. The curves are illustrative.}

\end{figure}

Supplementary Figure~\ref{fig-couplings} illustrates the two conditional
independence assumptions. Relaxing A5(i) allows the potential mediator
values to be dependent. Relaxing A5(ii) allows the nested outcomes to be
dependent given distinct mediator values and \(C\).

Two additional classes require separate consideration. Under block
independence (\(\mathcal B\)), one joint distribution of the response
vector must apply to every mediator pair with positive probability.
Consequently, the outcome coupling cannot be chosen separately for each
pair. In Example 1, this restriction reduces
\(I_{\mathrm C}=[7/15,8/15]\) to \(I_{\mathrm B}=\{1/2\}\). Class
\(\mathcal U\) allows all couplings of the nested outcome margins and
provides an outer bound on the values attainable under the mediation
model.

\clearpage

\section{Supplementary Material D: Finite
Supports}\label{supplementary-material-d-finite-supports}

\begingroup
\setstretch{1.50}
\setlength{\parskip}{2pt}
\setlength{\abovedisplayskip}{5pt}
\setlength{\belowdisplayskip}{5pt}

Fix a covariate stratum with \(0<P(X=1)<1\) and suppress \(C\) in the
notation. Let the outcome take ordered values \(1,\ldots,K\). By A4(ii),
\(p_{0j}>0\) implies \(p_{1j}>0\). We therefore exclude mediator values
with \(p_{1j}=0\) and index the remaining values by \(j=1,\ldots,J\).
Lemma S1 specifies the potential outcomes at the excluded mediator
values.

Let \(g_j\) and \(h_j\) denote the conditional distributions of \(Y\)
given \(M=j\) under treatment and control, respectively. Write
\(M_x=M(x)\), \(V_j=Y(1,j)\), \(V=(V_1,\ldots,V_J)\) and \(W_x=V_{M_x}\)
for \(x=0,1\). Let \(\nu\) denote a joint distribution of
\((M_1,M_0,V)\). Class \(\mathcal{C}\) comprises all such distributions
satisfying \(P_\nu(M_x=j)=p_{xj}\), \(V_j\sim g_j\) and
\(V_j\indep(M_1,M_0)\) for each \(j\).

\subsection{D.1 Completion}\label{d.1-completion}

\textbf{Lemma S1 (Completion).} \emph{Every \(\nu \in \mathcal{C}\)
extends to a full distribution of
\((X, M_0, M_1,\allowbreak \{Y(x,j)\})\) reproducing the observed
distribution, satisfying A1--A4, and preserving the joint distribution
of \((W_1, W_0)\).}

\emph{Proof.} Set \(e = P(X = 1 \mid C)\) and pick arbitrary outcome
distributions \(h_j\) where \(p_{0j}=0\) and \(f_j\) for removed
categories (\(p_{1j}=p_{0j}=0\)). Independently of \(\nu\), adjoin
mutually independent \(V_j \sim f_j\) (removed categories) and
\(U_j \sim h_j\), setting \(Y(0,j)=U_j\) and \(Y(1,j)=V_j\). Draw
\(X \sim \text{Bernoulli}(e)\) independently of all potential variables
and set \(M = M_X\), \(Y = Y(X, M_X)\). Then
\(P(X=1, M=j, Y=k) = e\,P_\nu(M_1=j, V_j=k) = e\,p_{1j}g_j(k)\) by
coordinatewise independence, and
\(P(X=0, M=j, Y=k) = (1-e)p_{0j}h_j(k)\). Independence of \(X\) gives
A1(i); \(V_j \indep M_1\) and \(U_j \indep M_0\) give A1(ii); joint A2
holds by hypothesis for \(Y(1,j)\) and by construction for \(Y(0,j)\);
A3 and A4 follow by definition. \(\square\)

\emph{Remark S4.} Lemma S1 establishes that every distribution in
\(\mathcal{C}\) is compatible with at least one full potential outcome
model satisfying A1--A4 and reproducing the observed distribution. The
observed distribution alone does not establish treatment
exchangeability. Requiring \(V\indep(M_1,M_0)\) gives the strictly
stronger block independence condition defining \(\mathcal{B}\).

\newpage

\subsection{D.2 Proof of Theorem 3}\label{d.2-proof-of-theorem-3}

\emph{Proof.} \emph{Necessity.} By A1(i) and A3,
\(P(M_x=j)=P(M_x=j\mid X=x)=p_{xj}\). For \(p_{1j}>0\), A1(i), A1(ii)
and A3 give \[
P(V_j=k)=P(V_j=k\mid X=1)=P(V_j=k\mid X=1,M=j)=g_j(k).
\] Joint A2 implies \(V_j\indep(M_1,M_0)\) for each \(j\). Hence
\(\nu\in\mathcal C\). Setting \(\mu_{ab} = P(M_1=a, M_0=b)\) gives
\(\mu \in \mathcal{T}\). For each mediator pair \((a,b)\) with positive
joint probability \(\mu_{ab}>0\), coordinatewise independence gives
\(V_j \mid (M_1=a, M_0=b) \sim g_j\): for \(a \ne b\), \((V_a, V_b)\)
couples \(g_a\) and \(g_b\) with conditional score in
\([\ell_{ab}, u_{ab}]\); for \(a=b\), \(W_1 = W_0\) scores
\(\tfrac12 = \ell_{aa} = u_{aa}\). Averaging over
\(\mu \in \mathcal{T}\) gives \(P_{\mathrm{med}} \in I_{\mathrm{C}}\).

\emph{Attainment and interval.} To attain the lower endpoint, choose a
mediator coupling \(\mu\) that minimises
\(\sum_{a,b}\mu_{ab}\ell_{ab}\). For each pair of distinct mediator
values with \(\mu_{ab}>0\), choose a coupling \(\pi_{ab}\) of \(g_a\)
and \(g_b\) that attains \(\ell_{ab}\). For pairs with zero probability,
the choice of conditional distribution is immaterial. Define \[
Q_{ab}(v)=\begin{cases}
\pi_{ab}(v_a,v_b)\displaystyle\prod_{j\notin\{a,b\}}g_j(v_j),&a\ne b,\\[4pt]
\displaystyle\prod_jg_j(v_j),&a=b.
\end{cases}
\] The joint distribution \(P(M_1=a,M_0=b,V=v)=\mu_{ab}Q_{ab}(v)\)
preserves coordinatewise independence and attains the lower endpoint.
Replacing the local minima by the corresponding maxima and maximising
over \(\mu\) gives the upper endpoint. Lemma S1 extends both
distributions to full potential outcome models.

In \(z_{abv} = P(M_1=a, M_0=b, V=v)\), \(\mathcal{C}\) is defined by
nonnegativity, the mediator margins, and
\(\sum_{v: v_j=k} z_{abv} = g_j(k)\sum_v z_{abv}\). These linear
constraints define a nonempty, compact and convex set \(\mathcal C\).
Let \(\nu_{\min}\) and \(\nu_{\max}\) denote distributions attaining the
lower and upper endpoints, respectively. For \(0\leq t\leq1\), the
mixture \(t\nu_{\min}+(1-t)\nu_{\max}\) belongs to \(\mathcal C\).
Because \(P_{\mathrm{med}}\) is linear in the joint distribution, these
mixtures attain every value in \(I_{\mathrm C}\). Lemma S1 extends each
mixture to a full potential outcome model. \(\square\)

\par\endgroup

\newpage

\subsection{D.3 Proof of Theorem 4}\label{d.3-proof-of-theorem-4}

\begingroup\setstretch{1.54}

\emph{Proof.} \emph{Part (i).} Under block independence,
\(\nu=\mu\otimes q\), where \(\mu\in\mathcal T\) and \(q\in\Gamma\).
Hence \(I_{\mathrm B}=F(\mathcal T\times\Gamma)\). The construction in
Lemma S1 preserves the joint distribution of \((M_1,M_0,V)\) and
therefore preserves block independence. Because \(F\) is continuous and
\(\mathcal T\times\Gamma\) is compact and connected, \(I_{\mathrm B}\)
is a compact interval. At any optimum \((\mu^*, q^*)\), linearity of
\(F(\cdot, q^*)\) gives an optimal vertex \(\mu'\), and optimising
\(F(\mu', \cdot)\) gives an optimal vertex \(q'\). Writing
\(L_{\mathrm{C}} = \min_{\mu\in\mathcal{T}} \sum_{a,b}\mu_{ab}\ell_{ab}\),
\[
F(\mu, q) - L_{\mathrm{C}} = \Bigl(\sum_{a,b}\mu_{ab}\ell_{ab} - L_{\mathrm{C}}\Bigr) + \sum_{a,b}\mu_{ab}\{\E_q[\operatorname{score}(V_a,V_b)] - \ell_{ab}\} \ge 0,
\] with diagonal terms zero (\(\ell_{aa} = \tfrac12\)). Equality holds
iff \(\mu\) is optimal for \(L_{\mathrm{C}}\) and \(q\) attains
\(\ell_{ab}\) for every mediator pair \((a,b)\) with \(a \ne b\) and
\(\mu_{ab}>0\). Write an optimal mediator coupling as
\(\mu=\sum_i\lambda_i\mu^{(i)}\), where the \(\mu^{(i)}\) are vertices
and the positive weights sum to one. By linearity, each vertex in this
representation is optimal. By nonnegativity, every cell with positive
probability under \(\mu^{(i)}\) also has positive probability under
\(\mu\). Hence it suffices to check optimal vertices.

For an optimal vertex \(\mu\), let \(E=\{(a,b):a\ne b,\mu_{ab}>0\}\). To
determine whether one joint distribution of the response vector attains
all the local minima on \(E\), define \[
P_E(v)=\sum_{(a,b)\in E}\{\operatorname{score}(v_a,v_b)-\ell_{ab}\}
\qquad\text{and}\qquad
\kappa_E=\min_{q\in\Gamma}\E_q[P_E(V)].
\] Each expected difference in the sum is nonnegative. Consequently,
\(\kappa_E=0\) if and only if one \(q\in\Gamma\) attains every local
minimum on \(E\).

Let \(S=\prod_j\operatorname{supp}g_j\). The product distribution
\(\bigotimes_j g_j\) belongs to \(\Gamma\), and the objective is bounded
below by zero. Strong linear programming duality therefore applies. Thus
\(\kappa_E > 0\) iff there exist \(\phi_j\) on
\(\operatorname{supp} g_j\) with \(\sum_j \phi_j(v_j) \le P_E(v)\) on
\(S\) and \(\sum_j \E_{g_j}[\phi_j] > 0\). It follows that
\(L_{\mathrm{B}} > L_{\mathrm{C}}\) iff such a certificate exists at
every optimal vertex for \(L_{\mathrm{C}}\). The upper-endpoint
statement replaces \(\ell_{ab}\) by \(u_{ab}\) and \(P_E\) by
\(P_E^+(v) = \sum_{(a,b)\in E}\{u_{ab} - \operatorname{score}(v_a,v_b)\}\).

\par\endgroup

\newpage

\emph{Part (ii).} Write \(\E_{g_a}[\alpha] = \sum_k g_a(k)\alpha_k\).
For every \(\mu \in \mathcal{T}\),
\(\sum_{a,b}\mu_{ab}(\E_{g_a}[\alpha] + \E_{g_b}[\psi]) = \E_{r_1}[\alpha] + \E_{r_0}[\psi] = L_{\mathrm{U}}\);
subtracting from \(\sum_{a,b}\mu_{ab}\ell_{ab}\) yields
\(L_{\mathrm{C}} - L_{\mathrm{U}} = \min_{\mu\in\mathcal{T}}\sum_{a,b}\mu_{ab} d_{ab}\).
Weak duality gives \(d_{ab} \ge 0\) off the diagonal, and
\(\alpha_k + \psi_k \le \tfrac12\) gives \(d_{aa} \ge 0\) (on active
cells if the dual is restricted to
\(\operatorname{supp} r_1 \times \operatorname{supp} r_0\)). With
nonnegative costs, the minimum vanishes iff all mass can travel on
zero-cost cells; in the flow network with source-to-row capacities
\(p_{1a}\), unbounded arcs on \(\{d_{ab}=0\}\), and column-to-sink
capacities \(p_{0b}\), the feasibility theorem of Gale
(\citeproc{ref-gale1957flows}{1957}) (max-flow min-cut) gives
\(\sum_{a\in A} p_{1a} \le \sum_{b\in N(A)} p_{0b}\) for all row sets
\(A\) with \(p_{1a}>0\). For the upper endpoints, an optimal majorising
dual \((\alpha, \psi)\)
(\(\alpha_k + \psi_l \ge \operatorname{score}(k,l)\)) gives
\(d^+_{ab} = \E_{g_a}[\alpha] + \E_{g_b}[\psi] - u_{ab} \ge 0\),
\(U_{\mathrm{U}} - U_{\mathrm{C}} = \min_{\mu\in\mathcal{T}}\sum_{a,b}\mu_{ab} d^+_{ab}\),
and the same weighted Hall inequalities
(\citeproc{ref-hall1935representatives}{Hall, 1935}, Theorem 1) on
\(\{d^+_{ab}=0\}\). \(\square\)

\textbf{Corollary S1 (Graphical sufficient condition).} \emph{Let
\(\mu\) be an optimal vertex for \(L_{\mathrm{C}}\) with off-diagonal
support \(E\), and form the undirected graph on \(\{1,\ldots,J\}\) with
edges \(\{a,b\}\) for \((a,b) \in E\). If this graph is a forest and
every bidirectional edge satisfies \(\ell_{ab} = u_{ab}\), then
\(L_{\mathrm{B}} = L_{\mathrm{C}}\) (and analogously for
\(U_{\mathrm{B}} = U_{\mathrm{C}}\)).}

\emph{Proof.} Because
\(\operatorname{score}(u,v)+\operatorname{score}(v,u)=1\), both minima
\(\ell_{ab}\) and \(\ell_{ba}\) are attainable by one pair distribution
iff \(\ell_{ab} + \ell_{ba} = 1\), equivalently \(\ell_{ab} = u_{ab}\).
Choose an optimal joint distribution for each edge and select a root for
each tree. Orient the edges away from the root, transposing the selected
joint distribution when necessary. Draw the root from its marginal
distribution. For a parent \(a\) and child \(b\), draw \(V_b\)
conditional on \(V_a=k\) from \(\pi_{ab}(k,\cdot)/g_a(k)\) whenever
\(g_a(k)>0\). The conditional distribution can be chosen arbitrarily
when \(g_a(k)=0\). Draw isolated coordinates independently from their
marginal distributions. By induction along each tree, every coordinate
has margin \(g_j\) and every edge carries \(\pi_{ab}\), giving
\(\kappa_E = 0\). (A transportation vertex is acyclic as a bipartite
graph, whereas identifying row and column labels can create cycles on
\(\{1,\ldots,J\}\); the condition is sufficient, not necessary.)
\(\square\)

\newpage

\subsection{D.4 Point identification}\label{d.4-point-identification}

\begingroup\setstretch{1.46}\setlength{\parskip}{2pt}\setlength{\abovedisplayskip}{5pt}\setlength{\belowdisplayskip}{5pt}

Let \(A = \{a : p_{1a} > 0\}\) and \(B_0 = \{b : p_{0b} > 0\}\); every
cell of \(A \times B_0\) receives positive mass under the product plan
\(p_1 \otimes p_0\). We call these cells, those with
\(p_{1a}p_{0b} > 0\), active.

\emph{Class \(\mathcal{C}\).} \(I_{\mathrm C}\) is a single point if and
only if \(\ell_{ab}=u_{ab}=c_{ab}\) on every active cell and
\(c_{ab}=s_a+t_b\) on \(A\times B_0\). The common score is then
\(\sum_{a\in A}p_{1a}s_a+\sum_{b\in B_0}p_{0b}t_b\).

If \(\ell_{ab}<u_{ab}\) in an active cell, the product coupling
\(p_1\otimes p_0\) assigns positive probability to that cell. Varying
only \(Q_{ab}\) in the proof of Theorem 3 then changes the expected
score.

Suppose instead that \(\ell_{ab}=u_{ab}=c_{ab}\) on every active cell.
At the product coupling, we can add a sufficiently small amount to two
opposite corners of any rectangle in \(A\times B_0\) and subtract it
from the other two without changing either margin. Constancy of the
expected score therefore requires \[
c_{ab}+c_{a'b'}-c_{ab'}-c_{a'b}=0.
\] Conversely, fix \(a_0\in A\) and \(b_0\in B_0\). The equality gives
\(c_{ab}=c_{ab_0}+c_{a_0b}-c_{a_0b_0}\). Hence the expected score
depends only on the two mediator margins.

\emph{Class \(\mathcal{B}\).} Restrict to \(A \times B_0\) and \(S\).
Let \(F_{(a,b),v} = \operatorname{score}(v_a, v_b)\),
\(\mu_0 = p_1 \otimes p_0\), \(q_0 = \prod_j g_j\), and let \(D_m\) and
\(D_q\) span the direction spaces of \(\mathcal{T}\) and \(\Gamma\).
\(I_{\mathrm{B}}\) is a single point if and only if
\(D_m^\top F q_0 = 0\), \(D_q^\top F^\top \mu_0 = 0\) and
\(D_m^\top F D_q = 0\). Both product distributions are strictly positive
on their respective supports. Hence all sufficiently small perturbations
\(\mu_0+D_m x\) and \(q_0+D_q y\) are feasible. Varying \(x\) and \(y\)
separately shows that constancy requires the first two conditions.
Varying them jointly shows that the coefficient \(D_m^\top F D_q\) of
the bilinear term must also vanish. Conversely, the three conditions
make the score constant over \(\mathcal T\times\Gamma\).

\emph{Class \(\mathcal{U}\).} The product coupling \(r_1\otimes r_0\) is
strictly positive on
\(\operatorname{supp}r_1\times\operatorname{supp}r_0\). By the same
rectangle argument, \(I_{\mathrm U}\) is a single point if and only if
the score is additive on this support. For a binary outcome,
\(\operatorname{score}(k,l)=\tfrac12+\tfrac12(k-l)\) is additive.
Because
\(\varnothing\ne I_{\mathrm B}\subseteq I_{\mathrm C}\subseteq I_{\mathrm U}\),
all three sets contain only the value given by Equation 1 in the
main~text.\looseness=-1\relax

\par\endgroup

\newpage

\subsection{D.5 A separating family}\label{d.5-a-separating-family}

\textbf{Proposition S4 (A separating family).} \emph{For
\(K \ge J \ge 2\), uniform \(p_1 = p_0\) on \(J\) mediator values, and
uniform \(g_j\) on \(K\) outcome levels,
\(I_{\mathrm{C}} = I_{\mathrm{U}} = [1/K, 1-1/K]\) and
\(I_{\mathrm{B}} = [1/J, 1-1/J]\).}

\emph{Proof.} For uniform margins on \(K\) levels, \(\alpha_k = k/K\)
and \(\psi_l = (1-l)/K\) satisfy
\(\alpha_k + \psi_l \le \operatorname{score}(k,l)\) with expected sum
\(1/K\), attained by a cyclic one-step shift coupling. A derangement
mediator permutation puts zero mass on the diagonal and uses these local
couplings independently, attaining \(1/K\) in \(\mathcal{C}\) (and hence
in \(\mathcal{U}\)); by
\(\operatorname{score}(u,v)+\operatorname{score}(v,u)=1\), the upper
endpoint is \(1 - 1/K\) in both, giving
\(I_{\mathrm{C}} = I_{\mathrm{U}} = [1/K, 1-1/K]\).

For \(\mathcal{B}\), vertices of \(\mathcal{T}\) are \(\sigma/J\) for
permutations \(\sigma\). Along any cycle of length \(d \ge 2\),
\(\sum \operatorname{score}(v_a, v_{\sigma(a)}) \ge 1\) (if all values
tie, the sum is \(d/2 \ge 1\); otherwise some step is strictly positive
and scores \(1\)); fixed points score \(\tfrac12\). Hence
\(F(\mu, q) \ge 1/J\) for all \((\mu, q) \in \mathcal{T}\times\Gamma\).
Taking a \(J\)-cycle, sampling a \(J\)-subset of \(\{1,\ldots,K\}\)
uniformly, placing it in ascending order around the cycle, and
randomising the \(J\) rotations yields exactly one win and no ties with
marginal \(P(V_j=k) = \binom{K-1}{J-1}\binom{K}{J}^{-1} J^{-1} = 1/K\),
attaining \(1/J\). Symmetry \(F(\mu,q) = 1 - F(\mu^\top, q)\)
(\(\mu^\top \in \mathcal{T}\)) yields \(1 - 1/J\), and connectedness
fills \([1/J, 1-1/J]\). \(\square\)

\begin{figure}

\centering{

\pandocbounded{\includegraphics[keepaspectratio,alt={In the first example, the block class gives a single score and the coordinatewise class gives a narrower interval than unrestricted coupling. In the second example, the coordinatewise and unrestricted intervals coincide and widen with the number of outcome levels, while the block interval stays fixed.}]{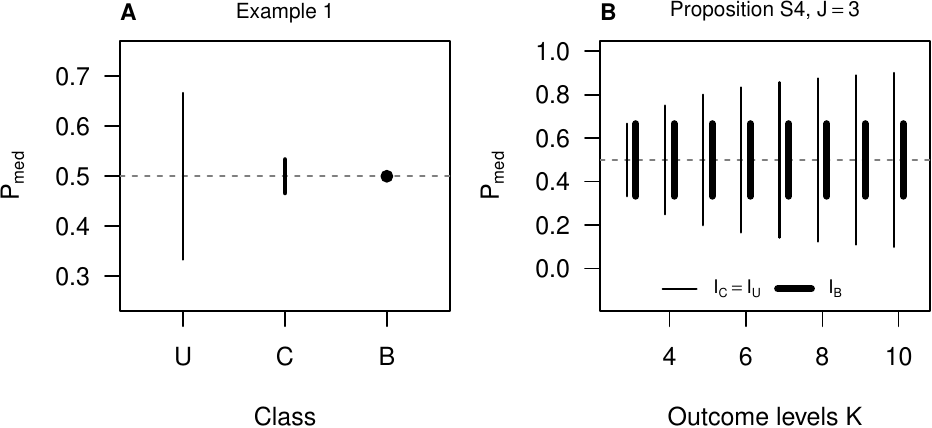}}

}

\caption{\label{fig-separating}Score sets for the three classes,
computed from the closed forms. (A) Example 1:
\(I_{\mathrm{U}} = [1/3, 2/3]\) over couplings of the nested margins,
\(I_{\mathrm{C}} = [7/15, 8/15]\), and \(I_{\mathrm{B}} = \{1/2\}\). (B)
Proposition S4 with \(J = 3\) mediator values:
\(I_{\mathrm{C}} = I_{\mathrm{U}} = [1/K, 1 - 1/K]\) widens with the
number \(K\) of outcome levels, whereas \(I_{\mathrm{B}} = [1/3, 2/3]\)
does not change. The dashed line marks \(1/2\).}

\end{figure}

\emph{Remark S5.} In Example 1 (proved in C.2),
\(I_{\mathrm{B}} = \{1/2\}\) because the two mediator values have the
same marginal probabilities under treatment and control, implying
\(\mu_{10}=\mu_{01}\) and the two off-diagonal scores of one response
vector sum to one, giving strict inclusions
\(I_{\mathrm{B}} \subsetneq I_{\mathrm{C}} \subsetneq I_{\mathrm{U}}\).
Supplementary Figure~\ref{fig-separating} compares Example 1 with
Proposition S4 (\(J=3\)). In Proposition S4, increasing the number of
outcome levels widens the coordinatewise and unrestricted intervals,
whereas the block-independence interval depends only on the number of
mediator values.

\clearpage

\subsection{D.6 Computation and
checks}\label{d.6-computation-and-checks}

The scripts \texttt{code/nhefs\_example.R} and
\texttt{code/natality\_bounds.R} generate the NHEFS results and natality
class bounds, respectively, in \texttt{biometrics/results/}. The
separate reproduction package for this article stores the corresponding
CSV files in \texttt{jrssb/results/}. The package is not included in
this preprint. The natality script solves the inner and outer
transportation problems for classes \(\mathcal{C}\) and \(\mathcal{U}\)
as floating-point linear programs (\texttt{lpSolve}) with equality
constraints. For class \(\mathcal{B}\), whose optimisation is bilinear,
it enumerates the basic feasible solutions of \(\mathcal{T}\) and solves
a response linear program at each vertex. The A5 value is a plug-in
score under product draws, not a linear-programming result. Before
reporting the results, the natality script checks
\(I_{\mathrm{B}} \subseteq I_{\mathrm{C}} \subseteq I_{\mathrm{U}}\)
with the A5 value inside \(I_{\mathrm{B}}\) in every stratum, reproduces
Proposition S4 for \(J = 3\), \(K = 4\)
(\(I_{\mathrm{B}} = [1/3, 2/3]\), \(I_{\mathrm{C}} = [1/4, 3/4]\)), and
reproduces Example 1 (\(I_{\mathrm{B}} = \{1/2\}\),
\(I_{\mathrm{C}} = [7/15, 8/15]\), \(I_{\mathrm{U}} = [1/3, 2/3]\)). The
computation of the block-independence bounds uses the vertex
characterisation in Theorem 4(i). In five finite-support examples, exact
rational calculations gave identical coordinatewise bounds when we
optimised over the full joint distribution and when we used the
transportation formulation of Theorem 3
(\texttt{code/check\_natural\_pmed\_transport.wl}). We also verified the
completion construction and the cancellation of the two off-diagonal
contributions in Example 1. The numerical checks complement the
analytical proofs.

\begin{figure}

\centering{

\pandocbounded{\includegraphics[keepaspectratio,alt={Three nested score intervals appear for each age and parity stratum and for the aggregate. The aggregate block interval is below one-half, while the coordinatewise and unrestricted intervals contain one-half.}]{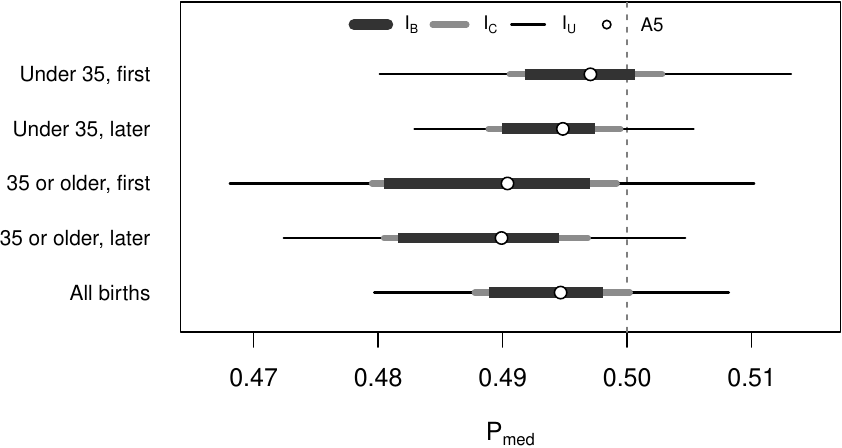}}

}

\caption{\label{fig-natality}Natality: plug-in score sets
\(I_{\mathrm{B}} \subseteq I_{\mathrm{C}} \subseteq I_{\mathrm{U}}\) for
\(P_{\mathrm{med}}\) (thick, medium and thin segments) by maternal age
and parity and in aggregate, with the A5 value (point) and \(1/2\)
(dashed line). All values are read from the results file. The horizontal
axis covers a narrow range around one half.}

\end{figure}

Supplementary Figure~\ref{fig-natality} displays the natality sets of
the main text. The model restrictions imply that
\(I_{\mathrm B}\subseteq I_{\mathrm C}\subseteq I_{\mathrm U}\) and that
\(I_{\mathrm B}\) contains the A5 value. At the observed cell
frequencies, both inclusions were strict in every stratum, and the A5
estimate lay in the interior of \(I_{\mathrm B}\).

\clearpage

\subsection{D.7 Binary mediator and continuous
outcome}\label{d.7-binary-mediator-and-continuous-outcome}

\begingroup\setstretch{1.45}

We now consider a binary mediator and a continuous outcome. Fix a
covariate stratum and let \(p_j=P(M_j=1\mid C)\) for \(j=0,1\). Suppose
that \(0<p_1<1\), so that both conditional outcome distributions are
identified under the retained identification assumptions. Write
\(V_m=Y(1,m)\sim G_m\) for \(m=0,1\), where \(G_m\) is continuous. Let
\(q = P(M_1=M_0=1 \mid C) \in [q_*, \min(p_1, p_0)]\) with
\(q_* = \max(0, p_1+p_0-1)\). The off-diagonal masses are
\(w_{10} = p_1 - q\) and \(w_{01} = p_0 - q\). Writing
\(h_{ij} = \E[\operatorname{score}(V_1, V_0) \mid M_1=i, M_0=j, C]\) for
cells of positive probability and using
\(\operatorname{score}(V_0,V_1) = 1 - \operatorname{score}(V_1,V_0)\) in
cell \(01\) yields \[
\E\{\operatorname{score}(W_1, W_0) \mid C\} = \tfrac12 + w_{10}(h_{10} - \tfrac12) - w_{01}(h_{01} - \tfrac12).
\] If a mediator pair has probability zero, its contribution to the
expected score is zero regardless of the value assigned to \(h_{ij}\).

Under joint A2 and A5(ii), the conditional distribution of \((V_1,V_0)\)
is \(G_1\otimes G_0\) for each unequal mediator pair of positive
probability. Writing \[
h_{\mathrm{ind}}=\E_{G_1\otimes G_0}[\operatorname{score}(V_1,V_0)],
\] we obtain \[
P_{\mathrm{med}}=\tfrac12+(p_1-p_0)(h_{\mathrm{ind}}-\tfrac12).
\] The expression does not depend on \(q\). Thus, A5(i) is unnecessary
for this result.

For continuous marginal distributions \(G_1\) and \(G_0\), Proposition 2
gives the lower and upper bounds \(\ell = \sup_t\{G_0(t)-G_1(t)\}\) and
\(u = 1-\sup_t\{G_1(t)-G_0(t)\}\), respectively. To establish sharpness,
let \(\ell < d < 1\) and \(U \sim \text{Uniform}(0,1)\). Setting
\(V_0 = G_0^{-1}(U)\) and \(V_1 = G_1^{-1}((U-d)\bmod 1)\)
(\(V_1 = G_1^{-1}(1/2)\) on \(U=d\)) gives \(V_1 < V_0\) on \(\{U>d\}\)
and expected score at most \(d \downarrow \ell\); \(\ell=1\) forces
score \(1\), and relabelling gives \(u\).

Under block independence, the joint distribution of \((V_1,V_0)\) is
independent of the mediator pair. Consequently, the same coupling
\(\pi\) of \(G_1\) and \(G_0\) applies to both unequal mediator pairs
whenever they have positive probability.

\newpage

\setlength{\abovedisplayskip}{5pt}
\setlength{\belowdisplayskip}{5pt}
\setlength{\abovedisplayshortskip}{2pt}
\setlength{\belowdisplayshortskip}{3pt}

For unequal mediator pairs of positive probability, block independence
permits dependence between \(V_1\) and \(V_0\), whereas A5(ii) requires
conditional independence. Writing
\(h_\pi=\E_\pi[\operatorname{score}(V_1,V_0)]\), we obtain \[
P_{\mathrm{med}}=\tfrac12+(p_1-p_0)(h_\pi-\tfrac12).
\] The infimum and supremum under block independence are therefore the
smaller and larger values, respectively, of this expression evaluated at
\(h_\pi=\ell\) and \(h_\pi=u\).

For class \(\mathcal{C}\), the infimum at fixed \(q\) uses the limiting
values \((h_{10}, h_{01}) = (\ell, u)\) (slope \(u-\ell \ge 0\) in
\(q\)) and the supremum uses \((u, \ell)\) (slope \(\ell-u \le 0\)).
Consequently, both bounds occur at \(q=q_*\). Let \(w_{10}^*=p_1-q_*\)
and \(w_{01}^*=p_0-q_*\). The resulting infimum and supremum are \[
L_{\mathrm{C}} = \tfrac12 + w_{10}^*(\ell - \tfrac12) - w_{01}^*(u - \tfrac12), \qquad
U_{\mathrm{C}} = \tfrac12 + w_{10}^*(u - \tfrac12) - w_{01}^*(\ell - \tfrac12).
\] Choosing response couplings attaining or approaching these limits on
off-diagonal cells (and any margin-preserving coupling on the diagonal)
lifts to a full model by the continuous analogue of Lemma S1, with
mixtures filling the interior; class \(\mathcal{U}\) applies the same
continuous-margin formula to \((1-p_j)G_0 + p_j G_1\).

\enlargethispage{\baselineskip}

\emph{Remark S6 (Open intervals).} Suppose \(G_0=G_1\) and the common
distribution is continuous. The infimum and supremum of the expected
score over couplings of \(G_1\) and \(G_0\) are zero and one,
respectively. Neither is attained because an almost-sure strict ordering
would contradict equality of the expectations of a bounded strictly
increasing function of the two outcomes.

For \(p_1=0.65\) and \(p_0=0.25\), \(q_*=0\), and the attainable
intervals are \[
I_{\mathrm{B}}=(0.30,0.70),\qquad I_{\mathrm{C}}=(0.05,0.95),\qquad I_{\mathrm{U}}=(0,1).
\] For a fixed feasible \(q>0\), the attainable interval under
coordinatewise independence is \((0.05+q,0.95-q)\). In contrast, when
\(p_1=p_0\), block independence gives \(P_{\mathrm{med}}=1/2\) for every
response coupling.

\endgroup

\newpage

\subsection{D.8 Proof of Theorem 5 and sensitivity
calculations}\label{d.8-proof-of-theorem-5-and-sensitivity-calculations}

\begingroup\setstretch{1.53}\setlength{\parskip}{3pt}\setlength{\abovedisplayskip}{6pt}\setlength{\belowdisplayskip}{6pt}

\emph{Proof of Theorem 5.} \emph{Model--mass equivalence.} Any
compatible potential outcome model induces feasible masses
\(Z_{ab}(u,v)\) satisfying (a)--(d) (by A1(i), A3, nested consistency at
equal mediator values, and the three radius bounds) with
\(P_{\mathrm{med}} = \sum_{a,b,u,v} \operatorname{score}(u,v)\,Z_{ab}(u,v)\).
Conversely, given feasible masses \(Z\), draw \((M_1, M_0) \sim \mu\).
For a mediator pair \((a,b)\) with \(\mu_{ab}>0\), draw
\((V_a, V_b) \sim Z_{ab}/\mu_{ab}\) (\(a \ne b\)) or one
\(V_a \sim Z^1_{aa}/\mu_{aa} = Z^0_{aa}/\mu_{aa}\) (\(a=b\)), draw
remaining treated coordinates from \(g_j\), draw \(Y(0,j) \sim h_j\)
independently for positive-probability control categories (arbitrary
otherwise), draw \(X \sim \text{Bernoulli}(P(X=1\mid C))\)
independently, and apply A3. At mediator values excluded because
\(p_{1j}=0\), define both potential outcomes as in Lemma S1. The
construction reproduces \(Z_{ab}\) for each pair of distinct mediator
values. When \(a=b\), the shared response reproduces \(Z_{aa}\) because
all its mass lies on \(u=v\). Treated cells reproduce
\(\sum_b Z^1_{ab}(u) = p_{1a}g_a(u)\) by (d), and control cells
reproduce \(p_{0b}h_b(v)\) by the column sums of \(\mu\).

\emph{Compactness and endpoint attainment.} Multiplying the two
inequalities in (b) by \(\mu_{ab}\) gives the following closed
constraints for every mediator pair \((a,b)\). \[
\tfrac12\lVert Z^1_{ab} - \mu_{ab}g_a\rVert_1 \le \delta\mu_{ab}, \qquad
\tfrac12\lVert Z^0_{ab} - \mu_{ab}g_b\rVert_1 \le \delta\mu_{ab}.
\] For \(a\ne b\), multiplying the inequality in (c) by \(\mu_{ab}^2\)
gives \[
\tfrac12\lVert \mu_{ab}Z_{ab} - Z^1_{ab}\otimes Z^0_{ab}\rVert_1 \le r_Y\mu_{ab}^2.
\] For \(a=b\), nested consistency requires \(Z_{aa}(u,v)=0\) whenever
\(u\ne v\). All three inequalities hold trivially when \(\mu_{ab}=0\).

The A5 reference array (product mediator table, reference margins,
independent off-diagonal responses, shared diagonal response) is
feasible. The feasible set is therefore nonempty and compact, and the
linear objective attains its minimum \(L_\delta\) and maximum
\(U_\delta\).\looseness=-1\relax

\setstretch{1.26}
\filbreak

\emph{Intermediate values.} We construct a continuous path from any
feasible array \(Z\) to the A5 reference array. Each of the following
three steps preserves conditions (a)--(d).

\begin{enumerate}
\def\labelenumi{\arabic{enumi}.}
\tightlist
\item
  Fix \(\mu\) and the diagonal cells. For each mediator pair \((a,b)\)
  with \(a\ne b\) and \(\mu_{ab}>0\), move \(Z_{ab}/\mu_{ab}\) linearly
  towards \((Z^1_{ab}/\mu_{ab}) \otimes (Z^0_{ab}/\mu_{ab})\),
  preserving margins and (d) while reducing the \(r_Y\) distance
  linearly.
\item
  Hold \(\mu\) fixed. For all pairs with \(\mu_{ab}>0\), use the same
  weight \(t\in[0,1]\) to interpolate the two conditional response
  margins linearly towards \(g_a\) and \(g_b\), respectively. For
  distinct mediator values, take the product of the interpolated
  margins. For equal mediator values, use one shared response. The
  resulting joint probabilities vary continuously. Because the initial
  and reference margins both reproduce the observed treated cell
  probabilities, condition (d) holds throughout the interpolation.
\item
  Move \(\mu\) linearly towards \(p_1\otimes p_0\) within
  \(\mathcal T\). For every pair that receives positive probability
  along this path, use independent draws from \(g_a\) and \(g_b\) if
  \(a\ne b\) and a single draw from \(g_a\) if \(a=b\). The row sums
  remain fixed, so (d) holds, and the total variation distance from
  \(p_1\otimes p_0\) decreases linearly.
\end{enumerate}

Traversing from a minimiser to the reference and then in reverse to a
maximiser yields every intermediate score by the intermediate value
theorem.

\emph{Limiting cases and aggregation.} At \((0,0,0)\), the three
restrictions fix the joint distribution of the potential mediators at
\(p_1\otimes p_0\), the conditional response margins at \(g_a\) and
\(g_b\), and their coupling at the product distribution when \(a\ne b\).
When \(a=b\), the two responses coincide. At \((0,1,1)\), any
\(\mu\in\mathcal T\) and any coupling of \(g_a\) and \(g_b\) for
\(a\ne b\) are admissible. Condition (d) follows from the row sums. By
the construction in D.2, the attainable scores therefore form
\(I_{\mathrm C}\), although the full model need not satisfy joint A2.
Because the restrictions apply separately within each covariate stratum,
we can attain the lower endpoints simultaneously and likewise the upper
endpoints. Weighting the stratum endpoints by the stratum probabilities
gives the population endpoints. \(\square\)

\par\endgroup

\begingroup\setstretch{1.36}\setlength{\parskip}{3pt}\setlength{\abovedisplayskip}{5pt}\setlength{\belowdisplayskip}{5pt}

\emph{Remark S7 (Computation, LP brackets, and natality thresholds).}
For fixed radii, we compute the endpoints by linear programming when
\(\delta=0\) or \(r_Y=1\). In the first case, (b) fixes the conditional
response margins. In the second, (c) imposes no restriction for
\(a\ne b\). The constraints in the proof of Theorem 5 are closed jointly
in the masses and the radii. With two radii fixed, the feasible masses
and remaining radius for which \(P_{\mathrm{med}}=1/2\) therefore form a
compact set. If this set is nonempty, the remaining radius attains its
minimum.\looseness=-1\relax

\filbreak

For \(\delta>0\) and \(r_Y<1\), consider a mediator pair \((a,b)\) with
\(a\ne b\) and \(\mu_{ab}>0\). Writing \(p = Z^1_{ab}/\mu_{ab}\),
\(q = Z^0_{ab}/\mu_{ab}\), and the linearisation
\(H = p \otimes g_b + g_a \otimes q - g_a \otimes g_b\) gives
\(\tfrac12\lVert H - p \otimes q\rVert_1 = \tfrac12\lVert (p-g_a)\otimes(q-g_b)\rVert_1 \le 2\delta^2\).

The array \(H\) need not be a probability distribution. The inequality
bounds the error incurred by replacing the product of the conditional
margins with its linear approximation. By the triangle inequality, a
coupling feasible under the original restriction at radius \(r_Y\)
satisfies the linearised restriction at radius \(r_Y+2\delta^2\).
Conversely, a coupling satisfying the linearised restriction at \(t\)
satisfies the original restriction at \(r_Y=\min\{1,t+2\delta^2\}\).

Let \(r_Y^\star\) denote the smallest outcome coupling radius for which
the identified interval contains one-half, with \(\delta\) and \(r_M\)
fixed. Set \(r_Y^\star=+\infty\) if no such radius exists. For
\(a\ne b\), replacing \(p\otimes q\) by \(H\) in (c) and multiplying by
\(\mu_{ab}\) gives, at fixed \(t\ge 0\), \[
\tfrac12\lVert Z_{ab}-Z^1_{ab}\otimes g_b-g_a\otimes Z^0_{ab}
+\mu_{ab}g_a\otimes g_b\rVert_1\le t\mu_{ab}.
\] Both sides vanish when \(\mu_{ab}=0\). We retain (a), (b), (d) and
the diagonal restriction in (c). Introducing an auxiliary variable for
each absolute value gives a linear programme. If the upper endpoint of
the linear programme is below one-half, then \(r_Y^\star>t-2\delta^2\).
If a feasible solution has a score above one-half and the reference
score is below one-half, then \(r_Y^\star\leq t+2\delta^2\).

\begingroup\setlength{\abovedisplayskip}{3pt}\setlength{\belowdisplayskip}{3pt}\setlength{\parskip}{0pt}
At the observed natality frequencies, the A5 reference score is below
one-half. With the Apgar margins fixed (\(\delta=0\)) and outcome
coupling unrestricted (\(r_Y=1\)), the smallest mediator coupling radius
that permits equal probabilities of favourable and unfavourable shifts
is approximately 2.3\% (Figure 1A). With the same margins and mediator
coupling unrestricted (\(r_M=1\)), the corresponding minimum outcome
coupling radius is approximately 31\% (Figure 1B). With independent
potential gestational-age categories (\(r_M=0\)) and unrestricted
outcome coupling, the minimum response-margin radius is approximately
0.29\%.

At \(r_M=0\) and \(\delta=1\%\), the linearisation error is bounded by
\(2\delta^2=0.0002\), or 0.02 percentage points. Using exact rational
arithmetic, we obtained an upper bound below one-half at \(t=7.27\%\)
and a feasible score above one-half at \(t=7.29\%\). Accounting for the
linearisation error gives \[
7.25\%<r_Y^\star\leq7.31\%.
\] A separate numerical analysis of the original bilinear problem using
SCIP gave the same bracket.\looseness=-1\relax\par\endgroup

\par\endgroup

\newpage

Within each gestational-age category, we compared the distribution of
Apgar scores among smokers in each maternal-age and birth-order stratum
with the corresponding distribution pooled across strata. The
birth-weighted mean total variation distance was 1.5\%. Among births at
37 weeks or later, the four distances ranged from 1.2\% to 4.0\%.

To assess the magnitude of these differences relative to sampling
variation, we generated 4,000 multinomial samples for each stratum and
gestational-age category using the pooled probabilities and the observed
number of births to smokers in that cell. For births at 37 weeks or
later, each observed distance exceeded twice the corresponding simulated
95th percentile. These observed differences provide a reference for
interpreting the \(0.29\%\) threshold for \(\delta\). They do not
identify the magnitude of departures from the assumed conditional
response distributions.

\section{Supplementary Material E: Simulation and NHEFS
Results}\label{supplementary-material-e-simulation-and-nhefs-results}

\subsection{E.1 NHEFS under Gaussian
couplings}\label{e.1-nhefs-under-gaussian-couplings}

\begin{figure}[H]

\centering{

\includegraphics[width=0.9\linewidth,height=\textheight,keepaspectratio,alt={All three curves remain below one-half and stop at an outcome error correlation of 0.999. Panel B shows their separation near one. The grey band includes one-half.}]{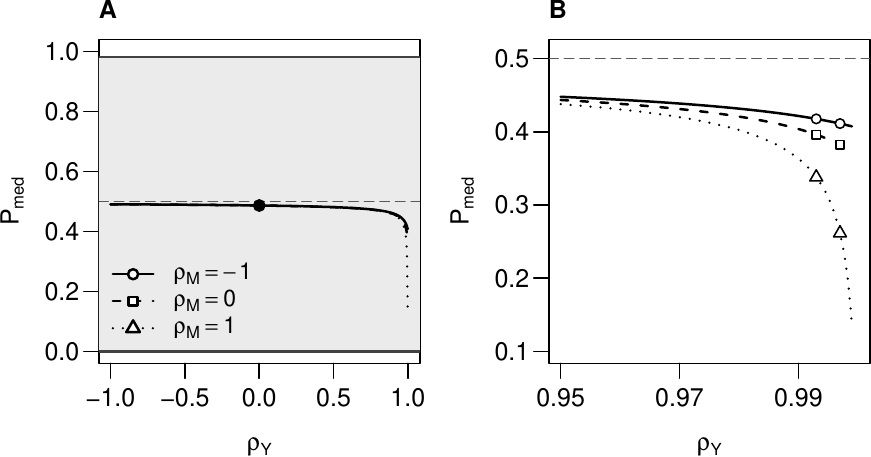}

}

\caption{\label{fig-nhefs}NHEFS: \(P_{\mathrm{med}}\) for \(-\)SBP under
Gaussian couplings. Panel A shows the estimated probabilities for
\(-1\leq\rho_Y\leq0.999\). The filled point marks A5 and the grey band
shows the outer bounds over couplings of the nested margins. Panel B
enlarges the region near \(\rho_Y=1\). Open symbols distinguish the
three mediator error correlations \(\rho_M\). At \(\rho_M=1\), the
estimate decreases from 0.134 at \(\rho_Y=0.999\) to zero at
\(\rho_Y=1\). At the latter endpoint, outside Panel B, the mediated
shift is constant and negative (main-text Equation 3). The long-dashed
line marks one-half.\\
Alt text: All three curves remain below one-half and stop at an outcome
error correlation of 0.999. Panel B shows their separation near one. The
grey band includes one-half.}

\end{figure}

In both NHEFS regressions, we used indicator variables for education,
exercise and physical activity, with the first category of each variable
as the reference. Supplementary Figure~\ref{fig-nhefs} shows how the
estimated \(P_{\mathrm{med}}\) for the NHEFS application of Section 7.1
varies with the outcome error correlation at three values of the
mediator error correlation under Gaussian couplings.

\subsection{E.2 Intervals for the finite-support
endpoints}\label{e.2-intervals-for-the-finite-support-endpoints}

We assessed confidence intervals for the endpoints of
\(I_{\mathrm{B}}\), \(I_{\mathrm{C}}\), and \(I_{\mathrm{U}}\) in a
two-stage simulation. We prespecified the designs, the criteria for
evaluating candidate step sizes and the criterion for assessing joint
coverage. In G1--G5 and G7, we assigned treatment with probability
one-half. Given \(X=x\), the mediator had distribution \(p_x\) on \(J\)
categories. Given \(M=j\), the outcome had distribution \(g_j\) on \(K\)
ordered levels. In G6, we used the observed joint distribution of the
natality variables, with a smoking prevalence of 0.059. For each
replication, we drew a vector of cell counts from a multinomial
distribution with sample size \(n\) and the cell probabilities specified
by the design.

The seven designs were a binary design in which both endpoints equal
one-half plus half the risk-difference NIE in all three classes (G1),
Example 1 (G2), Proposition S4 with \(J = 3\) and \(K = 4\) (G3), a
near-tie obtained from Example 1 with \(p_0 = (0.88, 0.12)\) (G4), a
design with a treated mediator category of probability 0.02 (G5), the
natality cell frequencies taken as the truth (G6), and a design whose
class \(\mathcal{B}\) upper endpoint equals one-half (G7). The sample
sizes were 500, 2,000 and 10,000 (100,000 and 3,506,298 for G6).

The following probabilities specify G1, G5 and G7. The entries of each
mediator distribution follow the order of the mediator categories. Row
\(j\) of \(G\) lists the conditional outcome probabilities \(g_j\) for
mediator category \(j\) in increasing order of the outcome. These
conditional outcome probabilities were the same in both treatment
groups.

\begin{center}
\small
\begin{tabular}{@{}llll@{}}
\toprule
Design & Treated $p_1$ & Control $p_0$ & Rows of $G$ \\
\midrule
G1 & $(0.6,0.4)$ & $(0.8,0.2)$ & $(0.7,0.3)$ \\
   & & & $(0.4,0.6)$ \\
\addlinespace
G5 & $(0.60,0.38,0.02)$ & $(0.50,0.30,0.20)$ & $(0.05,0.15,0.30,0.50)$ \\
   & & & $(0.10,0.25,0.35,0.30)$ \\
   & & & $(0.30,0.30,0.25,0.15)$ \\
\addlinespace
G7 & $(0.8,0.2)$ & $(0.9,0.1)$ & $(1/3,1/3,1/3)$ \\
   & & & $(1/2,1/3,1/6)$ \\
\bottomrule
\end{tabular}
\end{center}

Let \(\hat\pi\) denote the vector of observed cell proportions and
\(\hat\pi^*\) the corresponding vector in a multinomial resample of size
\(n\) drawn using \(\hat\pi\). Write \(Z^*=\sqrt n(\hat\pi^*-\hat\pi)\),
and let \(\phi\) denote either endpoint as a function of the cell
probabilities. The target was joint coverage of both endpoints by
\([\hat L - \hat c_+/\sqrt n,\ \hat U + \hat c_+/\sqrt n]\) at level
0.95. Here \(\hat c_+\) is the 0.95 quantile, truncated at zero, of
\(\max\{\hat L'(Z^*), -\hat U'(Z^*)\}\) over \(R = 500\) multinomial
resamples, and
\(\hat\phi'(Z^*) = \{\phi(\hat\pi + s_n Z^*) - \phi(\hat\pi)\}/s_n\) is
the numerical directional derivative of Hong and Li
(\citeproc{ref-hong2018Numerical}{2018}). Perturbed cell vectors with
negative entries were clipped at zero and renormalised. The standard
bootstrap corresponds to \(s_n = n^{-1/2}\). We used separate simulated
samples for each class. Within each class and replication, all methods
used the same sample and the same multinomial resamples.

Within each covariate stratum, we omitted mediator categories with zero
treated mass from both arms and renormalised the retained mediator
probabilities separately by arm. We used this rule for the original
sample and for every bootstrap or perturbed table. If a nonempty stratum
had no treated mass or no control mass on the retained support, the
endpoints were undefined and the resulting bootstrap statistic was
omitted from the quantile calculation. Coverage was evaluated against
the endpoints for the original population design.

In the pilot stage, we conducted 500 replications per cell. A step size
was admissible for a class if the two-sided 90\% exact binomial
confidence interval for joint coverage intersected \([0.93, 0.97]\) in
each of the six combinations of G1--G3 and \(n=2,000\) or \(10,000\).
Among \(n^{-1/4}\), \(n^{-1/3}\), and \(n^{-2/5}\), the default
\(n^{-1/3}\) was admissible for no class, and no step size was
admissible for class \(\mathcal{B}\). Under block independence, the
intervals covered both endpoints in every replication in G2 at all three
step sizes. Across sample sizes and step sizes, estimated joint coverage
ranged from 0.460 to 0.946 in G5 and from 0.822 to 0.926 in G7. We
therefore report plug-in endpoints for class \(\mathcal{B}\).

For classes \(\mathcal C\) and \(\mathcal U\), \(n^{-1/4}\) was the only
admissible step size. At 0.95 coverage, the Monte Carlo standard error
for 500 replications is approximately 0.0097. Using this value as the
reference, we compared the absolute deviations of estimated coverage
from 0.95. Relative to \(n^{-1/3}\), \(n^{-1/4}\) reduced the deviation
by more than one standard error in four of the six combinations for
class \(\mathcal U\) and three for class \(\mathcal C\). The
prespecified rule required a majority. For class \(\mathcal C\), the
default was inadmissible and the rule did not determine a replacement.
We selected \(n^{-1/4}\) for both classes before the second stage. In G1
at \(n=500\), estimated joint coverage with \(s_n=n^{-1/4}\) ranged from
0.984 to 0.988 across all three classes. This sample size was excluded
from the assessment of step-size admissibility.

Ten pilot tasks for class \(\mathcal{B}\) stopped before producing
results. All ten completed when we reran them with the original seeds.
The cause of the interruptions remains unknown. Separate reruns
reproduced the saved results to within approximately
\(5 \times 10^{-15}\).

The production stage used \(s_n = n^{-1/4}\) for classes \(\mathcal{C}\)
and \(\mathcal{U}\), 1,900 replications per cell, and seeds disjoint
from the pilot. We planned for a Monte Carlo standard error of at most
0.005 in each cell. With 1,900 replications, the standard error is 0.005
at 0.95 coverage. The estimated standard errors ranged from 0.0028 to
0.0113 and exceeded the target in 59 of the 80 cells. We assessed joint
coverage separately. For each method and class, we considered the joint
coverage criterion met in a design if the two-sided 90\% exact binomial
confidence interval for joint coverage lay entirely within
\([0.93, 0.97]\) at every sample size. Supplementary Table~\ref{tbl-n6}
reports the results.

The intervals with \(s_n = n^{-1/4}\) met the criterion in no design. In
G2--G4 at \(n\geq 2,000\), estimated joint coverage ranged from 0.925 to
0.983 for the numerical delta method and from 0.594 to 0.869 for the
standard bootstrap. For the numerical delta method, estimated joint
coverage was 0.676 in G5 for class \(\mathcal{C}\) at \(n=500\) and
0.766 in G6 for class \(\mathcal{U}\) at \(n=3,506,298\). The standard
bootstrap met the criterion only for class \(\mathcal{U}\) at G1 and G6.
At the largest sample size in each of G5 and G6, joint coverage for the
standard bootstrap ranged from 0.941 to 0.952 across the two classes.

\clearpage

\begin{table}

\caption{\label{tbl-n6}Joint coverage of 95\% intervals for the class
\(\mathcal{C}\) and \(\mathcal{U}\) endpoints (1,900 replications per
cell). An asterisk marks a cell whose two-sided 90\% exact binomial
interval lies within {[}0.93, 0.97{]}; a dagger marks one whose interval
lies entirely outside it. An unmarked entry is inconclusive because the
confidence interval overlaps \([0.93, 0.97]\) and extends beyond at
least one limit.}

\centering{

\begin{tabular}{lrrrrr}
\toprule
Design & n & $\mathcal{C}$, $n^{-1/4}$ & $\mathcal{C}$, standard & $\mathcal{U}$, $n^{-1/4}$ & $\mathcal{U}$, standard\\
\midrule
G1 & 500 & 0.984$^\dagger$ & 0.932 & 0.985$^\dagger$ & 0.940*\\
G1 & 2,000 & 0.973 & 0.953* & 0.975 & 0.947*\\
G1 & 10,000 & 0.958* & 0.947* & 0.954* & 0.948*\\
G2 & 500 & 0.863$^\dagger$ & 0.870$^\dagger$ & 0.916$^\dagger$ & 0.841$^\dagger$\\
G2 & 2,000 & 0.925 & 0.842$^\dagger$ & 0.955* & 0.859$^\dagger$\\
\addlinespace
G2 & 10,000 & 0.965 & 0.853$^\dagger$ & 0.959* & 0.869$^\dagger$\\
G3 & 500 & 0.899$^\dagger$ & 0.624$^\dagger$ & 0.919$^\dagger$ & 0.821$^\dagger$\\
G3 & 2,000 & 0.964 & 0.603$^\dagger$ & 0.962* & 0.791$^\dagger$\\
G3 & 10,000 & 0.983$^\dagger$ & 0.594$^\dagger$ & 0.967 & 0.767$^\dagger$\\
G4 & 500 & 0.854$^\dagger$ & 0.849$^\dagger$ & 0.911$^\dagger$ & 0.848$^\dagger$\\
\addlinespace
G4 & 2,000 & 0.933 & 0.851$^\dagger$ & 0.947* & 0.840$^\dagger$\\
G4 & 10,000 & 0.955* & 0.839$^\dagger$ & 0.948* & 0.844$^\dagger$\\
G5 & 500 & 0.676$^\dagger$ & 0.862$^\dagger$ & 0.732$^\dagger$ & 0.915$^\dagger$\\
G5 & 2,000 & 0.842$^\dagger$ & 0.926 & 0.825$^\dagger$ & 0.958*\\
G5 & 10,000 & 0.901$^\dagger$ & 0.941* & 0.883$^\dagger$ & 0.947*\\
\addlinespace
G6 & 100,000 & 0.932 & 0.928 & 0.803$^\dagger$ & 0.943*\\
G6 & 3,506,298 & 0.917$^\dagger$ & 0.952* & 0.766$^\dagger$ & 0.945*\\
G7 & 500 & 0.899$^\dagger$ & 0.910$^\dagger$ & 0.952* & 0.929\\
G7 & 2,000 & 0.924 & 0.929 & 0.974 & 0.952*\\
G7 & 10,000 & 0.937 & 0.922 & 0.962* & 0.942*\\
\bottomrule
\end{tabular}

}

\end{table}%

\clearpage

\section*{References}\label{references}
\addcontentsline{toc}{section}{References}

\protect\phantomsection\label{refs}
\setstretch{1.15}